\documentclass[twocolumn]{aastex63}

\usepackage{ulem}
\usepackage{amsmath}

\usepackage{multirow}
\usepackage{booktabs,tabularx,dcolumn}
\usepackage{lineno}
\usepackage{comment}
\usepackage[utf8]{inputenc}
\usepackage{textcomp}

\NewDocumentCommand{\companioncite}{o o m}{%
  {\hypersetup{citecolor=red}%
   \IfNoValueTF{#1}
     {\citet{#3}}
     {\IfNoValueTF{#2}
       {\citet[#1]{#3}}
       {\citet[#1][#2]{#3}}}}%
}

\NewDocumentCommand{\companioncitep}{o o m}{%
  {\hypersetup{citecolor=red}%
   \IfNoValueTF{#1}
     {\citep{#3}}
     {\IfNoValueTF{#2}
       {\citep[#1]{#3}}
       {\citep[#1][#2]{#3}}}}%
}
\usepackage{lipsum} % for dummy text
\usepackage{enumitem}
\DeclareUnicodeCharacter{2032}{\ensuremath{^{\prime}}}
\setlist{nosep} % or \setlist{noitemsep} to leave space around whole list

\usepackage{longtable}

\shorttitle{HST TRGBs}
\shortauthors{Jang et al.}
\graphicspath{{./}{figures/}}

\begin{document}

\title{A Blinded, Homogeneous Analysis of the TRGB in HST/ACS Imaging of SN Host Galaxies}

\author{In Sung Jang}
\affiliation{AbbVie, 1 North Waukegan Road, North Chicago, IL 60064, USA}
\affiliation{Department of Astronomy \& Astrophysics, University of Chicago, 5640 South Ellis Avenue, Chicago, IL 60637, USA}
\email{hanlbomi@gmail.com}

\author{Taylor J. Hoyt}
\affiliation{Physics Division, Lawrence Berkeley National Lab, 1 Cyclotron Road, Berkeley, CA 94720, USA}
\affiliation{Department of Physics, University of California Berkeley, Berkeley, CA 94720, USA}

\author{Wendy L. Freedman}
\affiliation{Department of Astronomy \& Astrophysics, University of Chicago, 5640 South Ellis Avenue, Chicago, IL 60637, USA}
\affiliation{Kavli Institute for Cosmological Physics, University of Chicago, 5640 South Ellis Avenue, Chicago, IL 60637, USA}

\author{Barry F. Madore}
\affiliation{Carnegie Observatories, 813 Santa Barbara St., Pasadena, CA 91101}

\author{Suhail Dhawan}
\affiliation{School of Physics \& Astronomy and Institute of Gravitational Wave Astronomy, University of Birmingham, UK}

\author{Kayla A. Owens}
\affiliation{Department of Astronomy \& Astrophysics, University of Chicago, 5640 South Ellis Avenue, Chicago, IL 60637, USA}

\author{Ariel Goobar}
\affiliation{The Oskar Klein Centre, Department of Physics, Stockholm University, Albanova University
Center, SE 106 91 Stockholm, Sweden}

\author{Myung Gyoon Lee}
\affiliation{Department of Physics \& Astronomy, Seoul National University, Gwanak-gu, Seoul 151-742, Republic of Korea}

\author{Richard Smith}
\affiliation{Department of Astronomy \& Astrophysics, University of Chicago, 5640 South Ellis Avenue, Chicago, IL 60637, USA}

\author{Tomás Müller-Bravo}
\affiliation{School of Physics, Trinity College Dublin, The University of Dublin, Dublin 2, Ireland
}
\affiliation{Instituto de Ciencias Exactas y Naturales (ICEN), Universidad Arturo Prat, Chile
}

\author{Joel Johansson}
\affiliation{The Oskar Klein Centre, Department of Physics, Stockholm University, Albanova University
Center, SE 106 91 Stockholm, Sweden}

\begin{abstract}
We present a blinded, homogeneous analysis of the tip of the red
giant branch (TRGB) in 26 nearby Type Ia supernova host galaxies
using new and archival \textit{Hubble Space Telescope} imaging.
All F814W observations were obtained with ACS/WFC and processed
through a uniform DOLPHOT-based photometric pipeline, including
image pre-alignment, custom aperture corrections, and
artificial-star tests.
Three researchers independently measured the TRGB using
photometry with galaxy-specific random magnitude offsets,
obtaining mean pairwise differences below 0.01~mag.
Our final measurements use spatial and color selections to
isolate predominantly old, metal-poor red giant stars, followed
by edge detection on smoothed luminosity functions.
Extensive artificial-star luminosity function tests
quantify random uncertainties and recovery offsets,
yielding TRGB magnitude corrections of up to 0.04~mag.
For galaxies in common, our distances agree with
CCHP TRGB and recent SH0ES Cepheid distances
to within 0.03 and 0.04~mag on average, respectively.
Comparisons with recent \textit{JWST} TRGB distances
show good agreement, with mean offsets below 0.01~mag.
However, comparisons with some other TRGB studies
reveal larger mean offsets ($>0.05$~mag) and substantial
differences for individual galaxies ($>0.2$~mag),
underscoring the sensitivity of the distance scale
to the adopted TRGB measurements and calibration.
Combining our TRGB distances with an independently analyzed
Type Ia supernova sample presented in the companion
paper by \companioncite{dha26} yields
$H_0 = 68.65 \pm 0.98~{\rm (stat)}
\pm 1.21~{\rm (sys, SN)}~
\pm 1.2~{\rm (sys, TRGB)}~
\mathrm{km\,s^{-1}\,Mpc^{-1}}$.

\end{abstract}


\section{Introduction}\label{introduction}

In the early 1940s, extensive blackout regulations in the Los Angeles basin provided unique conditions for observing stars at the Mount Wilson Observatory. 
Walter Baade took this opportunity and used the 100-inch Hooker Telescope to observe the Andromeda nebula and its companions: M32 and NGC\,205.
Through his pioneering work with red-sensitive plates, he found that 
(1) the Hertzsprung-Russell diagram of the resolved stars in these systems is closely related to those in globular clusters, and 
(2) the brightest stars have remarkably consistent magnitudes across all three systems \citep{baa44}.

Building on Baade's findings, the Palomar Observatory, equipped with the Hale Telescope\footnote{The largest optical telescope in the world from 1949 until 1975.}, provided deeper images of stellar systems within the Milky Way and local group galaxies. These observations allowed for more refined color-magnitude diagrams of globular clusters \citep[e.g., ][]{san70}, underpinned by improved stellar evolution models \citep[e.g., ][]{sch58}. 
Local group galaxies, such as M31, M33, and NGC 205, consistently revealed a background sheet of red stars, similar to the brightest stars in globular clusters \citep{san71}, further cementing the role of the brightest red giant stars in the cosmic distance scale.

The potential of the TRGB as a distance indicator was tested in the 1980s. 
Local Group galaxies with known distances from  
the Cepheid Leavitt Law \citep{lea07, lea12} 
provided a crucial benchmark for calibration. \citet{mou83, mou84} and \citet{mou86} conducted CCD photometry of four Local Group galaxies — M31, M33, NGC\,147, and NGC\,205 — and estimated their TRGB distances. 
Their results showed general agreement with previous distance estimates derived from Cepheid variables, demonstrating that the TRGB method could serve as a reliable, independent tool for measuring extragalactic distances\footnote{For M33, the initial TRGB distance from \citet{mou86}
($(m-M)_0 = 24.8$~mag) differed by about 0.6~mag
from the earlier $B$-band Cepheid estimate
(25.38~mag; \citealt{san83}).
The revised, reddening-corrected Cepheid distance from
\citet{fre91} (24.64~mag) brought the two methods into
substantially closer agreement.}.
Further validation of the TRGB technique was provided by \citet{fre88b}, who conducted multi-band CCD photometry of IC\,1613. She found that the TRGB magnitudes measured in two separate fields within IC\,1613 were remarkably consistent, 
and derived distances agree well with the one from Cepheid variables \citep{fre88a}, further strengthening the case for TRGB as a standard candle.

In the 1990s, the TRGB method was refined through improved empirical calibration and the development of more robust detection techniques.
\citet{lee93} analyzed the empirical loci of red giant branches in Milky Way globular clusters \citep{dac90} and demonstrated that the TRGB in the $I$-band is remarkably stable, varying by less than 0.1 mag for metal-poor populations ([Fe/H] $\leq -0.7$). Comparisons with Yale stellar isochrones \citep{gre87} further confirmed this stability for stellar populations older than 7~Gyr. 
\citet{lee93} also introduced the Sobel filter as a
quantitative method for locating the TRGB discontinuity
in the luminosity function and estimating the uncertainty
in its measured position.
Along with the maximum likelihood method
\citep{men02, mak06}, Sobel filtering remains one of the
most widely used techniques for TRGB identification
in resolved stellar populations.

Building on these advancements, \citet{mad95} conducted Monte Carlo simulations to assess the reliability of the TRGB method under various observational conditions. 
They confirmed that ±10\% distance accuracy can be achieved with a few hundred resolved stars within the one-magnitude bin below the TRGB 
— a finding later revisited by \citet{dur20}, and then more exhaustively by \cite{mad23}, whose updated simulations yielded results confirming the earlier studies. 
Studies based on stellar evolution models, including
the work of \citet{sal97} and subsequent contributions
by \citet{ser17} and \citet{chu26}, have further supported the
stability of the TRGB luminosity in the $I$-band,
reinforcing its role as a primary distance indicator
for galaxies with resolved stellar populations.

The TRGB marks the sudden onset of helium ignition in the degenerate cores of low-mass stars ($M < 1.8M_{\odot}$). The ignition, occurring at a nearly uniform core mass, leads to an abrupt change in surface temperature and absolute magnitude, creating a well-defined truncation/edge in the RGB luminosity function easily seen and measured in color-magnitude diagrams (CMDs). The magnitudes of the brightest stars tracing the TRGB, as a function of color, can be seen to exhibit a metallicity/color dependence in many of those bands. However, in the $I$-band, the bolometric correction nearly cancels out this effect, keeping the TRGB absolute magnitude remarkably stable.  
This so-called ``$I$-band magic'' \citep[e.g., ][]{lee93} makes the $I$-band TRGB a robust standard candle. 
At shorter (longer) wavelengths, the TRGB becomes fainter (brighter) with increasing metallicity, requiring an additional, but nevertheless straightforward,  calibration step \citep[e.g., ][]{cio00, bel04, val04, wu14, hoy18, fre19, mcq19, new24, hoy26}.

Ideally, an effective stellar distance indicator is abundant, easily identified, precise, and applicable across a wide range of environments. 
The TRGB meets these requirements through its intrinsically high and sharply defined luminosity. 
Unlike Cepheid variables, which require time-series observations, the TRGB can be identified from a single deep imaging exposure. 
As a Population II standard candle, it is observable in a wide range of galaxy types where individual red giant branch stars can be resolved. 
Extinction and stellar crowding effects are also minimized in the halo regions of galaxies, further enhancing its reliability as a standard candle.

The TRGB has been empirically validated through its use in the Hubble Key Project \citep{fre01}. 
Since then, it has been used to calibrate the luminosities of Type Ia supernovae (SNe Ia), a key step in determining the local value of the Hubble constant ($H_0$). Early studies by \citet{mou08, mou09a, mou09b}\footnote{ Entitled: ``The Extragalactic Distance Scale without Cepheids''} demonstrated that TRGB distances are consistent with those derived from Cepheid variables, yielding $H_0$ with uncertainties at the $\sim$10\% level.
\citet{tam13} calibrated SNe~Ia using TRGB distances to six host galaxies compiled from the literature. \citet{jan17a, jan17b} measured TRGB distances to eight SNe~Ia host galaxies using archival HST imaging. Using a revised TRGB zero point anchored to the LMC and NGC~4258, they determined a value of $H_0$ accurate to 3.5\%.

In the early 2010s, a measurable discrepancy was identified between the cosmological value of $H_0$ \citep{ben13, pla14}, and the local value inferred from Cepheid-calibrated SNe Ia \citep{rie11, fre12}. 
This discrepancy, now known as the Hubble tension,
has persisted for more than a decade
\citep{pla20, ver24}.
It has motivated independent tests of the distance
ladder that do not rely on Cepheids.
The TRGB provides such a test.
An extensive HST observing program \citep{fre14}
enabled the Carnegie--Chicago Hubble Program
(CCHP; \citealt{bea16, fre19, hoy21}) to calibrate
18 SNe~Ia using TRGB distances.
With an improved reddening estimate for the LMC
\citep{fre20a}, the CCHP refined the TRGB calibration
and determined $H_0$ with a precision of 2.6\%.

The HST imaging of SN Ia host galaxies was re-analyzed by \citet{ana22} and \citet{sco23}, incorporating independent photometric and methodological treatments.
The TRGB zero-point calibration has also been evaluated in recent years using multiple geometric anchors, including NGC\,4258, the LMC, and Milky Way stars with Gaia parallaxes \citep[e.g., ][]{gor16, jan21, fre21, dix23, hoy23, li23, bel24, uda25}.
More recently, the James Webb Space Telescope (JWST) has enabled new TRGB distance measurements to SN Ia host galaxies with improved precision in the near-infrared regime \citep{hoy24, li24, hoy26}.

The overarching objectives of these recent efforts are twofold:
(1) to improve the absolute zero-point calibration of the TRGB across both optical and near-infrared bands, and
(2) to expand the sample of SN Ia host galaxies, thereby reducing the statistical uncertainty in the determination of the Hubble constant, $H_0$. 

In this study, we focus on the latter, to provide the largest uniform set of HST-based TRGB distances to SN~Ia host galaxies.
Our analysis is conducted independently from previous studies and is carried out in a blind analysis framework within the collaboration to minimize possible confirmation bias within our analysis.
All target and anchor galaxies are observed with the same instrument (ACS/WFC), and the photometric reduction and TRGB detection processes are uniformly applied using a single, internally consistent software pipeline. This methodological uniformity is essential to minimizing systematic uncertainties inherent in the calibration of the extragalactic distance scale.

This paper is organized as follows.
Section~2 describes the new and archival HST observations.
Section~3 presents the photometric pipeline, source-selection
criteria, and artificial-star tests.
Section~4 describes the blinded analysis and TRGB measurement
methodology.
Section~5 presents the TRGB measurements, distance moduli,
and associated uncertainties.
Section~6 discusses the implications for $H_0$, comparisons
with other distance measurements, and the effects of
photometric processing and calibrator sample selection.
We summarize our findings in Section~7.

%\begin{comment}
%%%%%%%%%%%%%%%%%%%%%%%
% Figure 1
%%%%%%%%%%%%%%%%%%%%%%%
\begin{figure*}
\centering
\includegraphics[scale=1]{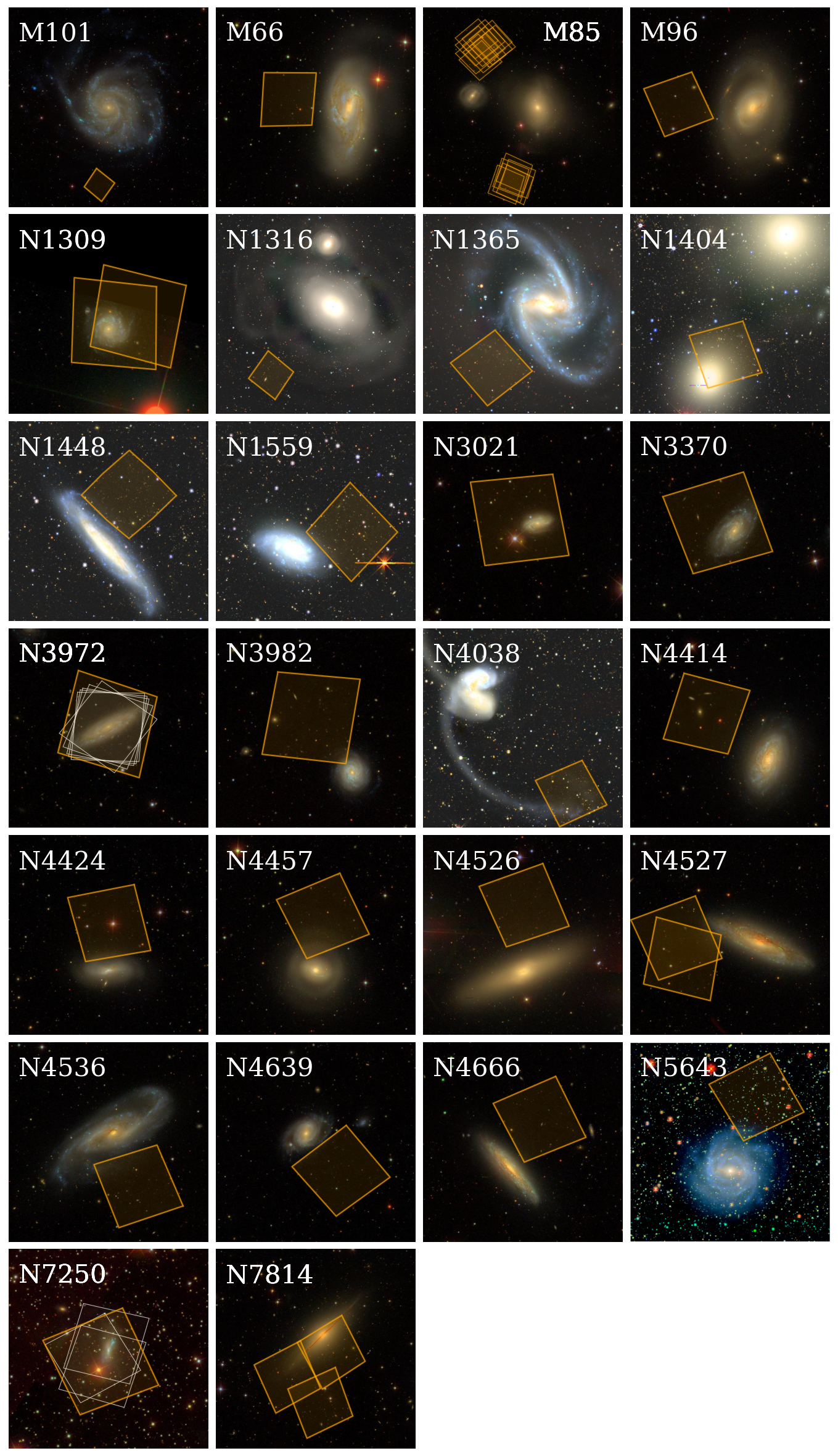}
\caption{ 
Field identification for the galaxies analyzed in this study. HST imaging footprints are overlaid on background images from SDSS or DESI Legacy Imaging Surveys. Orange squares indicate the regions observed with ACS/WFC, while white squares denote fields observed with WFC3/UVIS. All F814W data were obtained using ACS/WFC.}
\label{fig1}
\end{figure*}

\section{HST observations and Archival images}\label{data}

The application of the TRGB as a distance indicator can be optimized by selecting old stellar populations with minimal contamination from younger stellar populations (e.g., main sequence stars, red helium burning stars, and asymptotic giant branch (AGB) stars).
Additionally, reducing the effects of host galaxy  extinction is crucial for precise and accurate TRGB detections.
These conditions are best met in either the classical bulge or in the outer halo of galaxies. 
However, the inner bulge region often suffers from severe stellar crowding, which can lead to increased photometric uncertainties and bias in detecting the TRGB. In contrast, the outer halo provides a sparser stellar environment with minimal extinction and/or crowding/contamination, making it the preferred region for TRGB measurements \citep[e.g.,][]{lee93, fre19}. 
These criteria underpin the planning of TRGB observations as well as the selection of sub-regions suitable for TRGB measurement when a blend of host-galaxy stellar populations are imaged.

This section details the acquisition of data from the HST program GO-17079 \citep{jan22} and the utilization of archival images in this study. 
A summary of all HST imaging data used in this analysis is provided in Table~\ref{tab_obsdata}.

\begin{deluxetable}{cccrc}
\tabletypesize{\small}
\setlength{\tabcolsep}{0.05in}
\tablecaption{
Summary of \textit{HST}/ACS Observations\label{tab_obsdata}
}
\tablehead{
    \colhead{Galaxy} &
    \colhead{Filter} &
    \colhead{Instrument} &
    \colhead{Exp.\ [s]} &
    \colhead{Prop. ID}
}
\startdata
NGC\,1559   & F814W   & ACS/WFC   & 20,060 & 17079 \\
            & F606W   & ACS/WFC   & 9,586  & 17079 \\
NGC\,3972   & F814W   & ACS/WFC   & 19,966 & 17079 \\
            & F350LP  & WFC3/UVIS & 13,464 & 13637 \\
NGC\,3982   & F814W   & ACS/WFC   & 21,390 & 17079 \\
            & F606W   & ACS/WFC   & 10,624 & 17079 \\
NGC\,4414   & F814W   & ACS/WFC   & 10,454 & 17079 \\
            & F606W   & ACS/WFC   & 4,550  & 17079 \\
\enddata
\tablecomments{The complete table is provided in a machine-readable format.}
\end{deluxetable}

\subsection{Observation Design}\label{obs_design}

HST program ID 17079 was designed to measure TRGB distances to external galaxies that have hosted SNe~Ia, which requires targeting old RGB stars in the stellar halos of host galaxies. The program leveraged archival datasets to reduce exposure time cost. 
We employed the ACS/WFC, taking advantage of its wider field of view, higher sensitivity, and better understood charge transfer (in)efficiency compared to WFC3/UVIS. 
Two red-sensitive filters, F606W and F814W, were selected to trace the halo RGB stars. 
Exposure times were set based on detailed numerical simulations \citep[e.g., ][]{mad23} and optimized to achieve signal-to-noise ratios (SNR) of approximately 7 for F814W and 3 for F606W. 
Longer exposure times were allocated for F814W, as the TRGB is measured in $I$-band, while the shorter-wavelength filter was primarily used for color selection.

This observation program targeted eight galaxies. 
For highly inclined systems such as NGC\,4527 and NGC\,4666, ACS fields were positioned along the minor axes to minimize contamination from disk stars and better isolate the halo component.
Three galaxies are moderately inclined (NGC\,1559 and NGC\,4639) or near face-on (NGC\,3982).
In these cases, the ACS fields were placed to sample both the outer disk and halo regions, aiming to maximize sensitivity to old stellar populations while avoiding crowded or dusty inner regions.
For NGC\,4414, known for its well-developed low-surface-brightness stellar shells and disturbed HI morphology \citep{deb14, mor18}, we placed the ACS field further from the galaxy's main stellar body to sample regions at $\mu_V \approx 28$ mag arcsec$^{-2}$, capturing the metal-poor halo population.

NGC\,3972 and NGC\,7250 have deep archival observations in the WFC3 F350LP filter, which has a pivot wavelength of 5873.9\,\AA, close to that of F606W (5889.2\,\AA). We leveraged these archival images to isolate RGB stars in the color domain without requiring additional HST observations. 
We confirmed that this approach is effective for detecting the TRGB and saves approximately 10 HST orbits.

\subsection{Archival Image Data}\label{archival_data}

Over three decades of HST operations, including more than 20 years with ACS, have built a rich archive of nearby galaxy observations. 
We utilized these archival image data to expand our sample of galaxies. 
In addition to the 8 target galaxies 
in our observation program, we identified 18 additional galaxies 
that have hosted SNe~Ia. 
These images have been analyzed in previous studies \citep[e.g., ][]{sav08, rad11, jan17a, hat18, fre19, hoy21, ana22, sco23} for the TRGB distances, and we revisit them here with our independent data processing.  

A significant portion of these archival images (11 out of 18 galaxies) originates from the CCHP (PIDs 13691 and 15642). 
This dataset was specifically designed to detect TRGB stars in the halo regions of galaxies using ACS, with SNRs of 10 in F814W and 3 in F606W \citep{bea16}.  

Three additional galaxies—NGC\,1309, NGC\,3021, and NGC\,3370—were observed as part of Cepheid-based distance studies \citep{rie09} (PID 10497). 
These are among the most distant galaxies in our sample, with ACS fields centered on their main stellar disks. 
However, due to their relatively small angular sizes, we were able to utilize the outermost regions of the fields to detect halo TRGB stars. 
The expected SNRs at the TRGB level are 4.3 in F814W and 2.9 in F555W for NGC\,3021 and NGC\,3370. 
In the case of NGC\,1309, additional observations were available (PIDs 13757 and 15205), which we incorporated into our analysis. 
These extra exposures slightly improved the expected SNRs to 4.9 in F814W and 2.9 in F555W.  

The ACS data for NGC\,4038/39 primarily sample the tidal tail of the interacting galaxies (PID 10580). 
The expected SNRs at the TRGB level for these observations are 3.8 in F814W and 3.0 in F606W, lower than those for the other galaxies.

NGC\,7814 is an edge-on galaxy with multiple ACS observations covering different regions around it (PID 10889). 
We focused on fields along its minor axis, utilizing the overlapping region between fields F5, F1, and F2, as shown in Figure 7 of \citet{rad11}. 
This approach effectively doubles the exposure time compared to a single field, yielding deeper imaging of the galaxy. 
The expected SNRs in this combined dataset are 12 in F814W and 8 in F606W, higher than most of the other galaxies.

Lastly, we included two ACS fields located on the northeast and southeast sides of M85. 
These observations, obtained in 2006, employed large dithers in both F814W and F475W (PID 10515\footnote{Entitled: "The Unique Star Cluster System of M85", PI: E. Peng}). This strategy produced a well-sampled mosaic, with an effective exposure time of approximately 6000 seconds in each filter.
The resulting SNR at the TRGB level is expected to be 5.6 in F814W.
In contrast, the SNR in F475W is considerably lower ($\sim$1.1), due to the filter’s narrower bandpass and reduced sensitivity at shorter wavelengths.

\subsection{Summary of Imaging Data}\label{image_summary}
This study uses observations of 26 galaxies across $\sim$30 fields. 
The key characteristics of the imaging data are summarized as follows:

\begin{itemize} 
\item Instrumentation: All F814W-band images were obtained with the ACS/WFC on board HST, providing consistent instrumental characteristics and minimizing systematics that could arise from heterogeneous data sources.

\item Secondary filters: 
While most second-band observations were conducted with the ACS F606W filter, several fields used ACS F555W (in NGC\,1309, NGC\,3021, and NGC\,3370), WFC3 F350LP filter (in NGC\,3972 and NGC\,7250), and ACS F475W (in M85). Since we do not employ an explicit color-correction to the F814W TRGB magnitudes, this mix of secondary bandpasses does not directly impact the final distances.

\item SNR considerations: 
The F814W exposures consistently achieve higher SNRs than those in the secondary filter. 
Since the TRGB detection relies on F814W and is relatively insensitive to color uncertainties, lower SNR in the secondary filter remains acceptable. 
The second band is used solely for color-based selection of RGB stars and does not contribute to the TRGB measurement itself.

\end{itemize}

\section{Data Processing Pipeline}\label{pipeline}

The measurement of extragalactic distances 
using standard candles fundamentally depends on accurate, absolute stellar photometry. 
This section describes how we processed the unstructured imaging dataset and developed a photometric pipeline optimized to achieve robust TRGB measurements.

\subsection{Image Preparation and Alignment for TRGB Photometry}\label{image_processing}

We began with the \texttt{\_flc} data products retrieved from the Mikulski Archive for Space Telescopes (MAST). 
These images, processed through the standard STScI calibration procedures, are bias-subtracted, flat-fielded, and corrected for charge transfer efficiency (CTE) degradation.
While suitable for stellar photometry, we applied additional preparation steps to further optimize them for precise TRGB analysis.

As described in the previous section, the imaging data for this study were collected from multiple HST observation programs. Many of these fields consist of exposures obtained across multiple visits, each with independent pointing solutions. Given the typical pointing accuracy of $\sim$$0\farcs05$ between visits \citep{gon12}, small but non-negligible offsets in the world coordinate system (WCS) are expected. 
Correcting these offsets is necessary to ensure robust photometric measurements.

It is worth noting that \texttt{DOLPHOT}, our primary photometry tool (see Section~\ref{stellar_photometry}), includes an internal alignment routine designed to correct small offsets between input exposures. 
Although this routine performs well in most cases, it can encounter difficulties in sparse fields with a small number of reference stars available (e.g.,  halos of external galaxies). 
In these situations, the automatic alignment may fail to converge or settle on an incorrect solution, potentially degrading the output photometry. 
Identifying or quantifying this issue is particularly challenging, as the alignment process occurs internally within the software.
Furthermore, it cannot be evaluated through artificial star tests, since the tool uses the same pre-computed alignment solution for both star injection and recovery, effectively masking alignment-related systematics.

To mitigate these potential issues, we performed manual pre-alignment of the images prior to photometric analysis. 
This alignment was carried out using \texttt{TweakReg}, part of the \texttt{DrizzlePac} package \citep{gon12}. The resulting astrometric solutions achieved residuals as low as $0\farcs005$ (less than 10\% of the image full width at half maximum), ensuring sub-pixel accuracy. This pre-alignment procedure was applied consistently to all datasets used in this study.
The aligned images were then used to create distortion-corrected, combined reference frames with \texttt{AstroDrizzle}. 
These stacked images were used only for defining coordinate transformations in \texttt{DOLPHOT}; all photometry was performed on the original \texttt{\_flc} exposures.

As part of this preparation, we updated the data quality (DQ) arrays in each exposure. 
The default DQ arrays from the MAST archive are usually created from a small number of exposures.
While they effectively identify bright cosmic rays and obvious hot pixels, they can miss faint outliers or weak, persistent hot pixels\footnote{
If such artifacts are not properly flagged in the DQ extension, they can be incorporated into the image alignment process, increasing the likelihood of suboptimal alignment solutions within the internal \textsc{DOLPHOT} processing.
These unflagged pixels can also introduce non-physical features in the CMD, appearing as artificial objects on the blue side of the CMD (e.g., $V$-band artifacts, bluer than the zero-age main sequence) or as extremely red outliers (e.g., $I$-band artifacts) }.
By using all available exposures to generate DQ masks, we improved the detection and rejection of these subtle artifacts.
This step was efficient to minimize faint contaminants that could contaminate the TRGB near the detection limit.
Although this approach can potentially mask variable stars in the field (e.g., Cepheids), it is well suited for non-variable populations such as TRGBs. These carefully prepared, artifact-suppressed, TRGB-optimized image sets were then used for the stellar photometry described in the following section.

\subsection{Stellar Photometry}\label{stellar_photometry}

A key strength of the TRGB method in the $I$-band is that its luminosity remains remarkably stable across a wide range of metallicities and colors \citep[e.g.,][]{lee93, sal97, bel04, gor16, jan17b, ser17}.
This insensitivity allows the TRGB to be measured with lower signal-to-noise in the secondary filter (e.g., V).
In certain cases — particularly in low-density halo fields with old, metal-poor populations — the TRGB can be identified from $I$-band photometry alone \citep[e.g.,][]{dur02, tik21, mih22}.

Our photometric workflow proceeded in two stages: first, a single-band run was conducted on the F814W images to establish a robust source catalog with flux measurements; second, these coordinates were used as fixed inputs in a two-band run to extract flux measurements in two bands. This approach is a well-known technique, particularly when one band provides significantly higher image quality and depth. It has become increasingly common in large surveys \citep[e.g., ][]{lan16, dey19} and in JWST/NIRCam data processing pipelines \citep[e.g.,][]{rie23, fre25, mcq24}, as it minimizes contamination from spurious detections in lower-SNR bands and ensures that photometry is anchored to the most reliable detections.

To do this, we employed \texttt{DOLPHOT 2.0} \citep{dol00, dol16} as our primary photometry engine, using its ACS-specific module. Input parameters were selected from the \texttt{DOLPHOT} ACS manual. 
Photometry was performed on the individual \texttt{\_flc} exposures, with the stacked, distortion-corrected image used as a astrometric reference. The F814W magnitudes used in this study are taken from the first pass of the processing and the secondary bandpass magnitudes from the second pass (in DOLPHOT warmstart mode).

\begin{figure}
\centering
\includegraphics[scale=0.15]{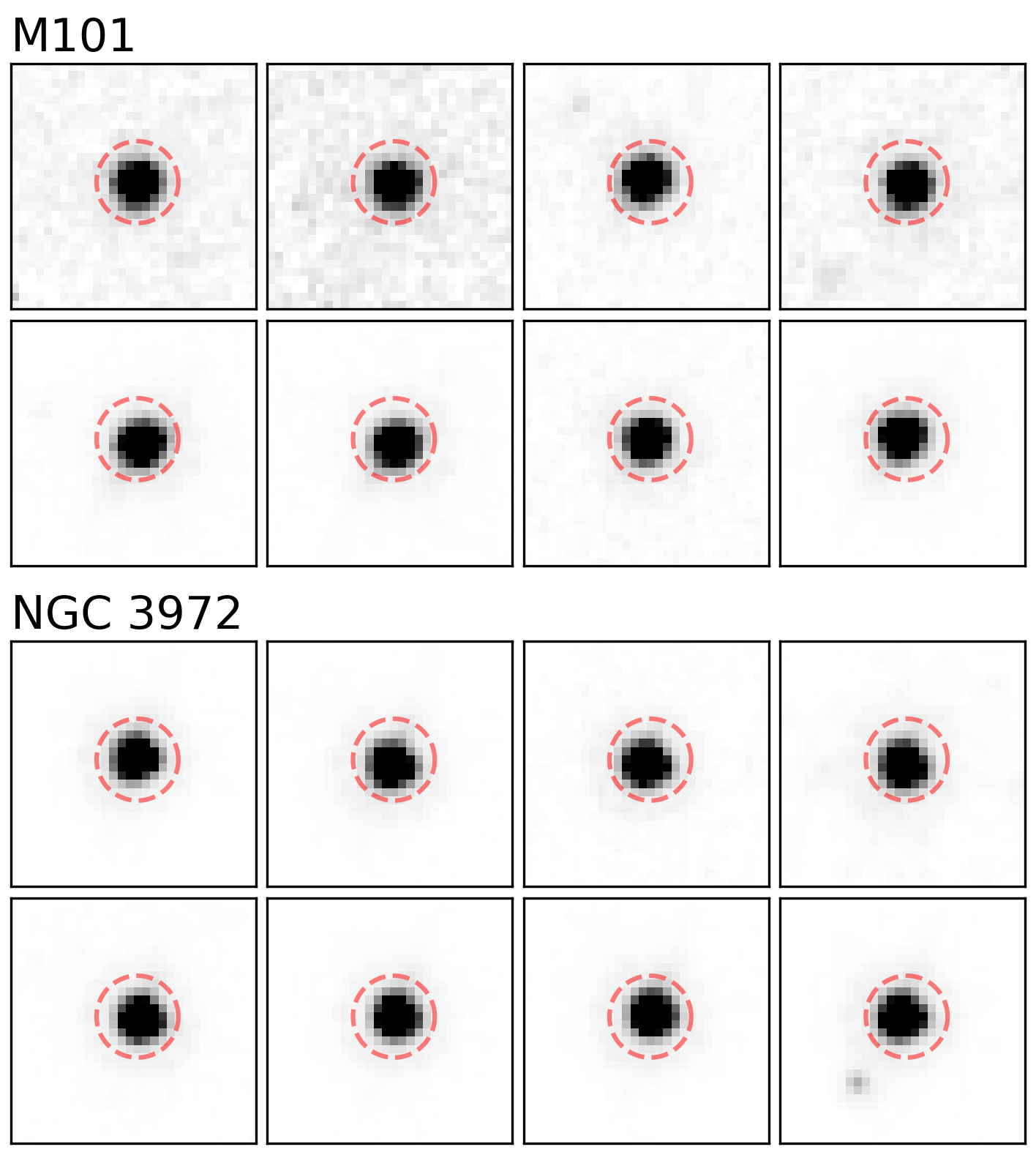} 

\caption{ 
F814W image cutouts of photometric standard stars in M101 (top rows) and NGC\,3972 (bottom rows), each covering a $1\farcs5 \times 1\farcs5$ region. Dashed circles indicate the $0\farcs25$ (5-pixel radius) aperture used for aperture photometry.
}
\label{fig2}
\end{figure}

An important step for achieving accurate photometry is the application of aperture corrections, which adjusts the photometric zero-point. In practice, aperture corrections with HST can be broken into two parts, a PSF-to-aperture correction, and the infinite aperture correction. The former is derived empirically on a per-image basis, while the latter is adopted from stable encircled energy (EE) curves measured and provided by STScI. We followed the procedure described in \citet{jan21} and \citet{jan23}, selecting bright, isolated stars (photometric standards) based on their concentration index ($C$) and visual inspection. 
Example images of the selected calibration stars in M101 and NGC\,3972 are shown in  Figure \ref{fig2}.
Aperture photometry was performed with a 5-pixel radius in individual frames (FLC) with photometric zero-points taken from the \texttt{acszpt} tool provided by STScI\footnote{\url{https://www.stsci.edu/hst/instrumentation/acs/data-analysis/zeropoints}}.
Total magnitudes were obtained by applying the standard encircled energy correction (e.g., $-$0.1726 mag for F814W).
The difference between these total magnitudes and the corresponding \texttt{DOLPHOT} PSF-fit magnitudes was adopted as the aperture correction and applied to all sources.

\begin{figure}
\centering
\includegraphics[scale=0.7]{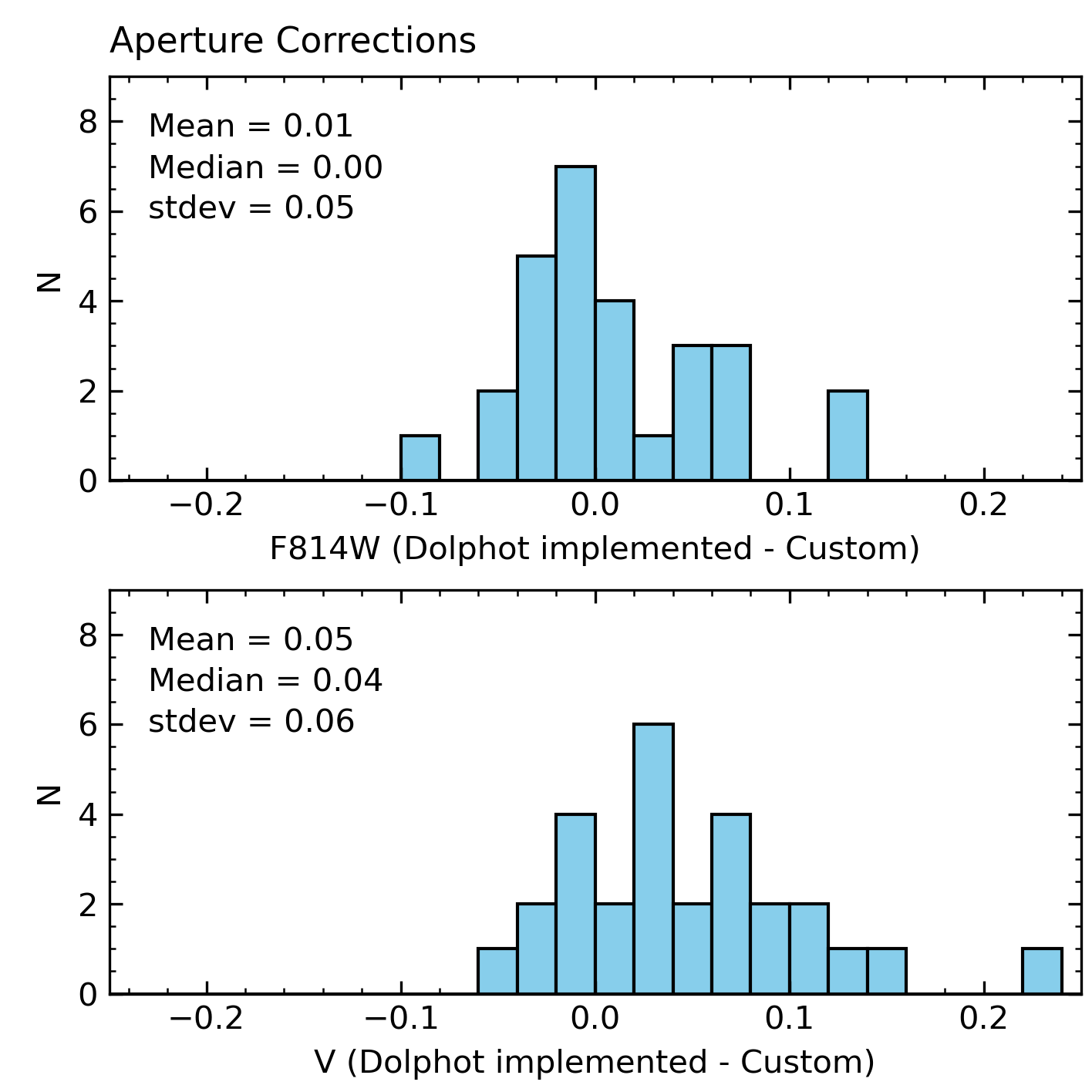}
\caption{ 
Comparison of aperture corrections derived from the standard \texttt{DOLPHOT} implementation and from custom measurements for the F814W band (top panels) and the $V$-equivalent bands (bottom panels).
}
\label{fig3}
\end{figure}

Figure~\ref{fig3} compares the PSF-to-aperture corrections derived from the default \texttt{DOLPHOT} implementation (\texttt{apcor=1}) with those from our custom measurements for the galaxy sample.\footnote{Recall the infinite aperture corrections are adopted from external STScI measurements and not re-determined from the data.}
For the F814W band, the corrections are centered around zero, with a dispersion of 0.05 mag. 
For the $V$-analogous bands (F606W, F555W, and F475W), we find a small systematic offset with a mean of $\sim$0.05 mag and a standard deviation of 0.06 mag. Since our TRGB measurements are based solely on the F814W band and do not require a color-dependent correction, the differences introduced by our custom aperture corrections have a negligible impact on the overall distance scale and the inferred value of $H_0$.

%%%%%%%%%%%%%%%%%%%%%%%
% Figure 2
%%%%%%%%%%%%%%%%%%%%%%%

%%%%%%%%%%%%%%%%%%%%%%%
% Figure 2
%%%%%%%%%%%%%%%%%%%%%%%

\subsection{Point source selection}\label{source_selection}
The TRGB is a sharp, localized feature in the CMD.  
The detectability and measurement precision of the TRGB improve when:
\begin{itemize} 
    \item Photometric errors are minimized, allowing the intrinsic discontinuity to emerge more clearly. 
    \item The underlying stellar population (i.e., old red giant branch stars) is cleanly isolated, reducing confusion from other contaminants.
\end{itemize}

The second aspect can be further categorized into two sources:
\begin{itemize}
    \item Astrophysical contamination, arising from younger stellar populations (e.g., main-sequence and blue loop stars) and intermediate-age populations (e.g., asymptotic giant branch stars), which dilute the TRGB feature.
    \item Non-stellar contamination, including background galaxies, image artifacts, and blended sources, which can populate the CMD near the TRGB and distort the luminosity function.
\end{itemize}

Point-source selection therefore plays an important role
in TRGB measurements.
Photometric tools provide diagnostic parameters for this
purpose; in \texttt{DOLPHOT}, these include \texttt{Type},
\texttt{sharpness}, \texttt{crowding}, and \texttt{SNR}.
Our selection follows previous studies
\citep[e.g.,][]{rej05, wil07, dal09, jac09, rad11},
with modifications for our TRGB analysis described
in Appendix~\ref{app_source_selection}.

We use sharpness as the primary discriminator, together
with conservative SNR thresholds that retain sources
extending at least 1~mag below the TRGB.
The magnitude-dependent sharpness cuts are applied only
in F814W, which provides the higher-SNR measurements
and is used for TRGB detection.
The derivation of these cuts is illustrated in
Figure~\ref{figA1}, and the adopted parameters are
listed in Table~\ref{tab:source_selection}.
The secondary band provides color information and is
not subject to sharpness cuts.
We further restrict the catalog to sources classified
as \texttt{Type}~=~1 by \texttt{DOLPHOT}.

To reduce contamination from background galaxies and marginally resolved sources, we also applied an extended source mask following the procedure in \citet{jan21}. This masking technique, originally developed for the ANGST \citep{dal09} and GHOSTS \citep{rad11} surveys, has proven effective at removing faint, clustered extended sources—typically associated with background galaxies—that may otherwise populate the CMD near the TRGB and bias its measurement. See, e.g., \citet{jan15} for a detailed investigation of this issue using the Hubble Deep Fields as control datasets.

\subsection{Artificial Star Tests}

Artificial star tests are one of the fundamental components of precise TRGB analysis, as they allow for realistic modeling of photometric errors that directly impact the sharpness of the TRGB edge \citep{hat17, jan18, hoy21}.
We performed extensive artificial star experiments for each field to evaluate the robustness of our photometry. 
In each case, we injected a population of artificial stars 5–10 times larger than the number of real sources, enabling statistically reliable sampling.
The input F814W magnitudes ranged from $\sim$23 mag to $\sim$1.5 mag fainter than the expected TRGB, covering the key region for edge detection. 
The artificial stars followed a power-law ($\alpha=0.3$) luminosity distribution, similar to that of the real RGB, resulting in more injected stars at fainter magnitudes.
For color, we adopted color values we expect for blue, metal-poor RGBs, which is representative of the halo populations from which we measure the TRGB distances.
Since both source detection and TRGB measurement were carried out in the F814W band, the specific color distribution of the artificial stars had a secondary influence on the results.

The spatial distribution of artificial stars was designed to mirror that of the real stellar population.
We selected real sources down to 0.5–1.0 mag below the TRGB and applied a random offset of several hundreds pixels to generate injection coordinates.
Star injection and recovery were carried out within \texttt{DOLPHOT}, which processes one star at a time, thereby preserving the local crowding environment.

\section{TRGB Measurement Methodology}
This section details the methodology used to identify and measure the TRGB in each galaxy, including a novel, blinded analysis framework and the spatial, color, and edge-detection techniques employed.

\subsection{Double Blind Approach}\label{double_blind}

Blind analysis is a strategy for reducing potential bias in precision measurements, particularly in cases where prior knowledge could influence the results. In the context of TRGB distance determinations, small assumptions about expected magnitudes—especially for galaxies with prior distance estimates or well-observed supernovae—may affect the fitting process in subtle ways. To help guard against such effects, we implemented a blind analysis framework in which the true TRGB magnitude was hidden during edge detection, following practices similar to those described by \citet{fre25} and \citet{hoy24}.

To implement the blind analysis, we applied random photometric offsets---on the order of a few tenths of magnitudes---to the photometry of each galaxy. 
These offsets were assigned individually, such that each galaxy received a distinct shift, rather than a uniform adjustment across the sample.
This preserved the internal structure of the luminosity function in each galaxy, while obscuring the absolute scale. All TRGB measurements were carried out in this blinded space, where neither the zero-point nor any external distance calibration was accessible.

Three independent researchers (BFM, ISJ\footnote{ISJ applied photometric offsets to the dataset. The TRGB measurements were carried out several months after the offsets were introduced, without clear knowledge of the individual offsets  ($N=26$), ensuring effective blinding.}, and TJH) performed the TRGB detection using this blinded dataset. 
Each aspect of TRGB distance measurement downstream of photometry---including choices of spatial selection, color selection, or the edge detection algorithm---was carried out independently by each researcher without guidance from known distances or expected TRGB magnitudes. 
The researchers only shared their methodological choices with each other after all measurements were complete.

\begin{figure}
    \centering
    \includegraphics[width=0.95\linewidth]{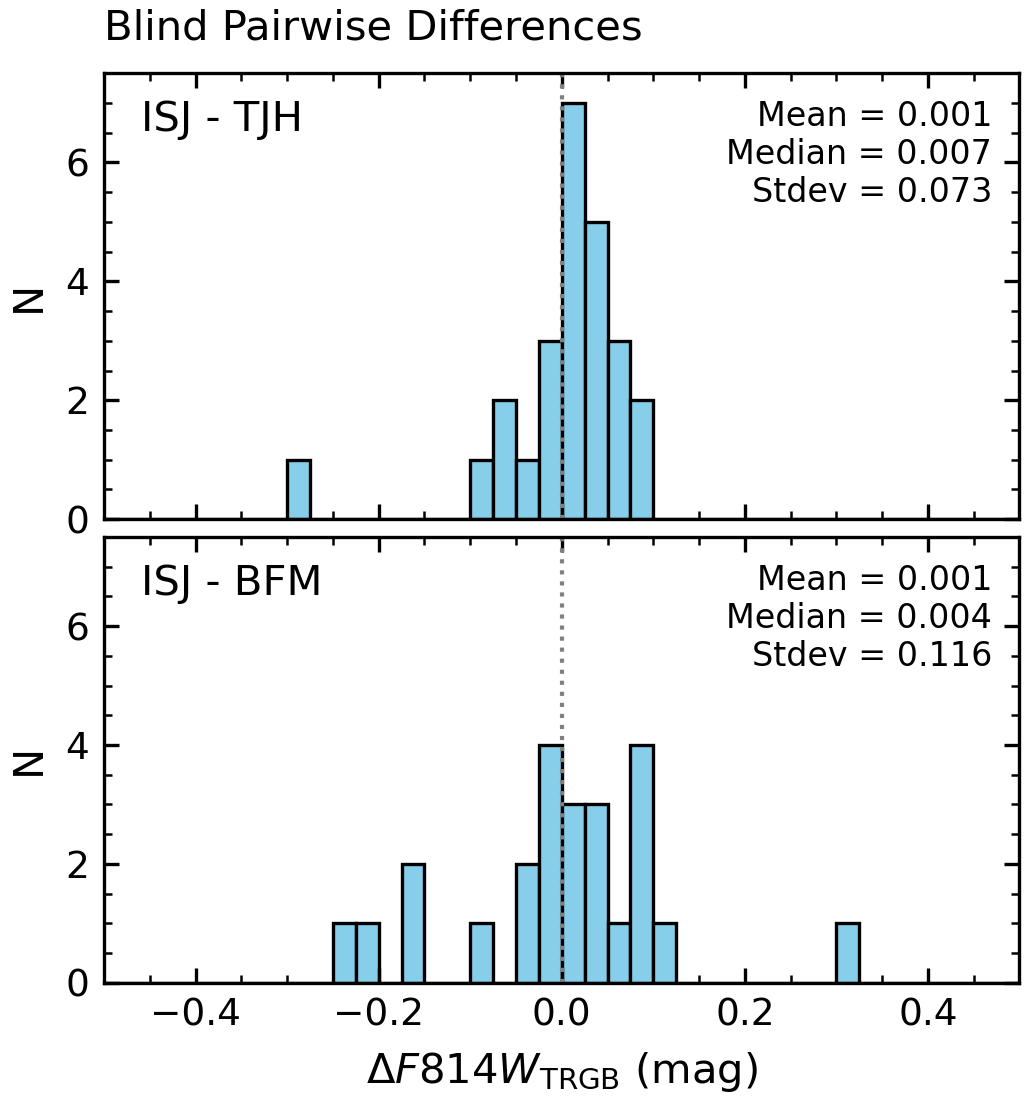}
    \caption{Pairwise differences among the blind F814W TRGB measurements
by three researchers. The top and bottom panels show
ISJ $-$ TJH and ISJ $-$ BFM, respectively.
Dotted vertical lines mark zero difference.
The mean, median, and standard deviation of each distribution
are given in the upper right of each panel.}
    \label{fig:blinded_compare}
\end{figure}

Despite these independent approaches, the blinded TRGB measurements were found to be in excellent agreement.
Figure \ref{fig:blinded_compare} shows the histograms of each pairwise comparison drawn from the three independent sets of measurements (ISJ, TJH, BFM).
The mean and median discrepancies between the independent measurements are at the level of 0.01~mag, with a dispersion of $\sim$0.1~mag. 
For 16 of the galaxies compared, the standard deviation of the independent measurements was below 0.06~mag.
A small subset of the galaxies exhibited relatively larger discrepancies.
These cases were examined in detail in discussion, during which the methods and choices of each independent researcher were compared. In particular, we discussed ``odd-one-out'' cases where two sets of measurements agreed very well ($<0.05$~mag) while a third was highly discrepant ($>0.15$~mag). 
NGC\,3370 was the only galaxy for which the initial independent measurements remained ambiguous after these discussions. We therefore examined this galaxy further, as described in Appendix~\ref{N3370_TRGB}.
In light of the excellent agreement, we adopted the ISJ methodological choices for the final distance measurements, which are described in detail in the remainder of this section.

The TRGB distance measurements of this section inherently contained a second layer of blinding from cosmology because they were conducted entirely independently of any knowledge of an ongoing SNe~Ia analysis \companioncite{dha26}.
The TRGB distances and SN~Ia analysis were combined
to determine $H_0$ only after both analyses had been
completed and finalized independently.

\subsection{Spatial Selection}

Spatial selection helps isolate RGB populations suitable
for reliable TRGB measurements.
The most favorable conditions arise when the sample is dominated by old, metal-poor RGB stars, with minimal contamination from younger, evolved populations such as AGB stars and red helium-burning stars. 
Fortunately, most galaxies exhibit a radial population gradient shaped by their star formation histories: younger, more metal-rich stars tend to reside in the disk regions, while older, metal-poor populations become increasingly dominant in the outer parts. 
This makes the stellar halo 
 a preferred location for TRGB measurements. 
In addition to improved population purity, halo fields offer reduced internal extinction and lower stellar crowding, both of which enhance photometric accuracy.

In practice, the spatial selection is constrained by both the structure of individual galaxies and the limitations of the observational dataset. 
The ACS/WFC instrument has a limited field of view, and the location of available imaging is sometimes determined by prior program goals. 
Although surface brightness can serve as a distance-independent metric for identifying halo regions, measuring surface brightness profiles deep enough to trace the stellar halo remains observationally challenging \citep[e.g.,][]{abr14, wat16, tru16}. 
Furthermore, galaxy halos vary widely in their properties -- differences in metallicity gradients, stellar density profiles, and substructure all contribute to shaping the underlying RGB population \citep[e.g.,][]{mon16, har17}.
In some low-mass disk galaxies, extended halos may be poorly developed or altogether absent \citep[e.g., ][]{mih13, van14, jan21}. 
These factors make it difficult to define a universal spatial selection criterion and instead require case-by-case evaluation when identifying optimal fields for TRGB analysis.

\begin{deluxetable}{lccrr}
\tabletypesize{\small}
\tablewidth{0pt}
\tablecaption{Adopted Galaxy Centers and Geometry for TRGB Spatial Selection
\label{tab:galaxy_geometry}}
\tablehead{
\colhead{Galaxy} &
\colhead{R.A.} &
\colhead{Decl.} &
\colhead{PA} &
\colhead{Incl.} \\
\colhead{} &
\colhead{(hh:mm:ss)} &
\colhead{(dd:mm:ss)} &
\colhead{(deg)} &
\colhead{(deg)}
}
\startdata
M66     & 11:20:14.964 & $+$12:59:29.54 & 168.1 & 67.5 \\
M85     & 12:25:24.108 & $+$18:11:29.35 & \nodata & \nodata \\
M96     & 10:46:45.740 & $+$11:49:11.80 &   4.6 & 51.1 \\
M101    & 14:03:12.544 & $+$54:20:56.22 &   0.0 &  0.0 \\
N1309 & 03:22:06.560 & $-$15:24:00.20 & 175.0 & 21.2 \\
N1316 & 03:22:41.718 & $-$37:12:29.62 &  \nodata & \nodata \\
N1365 & 03:33:36.372 & $-$36:08:25.45 &  23.4 & 62.6 \\
N1404 & 03:38:51.920 & $-$35:35:39.80 & 163.4 & 44.7 \\
N1448 & 03:44:31.920 & $-$44:38:41.40 &  41.7 & 86.4 \\
N1559 & 04:17:35.770 & $-$62:47:01.20 &  62.9 & 59.9 \\
N3021 & 09:50:57.150 & $+$33:33:13.06 & 109.7 & 55.7 \\
N3370 & 10:47:04.051 & $+$17:16:25.04 & 146.5 & 56.2 \\
N3972 & 11:55:45.090 & $+$55:19:14.67 & 117.5 & 81.1 \\
N3982 & 11:56:28.129 & $+$55:07:30.86 & 150.0 &  0.0 \\
N4038 & 12:01:53.010 & $-$18:52:03.40 & \nodata & \nodata \\
N4414 & 12:26:27.100 & $+$31:13:24.70 & 162.3 & 56.6 \\
N4424 & 12:27:11.611 & $+$09:25:14.41 &  95.2 & 64.5 \\
N4457 & 12:28:59.010 & $+$03:34:14.10 &  78.5 & 34.7 \\
N4526 & 12:34:03.085 & $+$07:41:58.29 & 110.0 & 80.0 \\
N4527 & 12:34:08.421 & $+$02:39:13.19 &  69.5 & 81.2 \\
N4536 & 12:34:27.050 & $+$02:11:17.29 & 120.7 & 73.1 \\
N4639 & 12:42:52.387 & $+$13:15:26.63 & 120.0 & 51.0 \\
N4666 & 12:45:08.592 & $-$00:27:42.79 &  40.6 & 69.6 \\
N5643 & 14:32:40.744 & $-$44:10:27.86 &  98.1 & 29.6 \\
N7250 & 22:18:17.800 & $+$40:33:44.60 & 159.7 & 65.0 \\
N7814 & 00:03:14.890 & $+$16:08:43.50 & 134.5 & 60.0 \\
\enddata
\tablecomments{
The position angles (PA) and inclination parameters (Incl.)
are the adopted values used to define the spatial-selection
ellipses, with an axis ratio $b/a=\cos i$.
For M85 and NGC\,1316, we adopted circular geometry
rather than an elliptical model because of their
interaction signatures and prominent tidal structures.
}
\end{deluxetable}

To evaluate the robustness of the TRGB measurement with respect to spatial selection, we explored a two-dimensional parameter space defined by spatial cut and TRGB magnitude. 
The adopted galaxy centers, position angles, and inclination
parameters used to define the elliptical semi-major-axis (SMA)
coordinate are listed in Table~\ref{tab:galaxy_geometry}.
For each galaxy, we analyzed subsets of stars located in progressively more halo-dominated outer regions and compared the resulting TRGB measurements. 
This procedure, similar to the approach adopted by \citet{hoy21}, enables us to test for potential systematic biases driven by population gradients or local substructure and provides an internal consistency check on the stability of the final distance measurements.

Selecting more distant regions does not always
improve the TRGB measurement, however.
At large galactocentric radii, galaxy RGB stars
can become sparse relative to contaminants,
making an outer spatial boundary necessary.
For NGC\,3982, we adopted an outer boundary
at $\mathrm{SMA}=2\farcm5$ based on the radial
density profile of RGB candidates and the CMDs.
The analysis supporting this choice is presented
in Appendix~\ref{N3982_TRGB}.
For the interacting system NGC\,4038/39, a single
elliptical geometry is not well defined, and the ACS
field primarily samples a tidal tail.
We therefore used the local F814W background rather
than the SMA coordinate to define the spatial selection.

\subsection{Color Selection}

The RGB is a red-slanted feature in the CMD at the wavelengths of our observations.
Optimizing the color window around this sequence is crucial for maximizing the SNR of the TRGB detection. 
A well-chosen color selection minimizes contamination from non-RGB sources, including unresolved background galaxies (typically blue\footnote{Figure 7 of \citet{jan15} shows a point-source CMD of the Hubble Extreme Deep Field. The detected sources are primarily unresolved background galaxies in the ACS imaging.}) and evolved stellar populations such as AGB stars, which tend to occupy the redder regions of the CMD.

We focused on the blue portion of the RGB for a couple of reasons. First, theoretical models and empirical studies show that the TRGB luminosity in the $I$-band becomes increasingly sensitive to metallicity at the red (metal-rich) end of the RGB \citep[e.g.,][]{bel08, jan17b, ser17}. By selecting stars on the blue (metal-poor) side, we mitigate this dependence and ensure that the TRGB edge remains sharp and well-defined. Second, this choice maintains consistency with the empirical calibration of the TRGB absolute magnitude, which is typically derived using metal-poor populations such as those in NGC\,4258 and the LMC. 
Limiting the sample to blue RGB stars therefore reduces the need for metallicity-dependent corrections and ensures a more direct application of the calibration.

To isolate the RGB population, we applied color cuts in the CMDs. 
We defined a color window centered on the blue edge of the RGB locus and extended it conservatively toward redder colors to include stars with moderate metallicity, while excluding regions populated by young stars, red helium-burning stars, and AGB stars. 
 Extremely blue stars, which are unlikely to be RGB members, were also excluded. 
 The adopted color-selection regions are shown in
Figure~\ref{fig_cmd} for three representative galaxies
and in Appendix~\ref{CMDs_all targets} for the remaining
sample.

The double-blind analysis described in
Section~\ref{double_blind} provided a consistency check
across different color selections.
The three researchers independently adopted their own
RGB color-selection criteria, and their TRGB measurements
agreed on average to within 0.01~mag.
This agreement suggests that the differences in color
selection had little effect on the overall
TRGB distance scale.

\subsection{Edge Detection}\label{sec:edge_detection}

One of the earliest TRGB detection methods used a Sobel filter, [--2,0,+2], to compute the first derivative of the binned luminosity function 
\citep{lee93}.
This technique has served as the foundation for
a variety of edge-detection techniques that have since been developed 
to automate and refine this process.
Variants have included kernel modifications that weight neighboring bins differently \citep[e.g.,][]{mad95, mad09, jan17a, gor18, mad23}, smoothing algorithms to reduce noise sensitivity \citep[e.g.,][]{sak96, hat17}, logarithmic transformations of the luminosity function to better account for its approximate power-law shape \citep[e.g.,][]{men02, mag08}, and the use of second-derivative operators \citep[e.g.,][]{cio00, gro19}\footnote{
For a smooth luminosity function, a local maximum
in its first derivative occurs where its second
derivative crosses zero.
The two approaches are therefore related,
although their discrete implementations and smoothing
procedures can yield different edge locations.
}

While each method aims to improve robustness under different conditions, it is important to recognize that they do not always yield identical results -- despite targeting the same physical feature. 
The TRGB is, by definition, a singular astrophysical threshold, and methodological choices should not significantly shift its inferred location.

This issue was explored in the early phase of the CCHP, notably by \citet{hat17} and \citet{jan18}.
Their analysis showed that when the TRGB signal is strong -- as in the Local Group galaxy IC\,1613 -- the results from different edge-detection algorithms converge reliably. 
However, in more distant galaxies (e.g., NGC\,1365), where the luminosity function becomes noisier and the TRGB signal weaker, discrepancies between methods begin to emerge -- even when applied to the same dataset.

These findings underscore the importance of validating edge-detection results with care, particularly under challenging observational conditions. 
Despite the widespread use of edge-detection techniques, no single algorithm has been shown to systematically outperform others across a broad range of datasets. 
Moreover, photometric biases at faint magnitudes -- common in low-SNR or crowded environments -- can introduce systematic offsets that directly affect TRGB localization. This adds further complexity: even an ideal edge-detection algorithm would remain limited by the quality and bias characteristics of the underlying photometry. 
Tests of the full measurement procedure are therefore
needed to assess the combined effects of photometric
biases and edge detection.

This situation is analogous to the case of stellar photometry, where no single set of parameters can be universally applied to yield optimal results across diverse fields and observing conditions. 
One powerful strategy for addressing this issue -- originally developed to validate photometry pipelines -- is the artificial star test framework \citep{ste88}. 
This concept can be extended to TRGB detection via the artificial star luminosity function (ASLF) approach introduced in \citet{hat17}.

The ASLF method constructs a synthetic $I$-band luminosity function from recovered artificial stars, using the same photometric conditions, crowding, and selection criteria as the real data. 
Because the input TRGB magnitude is known by construction, the ASLF provides a controlled test environment. 
Edge-detection algorithms can be applied directly to these synthetic luminosity functions to evaluate both random and systematic errors in TRGB recovery. 
The strength of the ASLF approach lies in its ability
to incorporate field-specific photometric errors,
biases, and incompleteness, while allowing different
edge-detection algorithms to be tested
and their recovery biases and uncertainties
to be quantified and corrected.

It is worth mentioning that the ASLF approach, while highly realistic, comes with significant computational cost.
Constructing an ASLF requires injecting a large number of artificial stars that follow a steep ``power-law'' distribution, spanning a range extending more than 1~mag below the TRGB. 
This depth is essential because, although these faint stars contribute little individually, their cumulative effect can influence the edge structure and must be accurately modeled.
Additionally, the total number of recovered artificial stars must exceed the real star count by several times to enable robust error estimation through bootstrap resampling.

Despite its time-intensive nature, we adopted the ASLF approach to achieve the robust determination of the TRGB and its associated errors. 
We measured the TRGB using an unweighted Sobel kernel
applied to the luminosity function, $\Phi(m)$,
smoothed using Gaussian-windowed, locally weighted
scatterplot smoothing (GLOESS):

\[
E(m_i) = \Phi(m_{i+1}) - \Phi(m_{i-1}).
\]

We evaluated the detection procedure using 1,000 ASLF
realizations to estimate the random uncertainty
and the offset between the input and recovered tips.
We applied the resulting offset correction
to the measured TRGB magnitude.
The selection of the smoothing scale and the ASLF
diagnostics are described in
Section~\ref{sec:cmd_trgb}.

\section{TRGB Detection and Distance Determination}

This section describes how we identify the TRGB from real data, 
assess its uncertainties, 
and convert the measured TRGB magnitudes into distance moduli for all galaxies in our sample.

\subsection{CMDs and TRGB Detection} \label{sec:cmd_trgb}

\begin{figure*}[ht]
\centering
\includegraphics[scale=0.7]{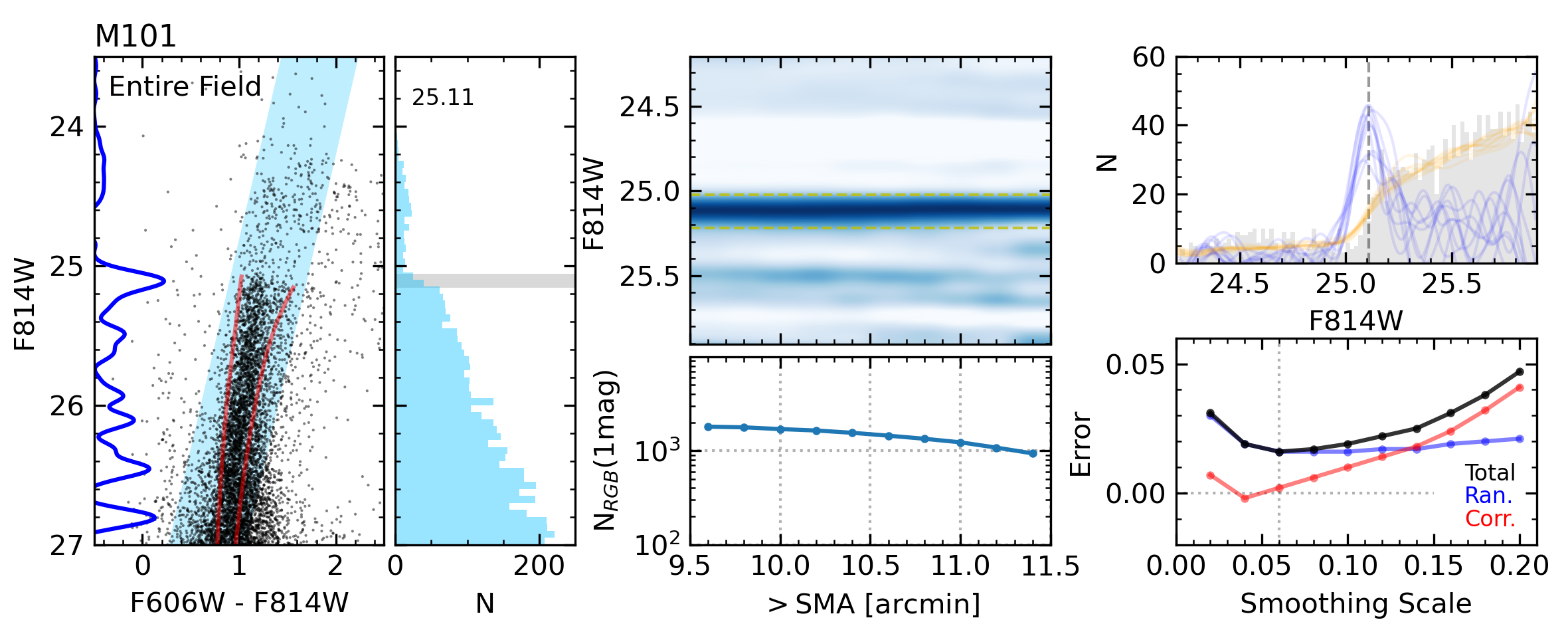}\\[3pt]
\includegraphics[scale=0.7]{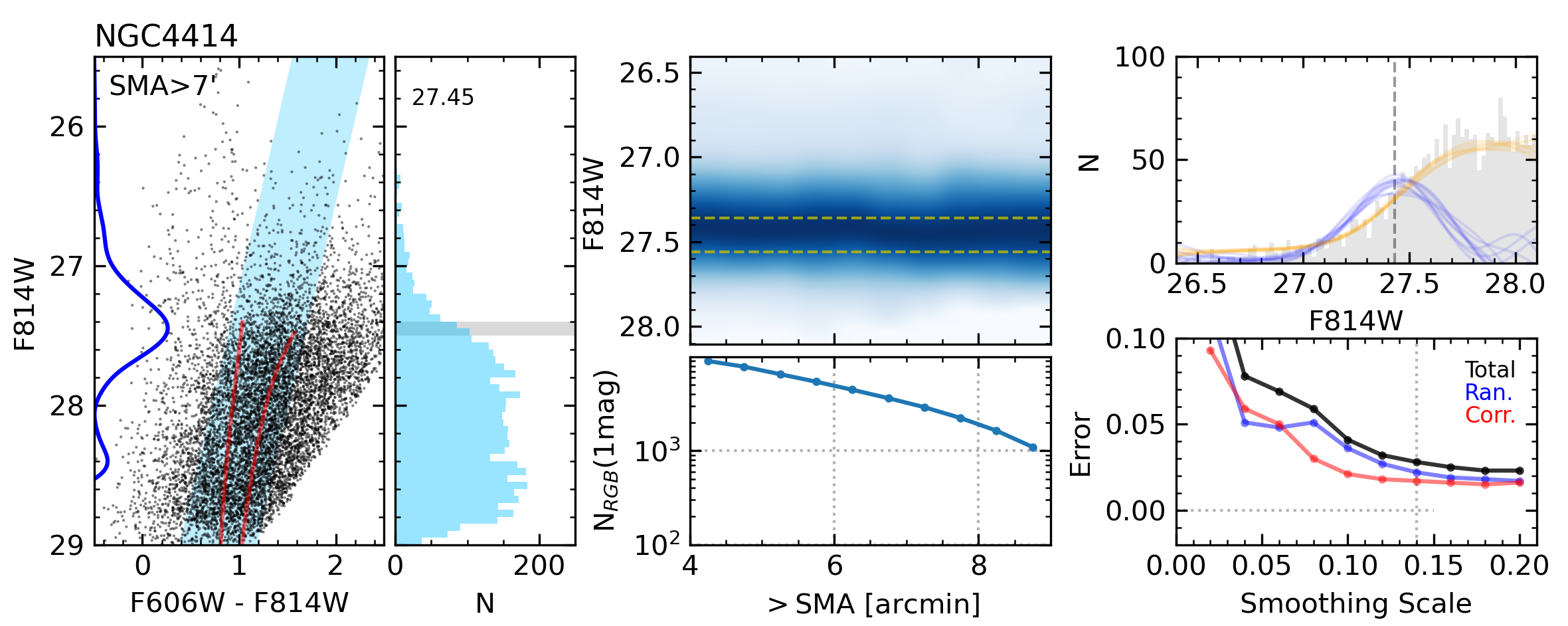}\\[3pt]
\includegraphics[scale=0.7]{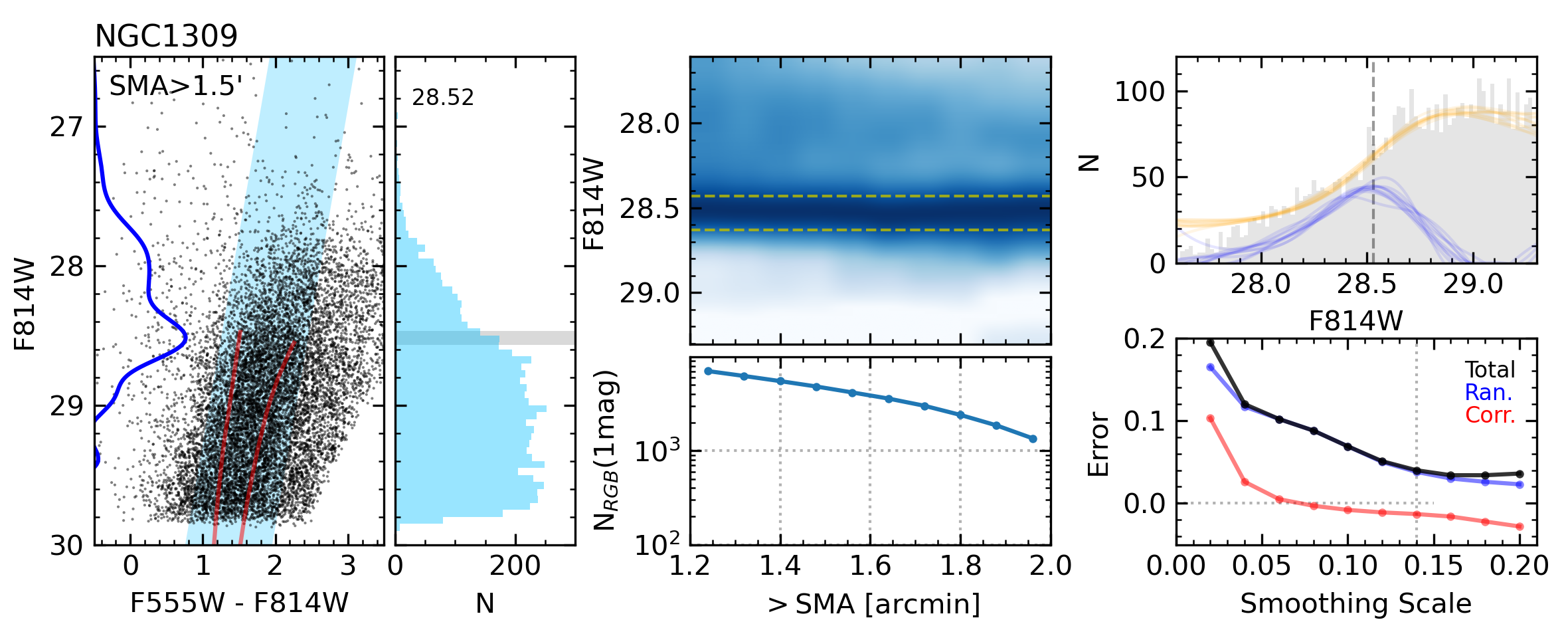}\\[3pt]
\caption{
CMDs and TRGB diagnostics for M101 (top),
NGC 4414 (middle), and NGC 1309 (bottom).
In the left panels, we plot F814W versus color
for stars in the indicated spatial selection.
The cyan band denotes the adopted color window used
to isolate metal-poor RGB stars, and we display both
their luminosity function (histogram)
and edge-detection response (blue curve).
For reference, PARSEC isochrones of the same age
(10~Gyr) and two representative metallicities
($[M/H] = -2.0$ and $-0.7$~dex)
are plotted as red curves.
The middle column shows
the spatial dependence of the TRGB detection:
the upper panels present the edge-response maps
as a function of magnitude and the inner radial boundary.
For each boundary, stars at larger radii are selected,
while the lower panels show the number of selected
RGB stars within one magnitude below the TRGB.
The right column
presents the ASLF diagnostics.
The upper panels display the luminosity function
of real stars (gray) together with five realizations
of the artificial-star luminosity functions
(ASLFs; yellow) and their corresponding
edge-detection responses (blue).
The lower panels show the ASLF recovery offset
(red; recovered minus input) and random uncertainty
(blue) as functions of smoothing scale.
Black points show their quadrature sum,
and the vertical line marks the adopted smoothing scale.
}
\label{fig_cmd}
\end{figure*}

Figure \ref{fig_cmd} shows the CMDs and TRGB detections for three representative galaxies in our sample: M101, the nearest system (d $\sim6.7$~Mpc); NGC\,1309, the most distant (d $\sim32$~Mpc); and NGC\,4414, which lies at an intermediate distance (d $\sim19$~Mpc).
The corresponding CMDs and TRGB diagnostics for the remaining galaxies are presented in Appendix~\ref{CMDs_all targets}.

The CMDs show well-populated red giant branches (RGBs),
with the TRGB appearing as a discontinuity
in the corresponding luminosity functions.
The sharpness of this feature varies among galaxies,
depending on photometric quality and the underlying
stellar populations.
Sources brighter than the TRGB include AGB stars,
while those bluer than the RGB include main-sequence stars,
core helium-burning stars, and unresolved background
galaxies.\footnote{
See also the schematic summary of optical CMDs
in Figure~6 of \citet{rad11}.
}

The red curves in each CMD show PARSEC isochrones
\citep{bre12} for an age of 10~Gyr and metallicities
of $[M/H]=-2.0$ and $-0.7$\footnote{Comparable to 47~Tuc in the Milky Way.}.
These isochrones provide a reference for selecting
the blue, relatively metal-poor portion of the RGB,
where the $I$-band TRGB luminosity depends only weakly
on metallicity \citep{lee93}.
The adopted color-selection region is indicated
by the cyan band.
Stars within this region are used to construct
the luminosity function (cyan histogram)
and the corresponding edge-detection response
(blue curve).
The measured TRGB magnitude is marked in each panel.

The middle panels show the edge-detection response
as a function of magnitude and the inner spatial boundary,
typically defined by the elliptical semi-major axis.
For each boundary, we select stars at larger
galactocentric radii and calculate the edge response
from their luminosity function.
This diagnostic, following \citet{hoy21}, allows us
to examine the stability of the TRGB detection
across different spatial selections.
The lower panels show the number of selected RGB stars
within one magnitude below the TRGB
for each spatial selection.

The inner regions generally provide better statistics owing to their higher stellar densities, but they also have a greater likelihood of contamination from younger stellar populations that can bias the TRGB measurement. 
Conversely, the outer regions typically contain cleaner, more dominant RGB populations, though the measurements in these areas suffer from larger uncertainties due to small-number statistics. 
There is no strict threshold for the number of RGB stars
required for a robust TRGB measurement;
the requirement depends on the underlying stellar populations
and the photometric quality, as explored in the simulations
of \citet{mad23}.
For example, high-quality photometry (e.g., M101) allows reliable TRGB detection with relatively few stars, whereas more distant galaxies with larger photometric errors (e.g., NGC\,1309) generally require larger samples. Nevertheless, we find that the TRGB measurements are generally stable across a wide range of spatial selections.

The right panels illustrate the ASLF tests used
to estimate recovery offsets and random uncertainties,
following the approach adopted in the CCHP analyses
\citep{hat17, fre19}.
We constructed ASLFs with a known input TRGB magnitude
to reproduce the shape of the observed luminosity function
(gray histogram).
The upper panels show five ASLF realizations
(yellow curves) and their edge-detection responses
(blue curves).

For each smoothing scale, we generated 1,000 realizations
and fitted a Gaussian to the distribution
of recovered TRGB magnitudes.
We define the ASLF correction as the median difference
between the input and recovered magnitudes,
$\Delta_{\rm ASLF}=m_{\rm recovered}-m_{\rm input}$.
This offset is subtracted from the observed TRGB magnitude.
The dispersion of the recovered magnitudes provides
the random uncertainty ($\sigma_{\rm ran}$).
We repeated this procedure over smoothing scales
from 0.02 to 0.20~mag, as shown in the lower panels.

We selected the smoothing scale by considering
the quadrature sum of the random uncertainty
and the ASLF recovery offset.
When this quantity exhibits a clear minimum,
as in M101, we adopt the corresponding smoothing scale.
When it instead approaches a broad plateau,
as in NGC\,4414 and NGC\,1309,
we adopt a relatively small smoothing scale
within that plateau to avoid excessive smoothing
while maintaining stable recovery statistics.

%%%%%%%%%%%%%%%%%%%%%%%
% Figure 4
%%%%%%%%%%%%%%%%%%%%%%%

\subsection{TRGB Distance Determination and Error Budget}\label{sec:distance_errors}

Table~\ref{tab:trgb} summarizes the TRGB measurements
for all 26 galaxies in our sample.
The adopted smoothing scales range from 0.06 to 0.14~mag.
The corresponding random uncertainties and ASLF recovery
offsets are also listed.
These offsets, defined as recovered minus input,
range from $-0.042$ to $+0.042$~mag,
with a mean of $+0.007$~mag
and a median of $+0.004$~mag.
Although the mean ASLF offset is small, the offsets
for individual galaxies are not always negligible.
We therefore subtract these offsets from the measured
TRGB magnitudes and adopt the corrected values
as our final measurements.

We evaluated additional uncertainties associated
with the choices made in the TRGB analysis.
To assess the sensitivity to smoothing,
we repeated the measurements over smoothing scales
from 0.06 to 0.14~mag, applying the corresponding
ASLF offset correction at each scale.
We adopted the standard deviation of the corrected
TRGB magnitudes as the smoothing-scale uncertainty.

We also evaluated uncertainties associated
with the RGB color-selection window.
We repeated the TRGB measurements with color windows
broadened and narrowed by 0.1~mag and adopted
the standard deviation of the resulting TRGB magnitudes
as the color-selection uncertainty.
We separately varied the slope of the selection window
by $\pm0.5$~mag~mag$^{-1}$ and adopted the standard
deviation of the resulting measurements
as the slope-selection uncertainty.
For M85, we included an additional uncertainty
of 0.1~mag to account for possible contamination
from the nearby companion galaxy NGC\,4394.

We calculated the total uncertainty in the TRGB magnitude
by adding the following contributions in quadrature:
the random uncertainty from the ASLF tests,
the uncertainties associated with smoothing
and RGB color selection, including the selection-window
slope, a spatial-selection uncertainty of 0.02~mag,
an aperture-correction uncertainty of 0.01~mag,
and an STScI photometric zero-point uncertainty
of 0.02~mag.
The resulting uncertainties are listed
as $\sigma_{\rm total}$ in Table~\ref{tab:trgb}.

We adopted Milky Way foreground extinction values
from NED based on the recalibration of \citet{sch11},
which assumes the \citet{fit99} reddening law
with $R_V=3.1$.
For each galaxy, we adopted an extinction uncertainty
of 15\% of $A_{F814W}$, with a minimum of 0.01~mag.
This uncertainty was included when calculating
the distance-modulus uncertainty.

We calculated the extinction-corrected distance modulus as

\[
(m-M)_0
= F814W_{\rm TRGB,corr}-A_{F814W}-M_{\rm TRGB},
\]

where $F814W_{\rm TRGB,corr}$ is the ASLF-corrected
apparent TRGB magnitude.
We adopted the TRGB absolute-magnitude calibration
of \citet{fre21},
$M_{\rm TRGB}^{F814W}=-4.049 \pm 0.038$~mag.
The calibration uncertainty of 0.038~mag
is common to all galaxies in our sample.
This calibration combines four anchors:
\begin{itemize}
    \item NGC\,4258 \citep[$-4.050 \pm 0.056$~mag, ][]{jan21},
    \item Milky Way globular clusters \citep[$-4.063 \pm 0.103$~mag, ][]{cer20},
    \item the LMC \citep[$-4.045 \pm 0.036$~mag, ][]{hoy23}, and
    \item the SMC \citep[$-4.057 \pm 0.050$~mag, ][]{hoy23}.
\end{itemize}
The quoted uncertainties combine the statistical
and systematic contributions in quadrature.

\begin{deluxetable*}{lcccrccccc}
\tabletypesize{\footnotesize}
\tablecaption{TRGB Distances and Error Budget\label{tab:trgb}}
\tablehead{
\colhead{Galaxy} &
\colhead{$F814W_{\rm TRGB}$} &
\colhead{$S_{\rm opt}$} &
\colhead{$\sigma_{\rm ran}$} &
\colhead{$\Delta_{\rm ASLF}$} &
\colhead{$F814W_{\rm TRGB}$} &
\colhead{$\sigma_{\rm total}$\tablenotemark{b}} &
\colhead{$A_{F814W}$} &
\colhead{$(m-M)_0$} &
\colhead{$\sigma_{DM}$} \\
\colhead{} &
\colhead{(measured)} &
\colhead{} &
\colhead{} &
\colhead{} &
\colhead{(offset-corrected)} &
\colhead{} &
\colhead{} &
\colhead{} &
\colhead{}
}
\startdata
M101  & 25.111 & 0.06 & 0.016 & 0.002      & 25.109 & 0.036 & 0.013 & 29.145 & 0.053 \\
M66   & 26.237 & 0.10 & 0.016 & 0.001      & 26.236 & 0.043 & 0.051 & 30.234 & 0.058 \\
M85   & 27.134 & 0.10 & 0.022 & 0.032      & 27.102 & 0.108 & 0.046 & 31.105 & 0.115 \\
M96   & 26.315 & 0.10 & 0.022 & 0.004      & 26.311 & 0.045 & 0.038 & 30.322 & 0.060 \\
N1309 & 28.523 & 0.14 & 0.038 & $-0.013$   & 28.536 & 0.062 & 0.061 & 32.524 & 0.074 \\
N1316 & 27.488 & 0.08 & 0.021 & 0.039    & 27.449 & 0.073 & 0.032 & 31.466 & 0.083 \\
N1365 & 27.449 & 0.10 & 0.027 & 0.032    & 27.417 & 0.044 & 0.031 & 31.435 & 0.059 \\
N1404 & 27.413 & 0.14 & 0.024 & 0.041    & 27.372 & 0.086 & 0.017 & 31.404 & 0.094 \\
N1448 & 27.352 & 0.08 & 0.027 & 0.038    & 27.314 & 0.047 & 0.022 & 31.341 & 0.061 \\
N1559 & 27.535 & 0.12 & 0.018 & 0.042    & 27.493 & 0.037 & 0.046 & 31.496 & 0.054 \\
N3021 & 28.204 & 0.14 & 0.024 & $-0.041$ & 28.245 & 0.041 & 0.021 & 32.273 & 0.057 \\
N3370 & 28.169 & 0.12 & 0.020 & $-0.039$ & 28.208 & 0.049 & 0.047 & 32.210 & 0.063 \\
N3972 & 27.646 & 0.14 & 0.019 & $-0.006$ & 27.652 & 0.053 & 0.021 & 31.680 & 0.066 \\
N3982 & 27.727 & 0.12 & 0.036 & $-0.009$ & 27.736 & 0.054 & 0.021 & 31.764 & 0.067 \\
N4038 & 27.739 & 0.14 & 0.022 & $-0.042$ & 27.781 & 0.066 & 0.071 & 31.759 & 0.077 \\
N4414 & 27.448 & 0.14 & 0.022 & 0.017    & 27.431 & 0.046 & 0.030 & 31.450 & 0.061 \\
N4424 & 26.934 & 0.10 & 0.023 & 0.014    & 26.920 & 0.040 & 0.032 & 30.937 & 0.056 \\
N4457 & 27.165 & 0.12 & 0.020 & 0.004    & 27.161 & 0.048 & 0.033 & 31.177 & 0.062 \\
N4526 & 26.959 & 0.10 & 0.015 & 0.002    & 26.957 & 0.043 & 0.034 & 30.972 & 0.058 \\
N4527 & 26.813 & 0.12 & 0.023 & 0.017    & 26.796 & 0.067 & 0.033 & 30.812 & 0.078 \\
N4536 & 27.000 & 0.14 & 0.016 & $-0.009$ & 27.009 & 0.039 & 0.028 & 31.030 & 0.055 \\
N4639 & 27.750 & 0.12 & 0.029 & 0.004    & 27.746 & 0.048 & 0.040 & 31.755 & 0.062 \\
N4666 & 26.879 & 0.14 & 0.021 & 0.005    & 26.874 & 0.053 & 0.038 & 30.885 & 0.066 \\
N5643 & 26.770 & 0.10 & 0.020 & 0.000    & 26.770 & 0.038 & 0.257 & 30.562 & 0.066 \\
N7250 & 27.774 & 0.12 & 0.023 & 0.027    & 27.747 & 0.043 & 0.234 & 31.562 & 0.067 \\
N7814 & 26.931 & 0.08 & 0.019 & 0.019    & 26.912 & 0.060 & 0.068 & 30.893 & 0.072 \\
\enddata

\tablenotetext{a}{
Column descriptions: (1) Galaxy name;
(2) measured TRGB magnitude in F814W;
(3) optimal smoothing scale $S_{\rm opt}$ used in the edge detection;
(4) random uncertainty estimated from ASLFs;
(5) ASLF offset correction, $\Delta_{\rm ASLF}$;
(6) ASLF-corrected TRGB magnitude;
(7) total TRGB uncertainty in quadrature;
(8) Galactic extinction in F814W;
(9) extinction-corrected distance modulus $(m-M)_0$; and
(10) distance-modulus uncertainty.
}

\tablenotetext{b}{
Quadrature sum of $\sigma_{\rm ran}$,
the choice of smoothing scale, color and spatial selection,
aperture corrections, and the STScI photometric zero points.
}
\end{deluxetable*}

\section{Discussion}
With the TRGB distances in hand, we now evaluate their implications for the distance scale and the inferred value of $H_0$ (Section~\ref{sec:h0}). 
We then compare our results with previous TRGB- and Cepheid-based measurements  (Section~\ref{sec:comparison}) and highlight several galaxies where the TRGB determination is intrinsically more challenging (Section~\ref{sec:most_distant}). 
We also consider the degree to which sample selection in SNe Ia surveys may influence the calibration and, in turn, the inferred value of $H_0$ (Section~\ref{sample_effect}).

\subsection{Implications for the Calibration of $H_0$}\label{sec:h0}

Our TRGB distances provide  the basis for calibrating the absolute magnitude of SNe~Ia in our calibrator sample. 
Once calibrated, these SNe~Ia can be applied to a Hubble-flow sample observed on the same photometric system, enabling a determination of $H_0$ that relies 
entirely on the TRGB distance ladder.

A comprehensive analysis of the SN~Ia calibration based on the TRGB distances derived in this work is presented in \companioncite{dha26}.
Using the TRGB distances from J26 (this work), they calibrate a  set of 27 nearby SNe~Ia  and apply this calibration to a  Hubble-flow sample of $\sim$157 SNe~Ia in the redshift range $0.015 < z < 0.06$. 
They investigate the  
sensitivity of the SN~Ia rung of the distance ladder to a broad suite of modeling choices, 
including  five light-curve fitters (SALT2, SALT3, Dovekie, BayeSN, and SNooPy), 
two photometric calibration  networks (Fragilistic and Dovekie), 
multiple filter combinations, two Galactic dust maps, 
and two  prescriptions for peculiar-velocity uncertainties.

Marginalizing over these systematic variations, \companioncite{dha26} obtain a TRGB-anchored SN~Ia  absolute magnitude and infer a value of the Hubble constant,
\[
\begin{aligned}
H_0 ={}& 68.65 \pm 0.98~{\rm (stat)}
                  \pm 1.21~{\rm (sys, SN)} \\
       & \pm 1.2~{\rm (sys, TRGB)}
         ~\mathrm{km\,s^{-1}\,Mpc^{-1}}.
\end{aligned}
\]
The statistical term reflects uncertainties arising from the finite calibrator and Hubble-flow  samples; 
the SN systematic term represents the spread induced by the wide range of SN~Ia modeling choices; 
and the TRGB term accounts for the uncertainty in the TRGB zero point adopted here.

\subsection{Dependence of TRGB Measurements on Edge-Detection Weighting}\label{sec:wei_unwei}

Section~\ref{sec:edge_detection} introduced the edge-detection
methods and the ASLF tests used to quantify
TRGB recovery offsets.
Here, we compare unweighted and weighted edge detection
for our sample of 26 galaxies and examine
whether the ASLF-derived corrections account
for the differences in their measured TRGB magnitudes.

We compare two edge detectors: the simple unweighted
detector adopted in this study and the Poisson-noise-weighted
detector described by \citet{hat17, hoy21},
which was used in the CCHP \citep{fre19}.
For each detector, we measured the apparent TRGB magnitudes
and used ASLF tests to estimate the recovery offsets.
We kept the stellar selections and smoothing scales
the same for both detectors.

\begin{figure}
    \centering
    \includegraphics[width=0.95\linewidth]{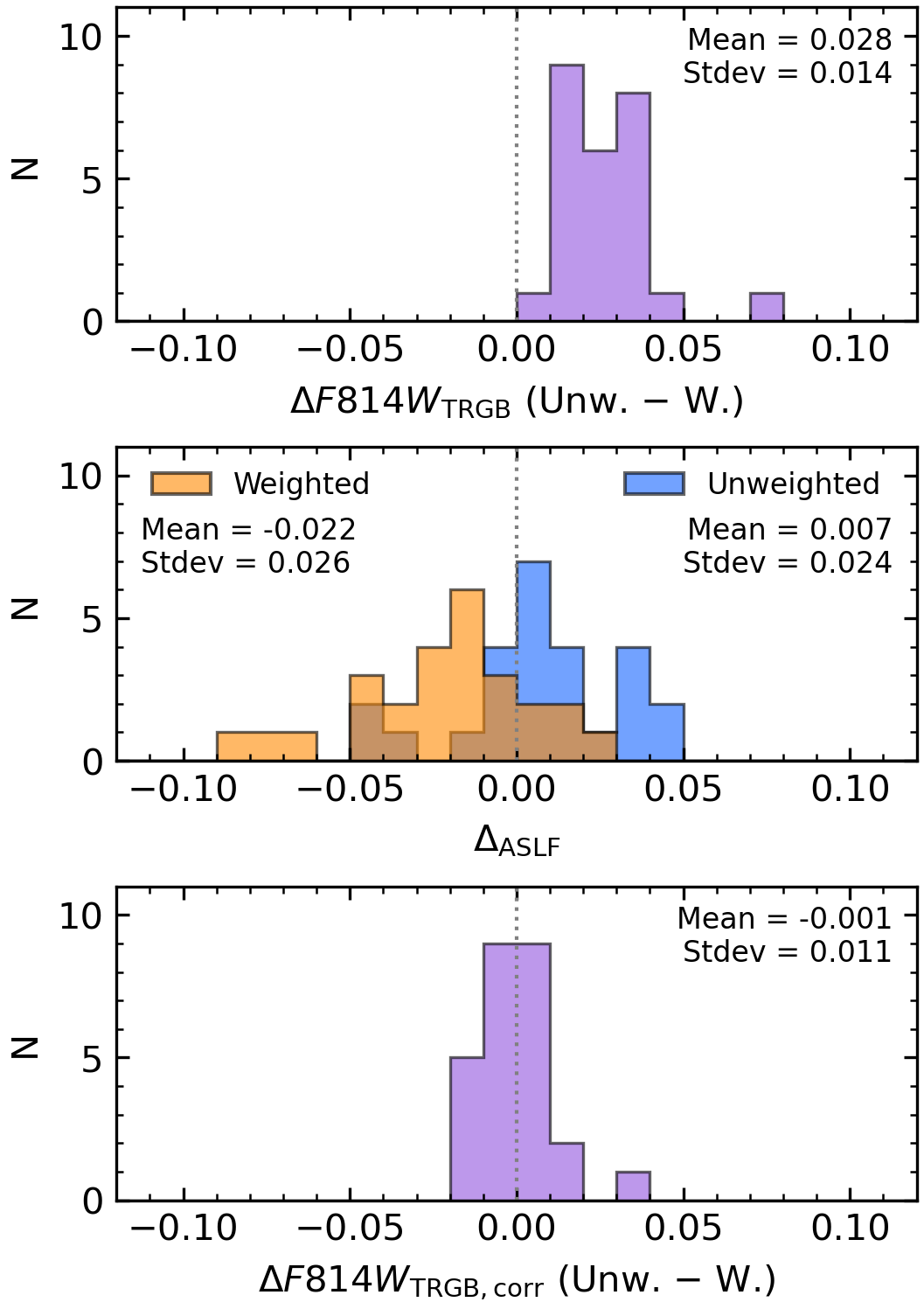}
    \caption{Comparison of TRGB measurements using unweighted
and weighted edge detectors for 26 galaxies.
Top: Differences between the measured TRGB magnitudes
(unweighted minus weighted).
Middle: ASLF recovery offsets
for the unweighted (blue) and weighted (orange) detectors.
Bottom: Differences after subtracting the corresponding
ASLF recovery offsets from the measured magnitudes.
The mean difference decreases from $0.028$~mag
before correction to $-0.001$~mag afterward.
}
    \label{fig:wei_unwei}
\end{figure}

Figure~\ref{fig:wei_unwei} compares the results
for our 26 galaxies.
The top panel shows the differences in measured
TRGB magnitudes before correction,
in the sense of unweighted minus weighted.
The unweighted detector yields magnitudes that are,
on average, $0.028$~mag fainter than those obtained
with the weighted detector.
The middle panel shows the ASLF recovery offsets,
with mean values of $+0.007$~mag and $-0.022$~mag
for the unweighted and weighted detectors, respectively.
Subtracting the corresponding offsets from the measured
magnitudes reduces the mean difference
to $-0.001$~mag, as shown in the bottom panel.

Consistent with previous studies \citep{cio00, ann08, jan18},
different edge detectors yield slightly different TRGB
magnitudes when applied to the same photometric sample.
The ASLF tests estimate recovery offsets that reflect
the combined effects of the detection algorithm, smoothing,
and the photometric errors, biases, and incompleteness
represented by the artificial-star tests.\footnote{
\citet{ana24} highlighted biases associated with
weighted edge detection in the CCHP analysis.
A difference between weighted and unweighted measurements
alone, however, does not establish the absolute bias
of either method.
Both the CCHP analyses and this study employed ASLF tests
to evaluate recovery offsets in the full TRGB
measurement procedure.
}
Applying the corresponding corrections brings
the two sets of measurements into agreement on average.
This result supports the use of ASLF tests
to assess offsets in TRGB recovery,
as emphasized in the CCHP analyses
\citep{fre19, hoy21}.

\subsection{Comparison with Previous TRGB- and Cepheid-Based Distances}\label{sec:comparison}

We compare our TRGB magnitudes and distances with
previous TRGB measurements
(Sections~\ref{sec:comp_tipmag} and \ref{sec:comp_tipdist}),
and then compare our distances with Cepheid- and
JAGB-based distances to the same host galaxies
(Sections~\ref{sec:comp_cep} and \ref{sec:comp_jagb},
respectively).
Throughout the comparison, we define $\Delta F814W$ and $\Delta(m-M)_0$ as the difference between this work and the literature values (this work minus other studies).
Thus, a positive $\Delta$ indicates that the literature distances are smaller, which would in turn imply a larger inferred value of $H_0$.
For reference, a difference of 0.10~mag corresponds to a $\sim$5\% difference in distance and, equivalently, a $\sim$5\% shift in the inferred value of $H_0$.

%%%%%%%%%%%%%%%%%%%%%%%%
%% Figure N
%%%%%%%%%%%%%%%%%%%%%%%%
\begin{figure*}
\centering
\includegraphics[scale=0.8]{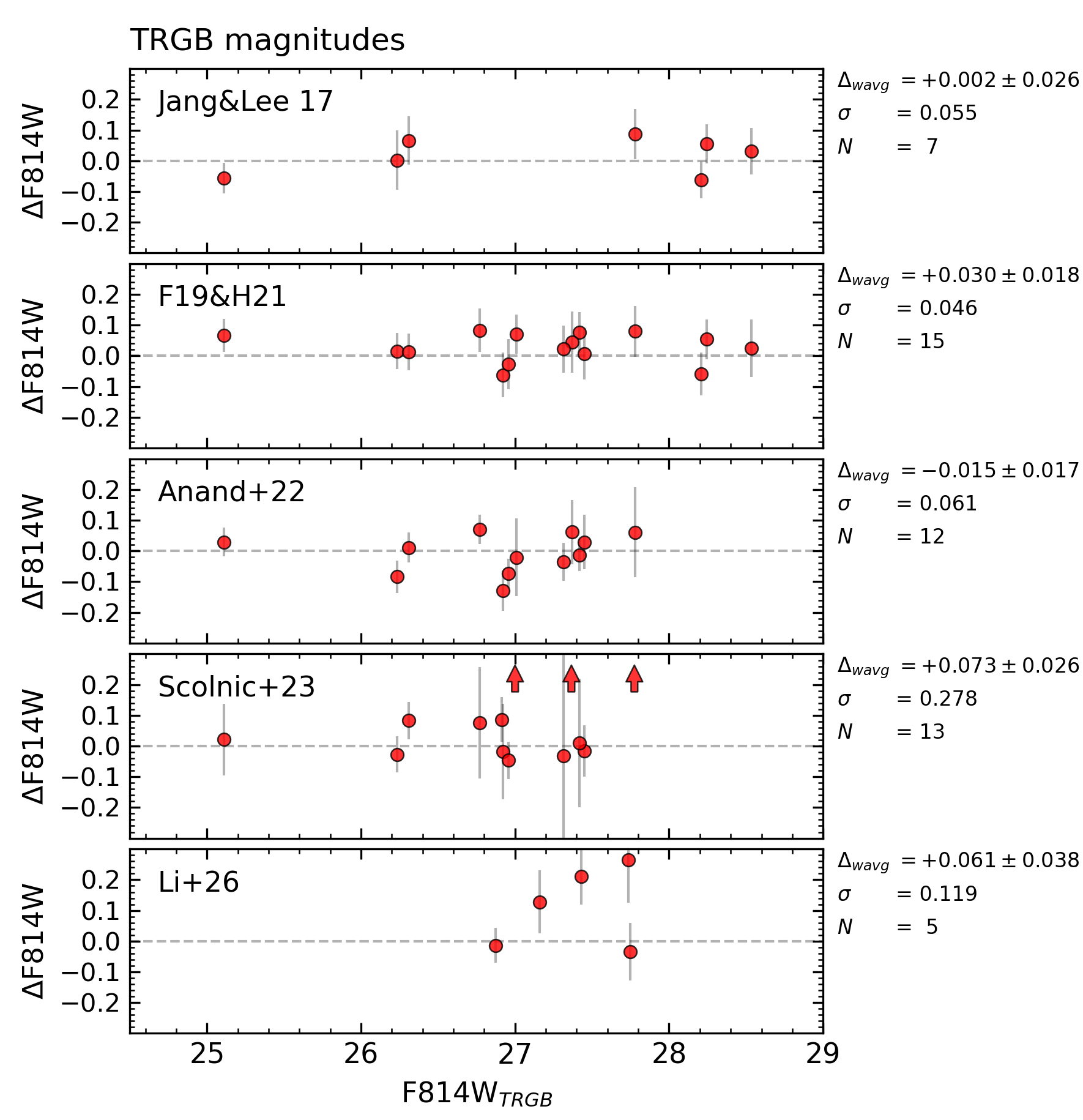}
\caption{Comparison of TRGB magnitudes from this work with those reported in previous studies.
In each panel, $\Delta F814W$ denotes the difference in TRGB magnitude (this work minus
the literature value). The weighted mean, standard deviation, and number of galaxies used
in each comparison are indicated in the figure.}
\label{fig_comp_trgbmag}
\end{figure*}

\subsubsection{Comparison of TRGB Magnitudes with Previous Studies}\label{sec:comp_tipmag}

Figure~\ref{fig_comp_trgbmag} compares the TRGB magnitudes measured in this work with values reported in previous studies.
Because many of these measurements use the same underlying HST observations, the comparison provides a useful test of the sensitivity of TRGB measurements to photometric reduction, stellar selection, and tip-detection procedures.
This makes the comparison primarily a diagnostic of methodological systematics rather than observational differences.
Our sample of 26 galaxies is the largest directly analyzed sample among the studies compared here.

The top panel shows the comparison with \citet{jan17b}, for which seven galaxies overlap with our sample.
We use their blue $I$ TRGB magnitudes, rather than
the $QT$ magnitudes.
Their measurements were obtained from stacked images (\_drc) using DAOPHOT and empirical PSFs, whereas our analysis is based on individual exposures (\_flc) processed through DOLPHOT with synthetic TinyTim PSFs.
Despite these methodological differences, the agreement is good: the weighted mean offset is $0.002 \pm 0.026$~mag, with a standard deviation of 0.055~mag.

The second panel compares our measurements with those
from the CCHP \citep{fre19, hoy21} for 15 galaxies in common.
We find good agreement, with a weighted mean offset
of $0.030 \pm 0.018$~mag, indicating that the CCHP
TRGB magnitudes are slightly brighter than ours.
Both analyses employ Sobel-filter-based edge detection
and ASLF tests, but differ in photometric processing:
the CCHP reductions used DAOPHOT, while our pipeline
uses DOLPHOT on the same individual exposures
(\texttt{\_flc}).
A further difference is the treatment of ASLF-derived
offsets: the CCHP analyses incorporated these offsets,
typically $\sim$0.01~mag, into a conservative error budget
rather than applying them as corrections, whereas
we explicitly correct for them.
The observed mean offset is consistent with the
0.028~mag difference between unweighted and weighted
edge detection before ASLF correction
(Figure~\ref{fig:wei_unwei}).

The middle panel compares our TRGB magnitudes with
those of \citet{ana22} for 12 galaxies in common,
representing about half of our sample.
This study used photometry from individual-frame \textit{HST} images processed with DOLPHOT, similar to our approach.
The major methodological difference lies in the TRGB detection: \citet{ana22} employed a maximum-likelihood framework, whereas we adopt a Sobel-kernel edge detector\footnote{In principle, the TRGB magnitude should be largely insensitive to the choice of detection method.
For nearby, high-S/N galaxies, different algorithms (e.g., Sobel filters, maximum-likelihood approaches) typically yield consistent TRGB values.
Noticeable discrepancies tend to appear in lower-S/N, more distant systems where the TRGB edge is diluted by noise.
%in such cases, method-dependent differences may reflect distance-dependent systematic biases rather than astrophysical effects.
Persistent discrepancies after corrections may reflect
data-quality-dependent systematics rather than genuine
astrophysical differences, and could propagate into
the inferred value of $H_0$.}.
The weighted mean offset is $-0.015 \pm 0.017$~mag, indicating good agreement, with their TRGB magnitudes being slightly fainter on average.
The scatter of 0.061~mag remains small, although it is roughly 30\% larger than that found in the comparison with CCHP.

The overall agreement among the three legacy TRGB programs—this study, CCHP, and \citet{ana22}—is encouraging.
Despite employing different photometric pipelines, and TRGB detection methods, the resulting TRGB magnitudes are consistent at the 0.02–0.03~mag level.

\citet{sco23} applied a methodological variation in TRGB detection using the CATs framework — an automated, unsupervised approach.
There are 13 galaxies in common between our sample
and theirs.
We adopt the candidate tip magnitudes and uncertainties
listed in their Table~1 and standardize each tip
to $R=4$.\footnote{
The sign of the correction in equation~(1) of \citet{sco23},
as printed, appears inconsistent with the reported negative
slope of the tip--contrast relation.
Larger $R$ values correspond to brighter tip magnitudes,
so standardization to $R=4$ requires adding
$0.021(R-4)$.
We therefore follow equation~(2) of \citet{li23} and adopt
$m_{\rm TRGB}^{R=4}
= m_{\rm TRGB} + 0.021(R-4)$.
}
For galaxies with multiple candidate tips, we calculate
a weighted mean of the standardized
magnitudes using the reported uncertainties.

Relative to the studies considered above, this comparison
shows a larger mean offset and substantially greater scatter:
the weighted mean difference is $0.073 \pm 0.026$~mag,
with a standard deviation of 0.278~mag.
Three systems---NGC\,1404, NGC\,4038/39, and NGC\,4536---show
discrepancies larger than 0.3~mag and are marked by arrows
in Figure~\ref{fig_comp_trgbmag}.
In each of these systems, \citet{sco23} report multiple
candidate tips separated by more than 0.3~mag,
highlighting the ambiguity in identifying the RGB tip.

For NGC\,4038/39, the two candidates listed before
tip--contrast standardization lie at
$F814W = 26.857 \pm 0.192$ and $27.507 \pm 0.580$~mag.
The possible confusion between AGB-related features
and the RGB tip in this galaxy was previously discussed
by \citet{sch08} (Section~3).
Further discussion of tip identification in these systems
is provided by \citet{fre23} (Section~4.2)
and \citet{hoy26} (Section~7.4).

\citet{li26} provided five new TRGB measurements—all of which overlap with our sample.
Like our analysis, their approach uses DOLPHOT photometry
and Sobel edge detection.
They apply Poisson weighting to the Sobel response
and estimate measurement errors by bootstrap
resampling of the real stars.
Our analysis uses an unweighted filter and ASLF tests
to quantify recovery offsets and random errors.
Among the five galaxies in common, three show
noticeable differences:
NGC\,3982 ($\Delta$ = 0.27~mag), NGC\,4414 ($\Delta$ = 0.21~mag), and NGC\,4457 ($\Delta$ = 0.13~mag), with all three TRGB magnitudes reported by \citet{li26} being brighter than those derived in this work.
These differences produce an overall shift, corresponding to a weighted mean offset of $0.061 \pm 0.038$~mag and a standard deviation of 0.119~mag.

\subsubsection{Comparison of TRGB Distances
with Previous Studies}
\label{sec:comp_tipdist}

\begin{figure*}
\centering
\includegraphics[scale=0.8]{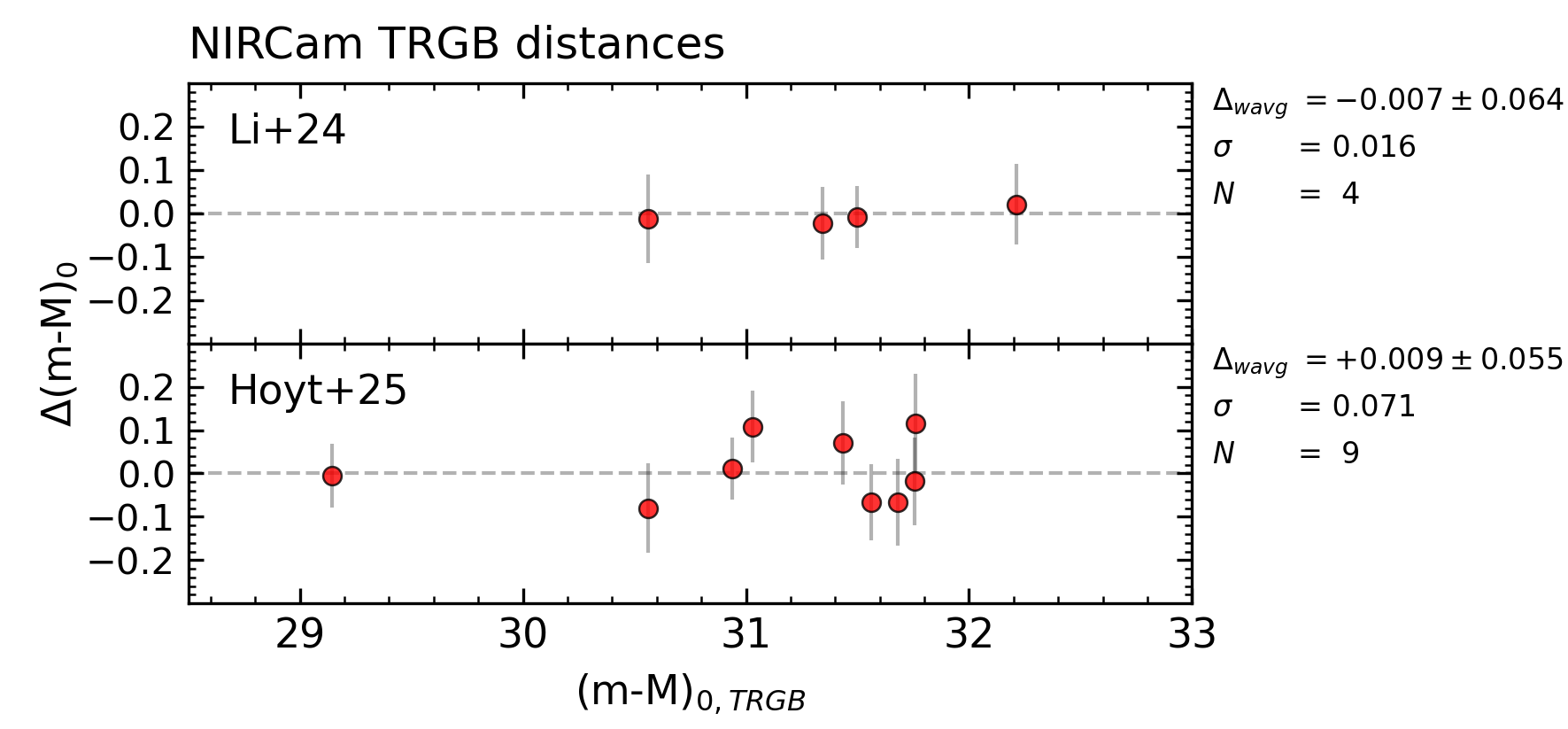}
\caption{Comparison of TRGB distance moduli from this work
with those measured using \textit{JWST}/NIRCam by
\citet{li24} (top) and \citet{hoy26} (bottom).
In each panel, $\Delta (m-M)_0$ denotes the difference in distance modulus (this work minus the literature value).
The weighted mean, standard deviation, and number of galaxies used in each comparison are also indicated. 
}
\label{fig_comp_trgbdist}
\end{figure*}

We compare our TRGB distances with five
\textit{HST}-based studies in
Table~\ref{tab_comp_trgbdist_hst} and with
two \textit{JWST}/NIRCam-based studies in
Figure~\ref{fig_comp_trgbdist}.
For these comparisons, we place our distances
on the NGC\,4258 scale.
Specifically, we replace the four-anchor
zero-point used in our main analysis,
$M_{\rm TRGB}=-4.049\pm0.038$~mag
\citep{fre21}, with the NGC\,4258
calibration,
$M_{\rm TRGB}=-4.050\pm0.056$~mag
\citep{jan21}.
This changes each of our distance moduli by
only $+0.001$~mag.
All seven comparisons use the NGC\,4258
maser distance from \citet[][$(m-M)_0 = 29.397$]{rei19}.
Throughout this section, distance differences
are defined as our value minus the literature
value.

\begin{deluxetable*}{lccccc}
\tablecaption{
Comparison with previous \textit{HST}
TRGB studies on the NGC\,4258 scale.
\label{tab_comp_trgbdist_hst}
}
\tablehead{
\colhead{} &
\colhead{$N$} &
\colhead{$\langle\Delta F814W_{\rm TRGB}\rangle_{wavg}$} &
\colhead{$M_{\rm TRGB,N4258}$} &
\colhead{$\langle\Delta\mu\rangle_w$} &
\colhead{$\sigma(\Delta\mu)$}
}
\startdata
Jang\&Lee (2017)
& 7
& $+0.002\pm0.026$
& $-4.040$
& $+0.011\pm0.026$ %\pm0.046$
& 0.053 \\
CCHP
& 15
& $+0.030\pm0.018$
& $-4.050$
& $+0.029\pm0.019$
& 0.047 \\
\citet{ana22}
& 12
& $-0.015\pm0.017$
& $-3.995$
& $+0.050\pm0.017$ %\pm0.044$
& 0.060 \\
\citet{sco23}
& 13
& $+0.073\pm0.026$
& $-4.025$
& $+0.098\pm0.026$ %\pm0.037$
& 0.278 \\
\citet{li26}
& 5
& $+0.061\pm0.038$
& $-4.050$
& $+0.060\pm0.038$
& 0.119 \\
\enddata

\tablecomments{
Differences are
this work minus the literature value,
and $wavg$ denotes a weighted mean.
All distance comparisons adopt the
NGC\,4258 maser distance from
\citet{rei19}. The \citet{sco23}
tip is standardized to $R=4$.
\citet{li26} adopted the NGC\,4258
TRGB zero-point of \citet{jan21}
without independently measuring
its tip.
$\sigma(\Delta\mu)$ is the standard
deviation of the individual galaxy
distance differences.
The per-galaxy comparison of F814W TRGB magnitudes is shown in \autoref{fig_comp_trgbmag}.
}
\end{deluxetable*}

%%%%%%%%%%%%%%%%%%%%%%%%
%% Figure 3
%%%%%%%%%%%%%%%%%%%%%%%%

For \citet{jan17b}, the weighted mean
distance difference is $+0.011$~mag, about
0.01~mag larger than the difference in the
TRGB-magnitude comparison
(Figure~\ref{fig_comp_trgbmag}, $+0.002$~mag).
This shift reflects the different TRGB
magnitudes adopted for NGC\,4258 :
\citet{jan17a,jan17b} used
$F814W_{\rm TRGB}=25.382$~mag, whereas
\citet{jan21} measured 25.372~mag.
At a fixed maser distance, the 0.010-mag
fainter anchor tip used by
\citet{jan17a,jan17b} gives a 0.010-mag
smaller host-galaxy distance modulus for
the same host tip magnitude.

The comparison with the CCHP distances gives
a weighted mean difference of $+0.029$~mag,
closely matching the TRGB-magnitude
difference of $+0.030$~mag.
The NGC\,4258 TRGB zero-points used in
this comparison are nearly identical,
so the tip-magnitude offset is largely
preserved in the distance moduli.

For \citet{ana22}, the weighted mean distance
difference is $+0.050$~mag, whereas the
TRGB-magnitude difference is $-0.015$~mag.
The two offsets differ by $0.065$~mag,
primarily because the studies measured
different TRGB magnitudes in NGC\,4258.
\citet{ana22} measured
$F814W_{\rm TRGB}=25.427\pm0.025$~mag,
while our calibration uses the halo
mosaic-field measurement of
$25.372\pm0.014$~mag from \citet{jan21}.
At the same maser distance
\citep{rei19}, this $0.055$-mag difference
in the anchor tip accounts for most of
the change between the magnitude and
distance offsets.
The remaining $\sim0.01$~mag reflects
primarily the color term in the
\citet{ana22} distance calibration.

Following \citet{ana22}, \citet{li23}
expanded the NGC\,4258 TRGB analysis to ten
\textit{HST} fields, including the two fields
used by \citet{ana22}.
Those fields, F5 and F6 in Table~1 of
\citet{li23}, have the shortest exposure
times and lie relatively close to the disk
compared with the halo fields.
\citet{li23} also noted an unusually large
number of DOLPHOT error flags in F6.
Our inspection found a slightly broader
F814W PSF in F6, with a concentration index
centered near $C\approx1.3$, compared with
a typical value near $C\approx1.15$
(e.g., Fig.~2 of \citealt{jan21}).
In Figure~4 of \citet{li23}, F5 and F6
also yield the faintest TRGB magnitudes in
the field sample, near 25.4~mag compared
with approximately 25.3~mag in the other
fields. 
These field-to-field differences may help
explain the relatively faint NGC\,4258
tip measured by \citet{ana22} and suggest
that field selection and data quality
contribute to the uncertainty in the
TRGB calibration.

The TRGB-magnitude discrepancy with
\citet{sco23} remains apparent in the
distance comparison. We standardize their
tip magnitudes to a reference contrast ratio
of $R=4$ and use the Milky Way foreground
extinction adopted in this work, without
applying a host-galaxy internal-extinction
correction. The weighted mean distance
difference is $+0.098$~mag, with a standard
deviation of 0.278~mag. The scatter is
substantially larger than for most of the
other HST comparisons.

\citet{li26} used the NGC\,4258 TRGB
zero-point from \citet{jan21}, which
is also used for our distances in this
comparison. Consequently, the weighted
mean distance difference,
$+0.060\pm0.038$~mag, closely matches
the TRGB-magnitude difference. 
The distance differences have a standard
deviation of 0.119~mag, and the large
offsets for NGC\,3982, NGC\,4414, and
NGC\,4457 remain.
These host-distance differences also affect the inferred
SN~Ia absolute magnitudes and the comparison of SN~Ia
subsamples discussed by \citet{li26}.
We examine these implications in
Section~\ref{sample_effect}, while noting that
quantifying their effect on the full sample requires
refitting the SN~Ia calibration.

Several recent studies have measured TRGB distances using \textit{JWST}/NIRCam, as shown in Figure~\ref{fig_comp_trgbdist}.
Across these works, we find that our HST-based TRGB distances show excellent consistency, with offsets typically below 0.01~mag.
\citet{li24} analyzed eight galaxies using F090W imaging, which provides a close analog to the F814W in HST.
Four of their galaxies (NGC\,1448, NGC\,1559, NGC\,3370, and NGC\,5643) overlap with our sample, and the agreement is excellent: the weighted mean difference is $-0.007 \pm 0.064$~mag with a standard deviation of 0.016~mag.

\citet{hoy26} analyzed 11 galaxies using NIRCam F115W, a slightly redder band than the $I$-band, where a color dependence of the TRGB is expected (i.e., brighter TRGBs for redder, more metal-rich populations).
To account for this, \citet{hoy26} applied a two-dimensional TRGB detection method that simultaneously fits the TRGB magnitude and the intrinsic color–magnitude slope.
Nine of their galaxies overlap with our sample, and we again find good agreement: the weighted mean difference is $0.009 \pm 0.055$~mag, with a standard deviation of 0.071~mag.

%%%%%%%%%%%%%%%%%%%%%%%%
%% Figure 7
%%%%%%%%%%%%%%%%%%%%%%%%
\begin{figure*}
\centering
\includegraphics[scale=0.8]{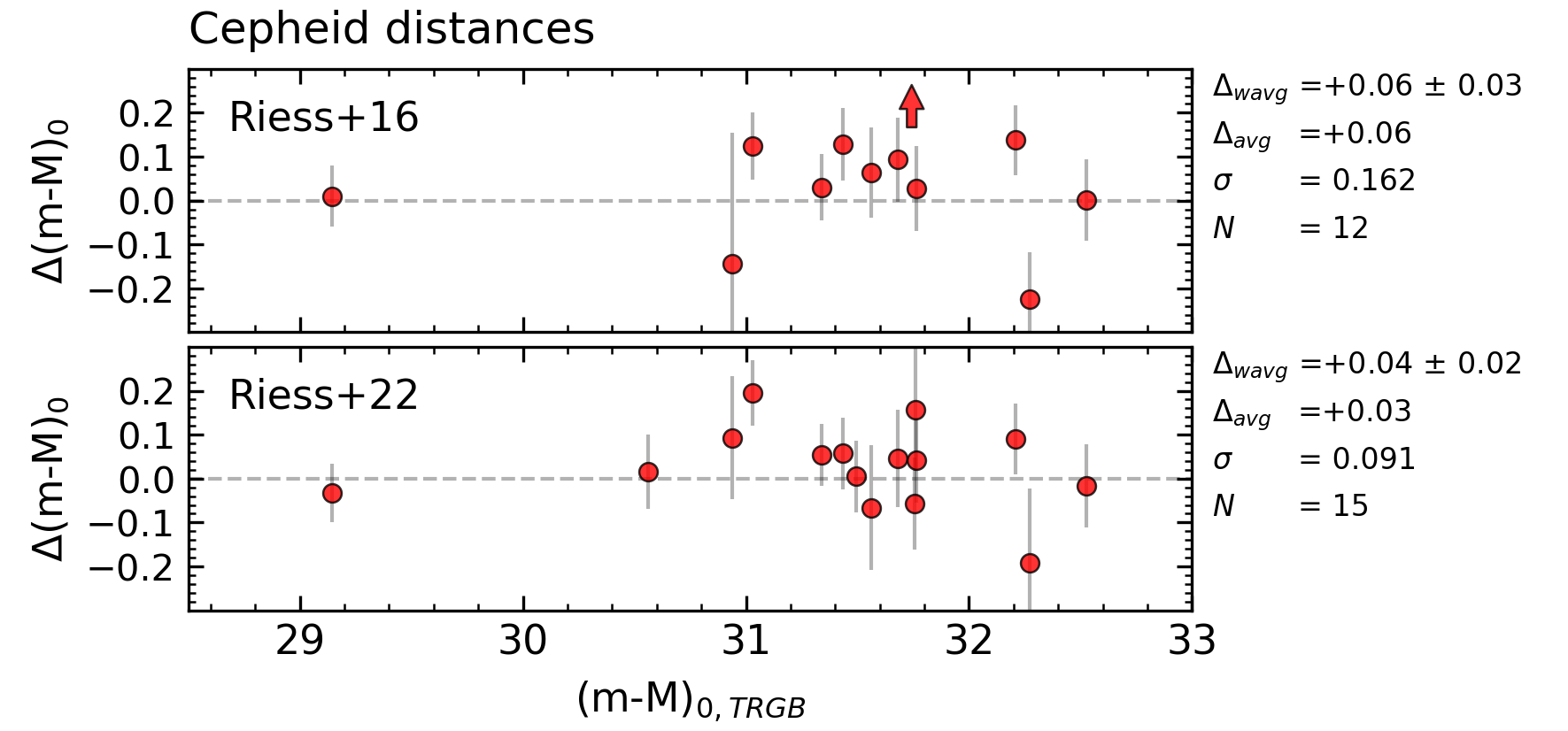}
\caption{
Comparison of TRGB distances from this work with distances based on the Cepheid Leavitt Law from \citet{rie16} (top) and \citet{rie22} (bottom).
In each panel, $\Delta (m-M)_0$ denotes the difference in distance modulus (this work minus the literature value).
The weighted mean, unweighted mean, standard deviation, and the number of galaxies included in each comparison are indicated in the figure.
}
\label{fig_comp_cepdist}
\end{figure*}

\subsubsection{Comparison of TRGB and Cepheid distance scales} \label{sec:comp_cep}

Figure~\ref{fig_comp_cepdist} compares the TRGB distances
measured in this work with Cepheid distances from
\citet{rie16} and \citet{rie22}.
Throughout this comparison, a positive distance modulus
difference indicates that our TRGB distances are larger
than the Cepheid distances.

In Section~\ref{sec:comp_tipdist}, we place the TRGB
distances on a common NGC\,4258 calibration by replacing
the adopted absolute-magnitude zero-points.
An equivalent adjustment is less straightforward for
the Cepheid distances because the published host-distance
tables do not provide separate solutions for each
anchor choice.
A uniform shift inferred from the reported $H_0$ values
would provide only an approximate transformation,
without reproducing the host-distance covariance
for the revised calibration.
We therefore retain the original calibrations
for this comparison.
Our TRGB calibration uses four anchors, whereas the
Cepheid calibrations use three primary anchors:
NGC\,4258, Milky Way parallaxes, and the LMC.
The resulting offsets therefore reflect both the
TRGB--Cepheid distance differences and differences
in the adopted calibrations; they do not constitute
an anchor-independent comparison of the two methods.
These comparisons nevertheless provide a useful test
of the consistency of the distance scales used
to calibrate SNe~Ia and determine $H_0$.

For each galaxy, we add the reported TRGB and Cepheid
uncertainties in quadrature and use them to calculate
the weighted mean offset.
This calculation assumes that the errors are independent.
However, calibration errors shared by several galaxies
cannot be reduced simply by averaging more galaxies.
Some anchor errors are also shared by the TRGB and Cepheid
calibrations and can partly cancel when taking their difference.
We do not account for these shared errors here,
so the uncertainty on the weighted mean is approximate.
As a reference, we also report the unweighted mean,
giving equal weight to each host galaxy.

\citet{rie16} report Cepheid distances to 19 SN~Ia host
galaxies.
Twelve galaxies overlap with our sample, corresponding to
about half of our 26 galaxies and 63\% of their 19 hosts.
We adopt their tabulated $\mu_{\rm Ceph}$ distances.
The weighted mean offset is $+0.06 \pm 0.03$~mag,
and the unweighted mean is $+0.06$~mag ($\Delta H_0 \simeq 2~\mathrm{km\,s^{-1}\,Mpc^{-1}}$),
with a standard deviation of $0.162$~mag.
NGC\,4038 shows the largest difference,
$\Delta(m-M)_0 = +0.47$~mag, and is indicated by an arrow
in Figure~\ref{fig_comp_cepdist}.

\citet{rie22} provide Cepheid distances to 37 SN~Ia host
galaxies, 15 of which overlap with our sample,
corresponding to 58\% of our galaxies and 41\% of their hosts.
We adopt the $\mu_{\rm Host}$ values in their Table~6,
which are based on Cepheid measurements and geometric
anchors, without using SN~Ia data.
The weighted mean offset is $+0.04 \pm 0.02$~mag,
and the unweighted mean is $+0.03$~mag,
with a standard deviation of $0.091$~mag.
The smaller offset and scatter indicate closer agreement
with the \citet{rie22} distances than with those of
\citet{rie16}.

%%%%%%%%%%%%%%%%%%%%%%%%
%% Figure 7
%%%%%%%%%%%%%%%%%%%%%%%%
\begin{figure*}
\centering
\includegraphics[scale=0.8]{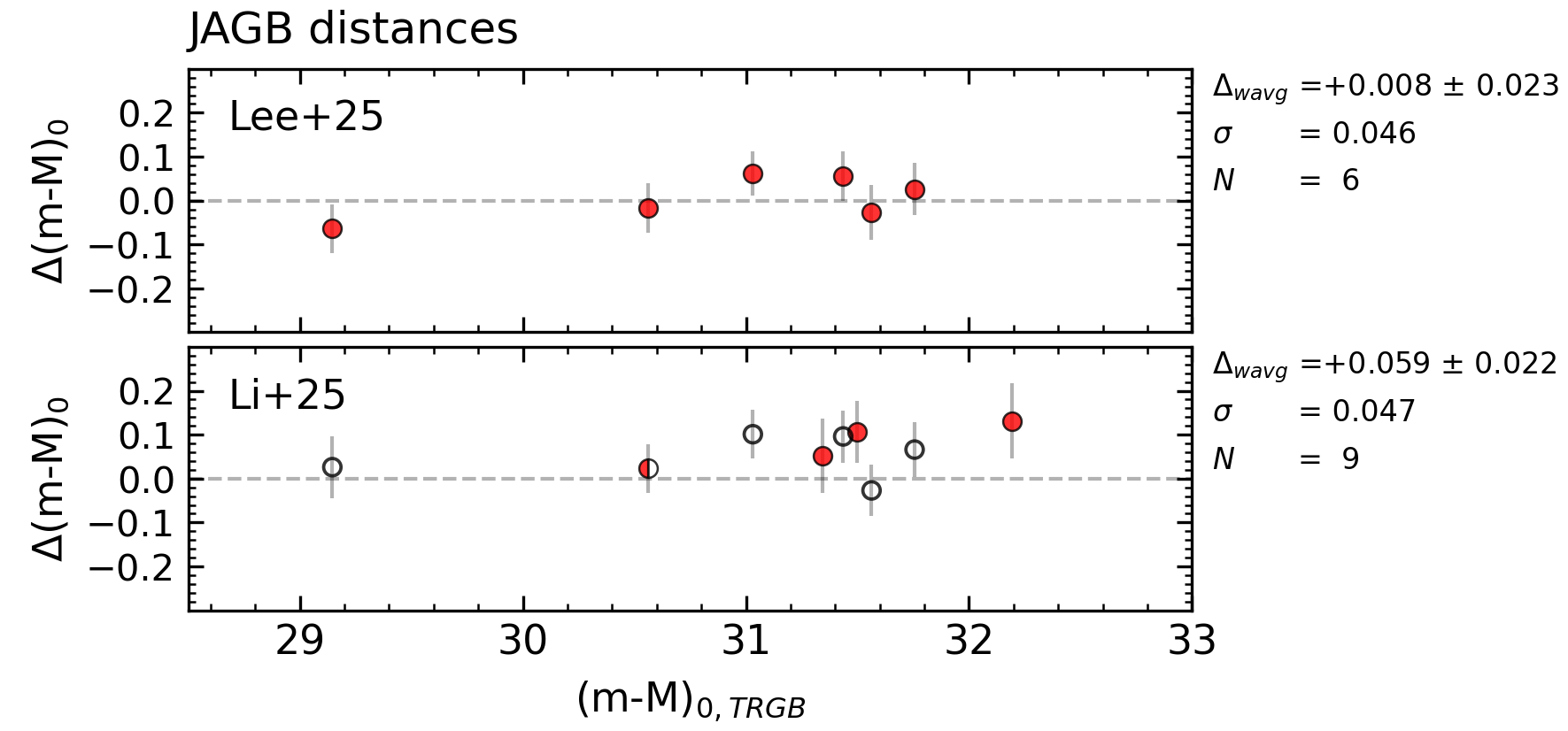}
\caption{
Comparison of TRGB distances from this work with distances based on the JAGB from \citet{lee25} (top) and \citet{li25} (bottom).
In each panel, $\Delta (m-M)_0$ denotes the difference in distance modulus (this work minus the literature value).
The weighted mean, standard deviation, and the number of galaxies included in each comparison are indicated in the figure.
In the bottom panel, filled and open circles distinguish the original measurements by \citet{li25} and their reanalysis of the CCHP photometric catalogs published by \citet{lee25}, respectively. The half-filled circle marks NGC 5643, for which the independent measurements from \citet{li25} and \citet{lee25} were combined using a weighted mean.
}
\label{fig_comp_jagbdist}
\end{figure*}

\subsubsection{Comparison of TRGB and JAGB distance scales} \label{sec:comp_jagb}

The JAGB method is an emerging technique for measuring extragalactic distances. 
It is based on a photometrically selected region of the asymptotic giant branch, originally identified as region J by \citet{nik00}, where carbon-rich AGB stars are preferentially found. 
Applications to nearby galaxies have shown encouraging agreement with the TRGB, with galaxy-to-galaxy scatters of approximately 0.06--0.08 mag \citep[e.g.,][]{fre20b,rip20,zgi21}. 
The JAGB method probes a stellar population distinct from those traced by the TRGB and Cepheids, thereby providing an independent test of population-dependent systematic effects in their respective distance scales.

The JAGB method has recently been applied to nearby SN~Ia host galaxies using JWST. 
In Figure~\ref{fig_comp_jagbdist}, we compare these
measurements directly with our TRGB distances, rescaled to the
NGC~4258 zero point.
\citet{lee25} presented JAGB distances to seven SN~Ia hosts, six of
which overlap with our sample. Their measurements are based on
JWST/NIRCam F115W photometry and adopt the mode of the JAGB luminosity
function as the distance indicator. For the six galaxies in common, we
find a weighted mean offset of $0.008\pm0.023$ mag, and a dispersion of $0.046$ mag. Thus, the
\citet{lee25} JAGB distances and our TRGB distances are consistent with
a common zero point to within $\sim0.01$~mag, with no evidence for a significant systematic offset.

\citet{li25} presented JAGB distances to eight SN~Ia hosts based on
JWST/NIRCam F150W photometry. Four of these galaxies overlap with our
TRGB sample and are shown as filled circles in the lower panel of
Figure~\ref{fig_comp_jagbdist}. They also reanalyzed the F115W JAGB
catalogs of \citet{lee25} and independently determined distances for
those galaxies. These rederived distance moduli are, on average,
approximately $0.05$ mag smaller than those reported by
\citet{lee25}, largely reflecting differences in the adopted JAGB
calibration in NGC~4258. The rederived F115W measurements are shown as
open circles. NGC~5643 is included in both the F150W sample and the reanalyzed F115W sample; we therefore use the weighted-mean distance reported by \citet{li25}, shown as a half-filled circle.

After accounting for overlap between the two \citet{li25} samples, nine galaxies are in common with our TRGB sample. We find a weighted mean offset
of $0.059\pm0.022$ mag, and a
dispersion of $0.047$ mag. 
Considering only the four galaxies
with F150W-based JAGB distances gives a weighted mean offset of
$0.067\pm0.035$ mag. For the six galaxies whose F115W measurements
from \citet{lee25} were reanalyzed by \citet{li25}, we obtain a
weighted mean offset of $0.048\pm0.024$ mag. Thus, while the
\citet{li25} measurements retain a small galaxy-to-galaxy scatter,
their JAGB distances are systematically smaller than our TRGB
distances by approximately $0.05$--$0.07$ mag.

It is noteworthy that the dispersions in the comparisons with both
\citet{lee25} and \citet{li25} are similarly small,
$\sigma\simeq0.05$ mag. These values are comparable to the
$\sim0.05$ mag scatter found when our TRGB distances are
compared with some of other TRGB determinations, and are substantially smaller
than the $\sim0.09$--$0.16$ mag scatter found in analogous comparisons
with Cepheid distances. This suggests that the internal
galaxy-to-galaxy consistency of the JAGB and TRGB distance scales can
be very high. 
At the same time, the difference between the \citet{lee25} and \citet{li25} zero points demonstrates that calibration choices can introduce systematic shifts that are larger than the intrinsic scatter of either comparison.

%%%%%%%%%%%%%%%%%%%%%%%%
%% Figure 8
%%%%%%%%%%%%%%%%%%%%%%%%
\begin{figure*}
\centering
\includegraphics[scale=0.8]{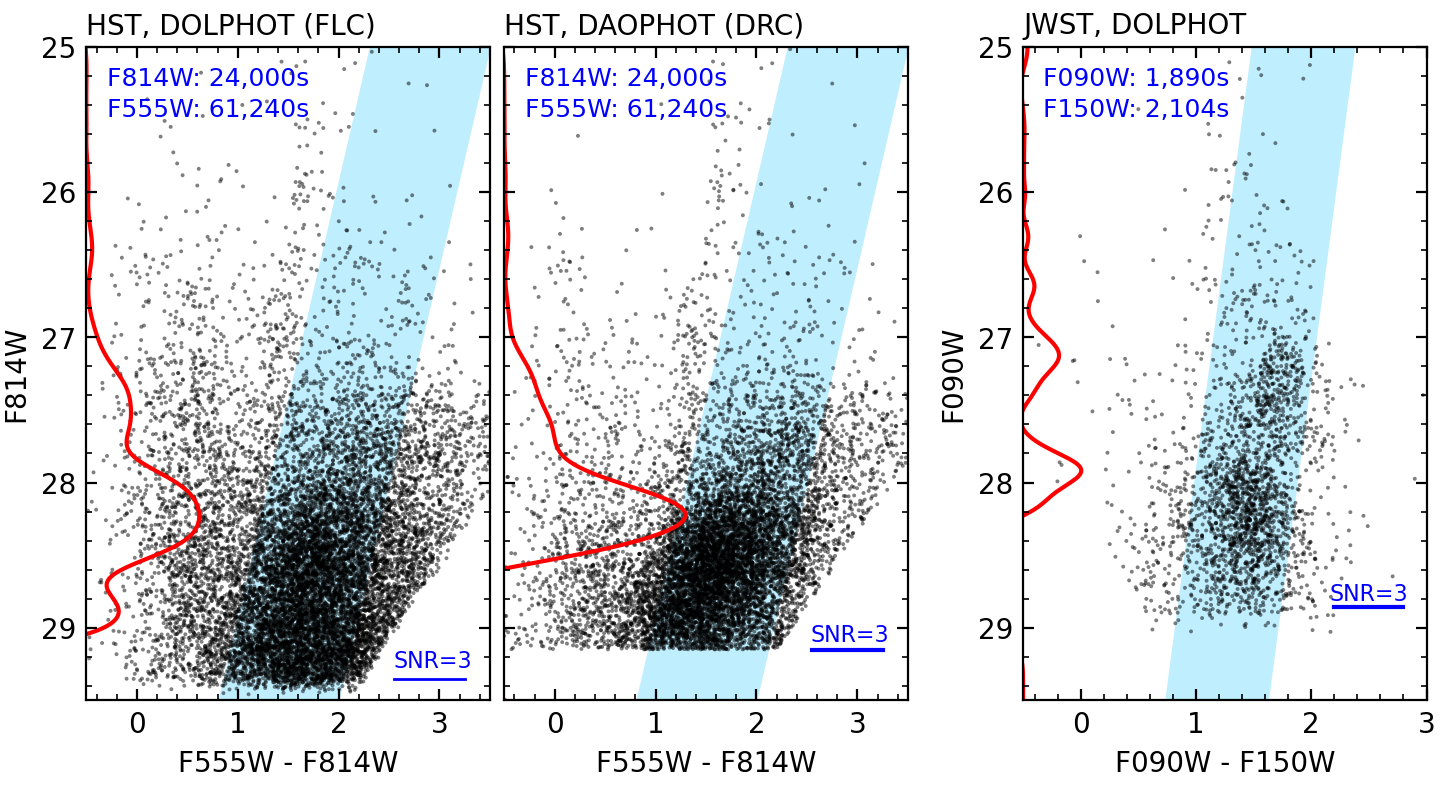}
\caption{CMDs of the NGC\,3370 halo ($\mathrm{SMA}>1\farcm6$)
from \textit{HST}/ACS (left and middle) and
\textit{JWST}/NIRCam (right).
DOLPHOT photometry is from this study; DAOPHOT photometry
is from \citet{jan23}.
Total exposure times are listed in each panel.
Shaded regions mark the RGB selection, with corresponding
edge responses shown in red.
SNR cuts are 3 in F814W and 1 in F555W for \textit{HST},
and 3 in both NIRCam bands.
Both the F814W and F090W CMDs reach comparable depths of
approximately one magnitude below their respective
TRGBs at SNR~=~3.
}
\label{fig_N3370a}
\end{figure*}

\subsection{TRGB Measurements in the Most Distant Hosts: 
NGC\,1309, NGC\,3021, and NGC\,3370} \label{sec:most_distant}

Three galaxies in our sample 
have TRGB magnitudes fainter than 28~mag in F814W, approaching the practical sensitivity limit of \textit{HST} ($D \gtrsim 30$~Mpc).
The observations were originally obtained for Cepheid searches \citep[e.g.,][]{rie09}.
The long monitoring required for variable-star studies produces deep images that can also be used to study non-variable stars, and \citet{jan17a} used these data to detect the TRGB.
The same data were later used by the CCHP team \citep{fre19} for additional analysis, providing the TRGB magnitudes and distances.

The finding that the TRGB is not detectable in these galaxies was first presented by \citet{ana22}, based on their independent processing of the same dataset.
In particular, as shown in their Figure~1, the CMDs of these galaxies do not exhibit a clear enhancement in the stellar density near the expected TRGB.
Subsequent SH0ES publications also noted the lack of
a clear TRGB signal \citep[e.g.,][]{rie22, sco23},
but the origin of the discrepancy between the studies
was not examined in detail.

A key difference between the analyses of \citet{jan17a} and \citet{ana22} lies in the photometric processing.
\citet{jan17a} used DAOPHOT on stacked ACS images (drc), whereas \citet{ana22} applied DOLPHOT to individual exposures (flc).
This issue was examined in detail by \citet{jan23}, who carried out a direct comparison of four different photometric reductions (Phot A to D) applied to the same ACS dataset of NGC\,3370, which was used in both studies.

In the context of TRGB measurements, \citet{jan23} showed that DOLPHOT- and DAOPHOT-based reductions agree well ($\Delta < 0.02$~mag) once systematic errors are properly corrected.
He also found that, in low-density halo regions, DAOPHOT reductions on stacked frames achieve smaller photometric errors and higher recovery rates than DOLPHOT reductions.
Taken together, these results indicate that stacked-frame photometry can be a good means for studying TRGBs in external galaxies, while noting that the optimal strategy may vary depending on the observational setup and image characteristics.

In this study, we adopt DOLPHOT as the primary photometric pipeline, allowing a direct comparison with the analysis of \citet{ana22}.
Figure~\ref{fig_N3370a} presents CMDs of the NGC\,3370 halo based on DOLPHOT and DAOPHOT reductions.
The DOLPHOT photometry is taken from this work, while the DAOPHOT reduction is adopted from \citet{jan23}\footnote{\url{https://github.com/hanlbomi/NGC3370_Photometry}; Phot C}.
A comparison of the two CMDs shows that the TRGB is more clearly defined in the DAOPHOT reduction, both in terms of the CMD morphology and the corresponding edge-detection response, consistent with the findings of \citet{jan23}.

Using \textit{JWST}/NIRCam data, \citet{li24} presented a CMD of NGC\,3370 and derived a TRGB distance modulus of $(m-M)_0 = 32.19 \pm 0.07$, consistent with the \textit{HST}/ACS-based result of $(m-M)_0 = 32.23 \pm 0.07$ from \citet{jan17a}.
We independently processed the same NIRCam dataset used by \citet{li24} and show the resulting CMD in the rightmost panel of Figure~\ref{fig_N3370a}.
We applied the same point-source selection criteria as in \citet{li24}, which were originally adopted from \citet{wei24}.
From this analysis, we measure a TRGB magnitude of $F090W = 27.92$ (Vega--Sirius), which is consistent with the value reported by \citet{li24}, $F090W_0 = 27.82 \pm 0.05$ (Vega--Vega), after accounting for an extinction of $A_{F090W} = 0.04$~mag and the zero-point offset of 0.04 mag (between the Vega--Vega and Vega--Sirius systems).

%%%%%%%%%%%%%%%%%%%%%%%%
%% Figure 12
%%%%%%%%%%%%%%%%%%%%%%%%
\begin{figure*}
\centering
\includegraphics[scale=0.8]{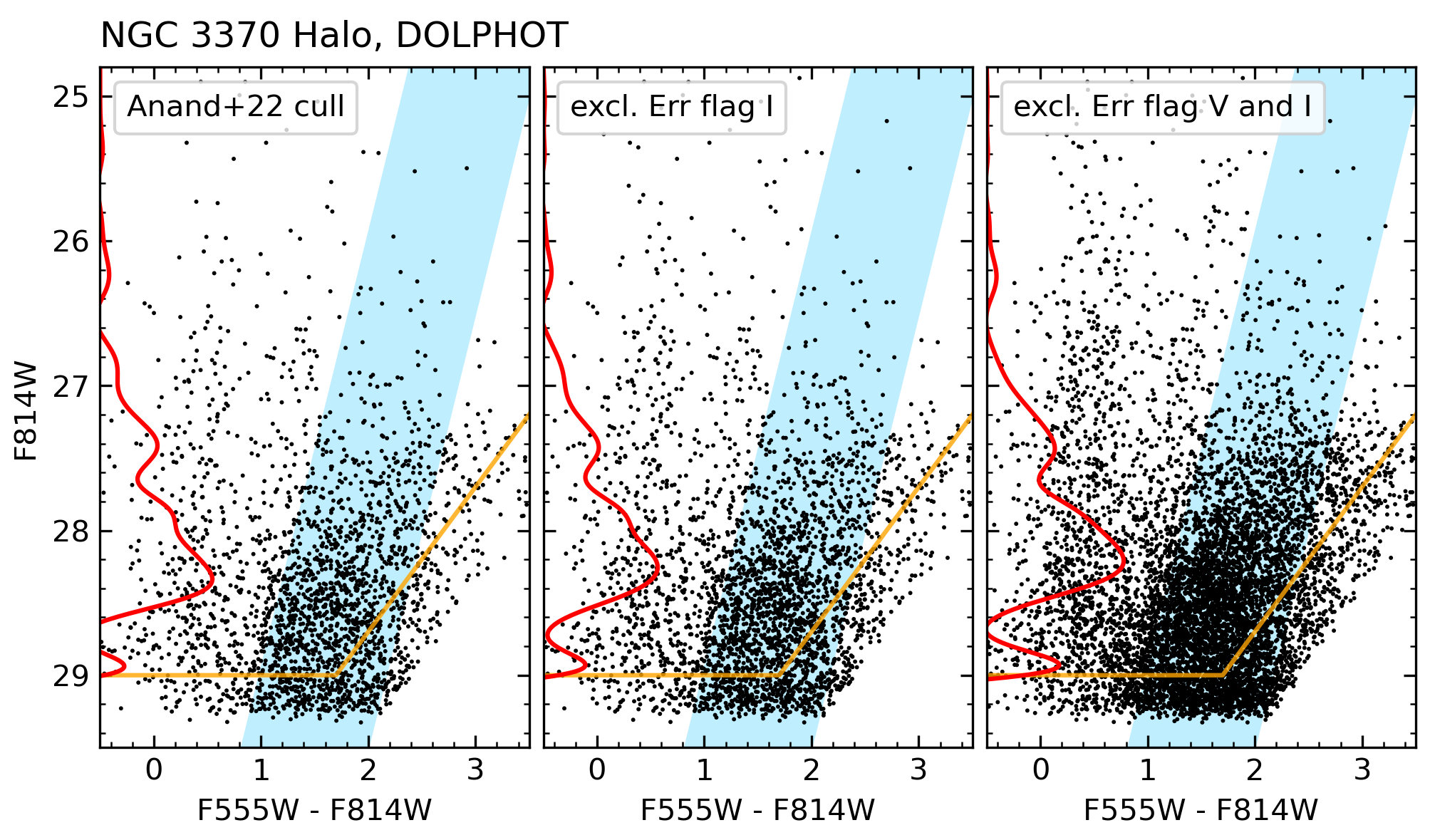}
\caption{CMDs of the NGC\,3370 halo ($\mathrm{SMA} > 1\farcm7$) from DOLPHOT processing of \textit{HST}/ACS data.
The standard (``normal'') DOLPHOT reduction was applied.
The left panel adopts the point-source selection (culls) used by \citet{ana22}.
The yellow lines indicate the SNR cuts of 4 in F814W and 2 in F555W; stars below these lines satisfy the looser SNR cuts of 3 in F814W and 1 in F555W.
The middle panel is the same as the left panel, but with the source selection performed without applying the \texttt{ErrorFlag} criterion in F814W.
The right panel is identical to the left panel, but with the source selection performed without applying the \texttt{ErrorFlag} criterion in both F555W and F814W.
From left to right, the RGB population becomes progressively more clearly defined.}
\label{fig_N3370b}
\end{figure*}

All three CMDs shown in Figure~\ref{fig_N3370a} apply an effective SNR cut of 3 in the $I$-band.
The small difference in the limiting magnitudes between the two \textit{HST} CMDs arises from photometric biases discussed in \citet{jan23}.
Both the \textit{HST} and \textit{JWST} CMDs reach approximately one magnitude below the TRGB.
This similarity in depth is expected.
Although \textit{JWST} provides higher sensitivity owing to its larger collecting area, the total exposure time of the NGC\,3370 NIRCam observations ($\sim$1{,}890$\,\mathrm{s}$) is more than an order of magnitude shorter than that of the \textit{HST}/ACS data ($\sim$24{,}000$\,\mathrm{s}$).
As a result, the effective depths of the two datasets are comparable.
It is therefore not surprising that the RGB population is robustly detected in the \textit{HST} data when it is also detected in the \textit{JWST} observations.

Our DOLPHOT-based CMD shown in Figure~\ref{fig_N3370a} still differs from that presented by \citet{ana22}.
The remaining differences arise primarily from two aspects of the photometric processing.

First, the two studies adopt different approaches to source-coordinate input in the DOLPHOT reductions.
In this work, we use source coordinates derived from the F814W images for the TRGB analysis, whereas \citet{ana22} employed coordinates extracted from both F814W and F555W images using the standard (``normal'') mode.

Second, the point-source selection criteria differ between the two analyses.
In this study, we apply a sharpness-based selection with \texttt{type}~=~1.
In contrast, \citet{ana22} adopted the following criteria, which is a modified version of the criteria presented in \citet{mac17}\\
(1) \texttt{ObjectType}~$\leq$~2;\\
(2) \texttt{ErrorFlag}~=~0 in both bands;\\
(3) $\mathrm{Crowd}{\rm F555W} + \mathrm{Crowd}{\rm F814W} < 0.8$; and\\
(4) $(\mathrm{Sharp}{\rm F555W} + \mathrm{Sharp}{\rm F814W})^2 < 0.075$.

To enable a more direct comparison, we processed the NGC\,3370 dataset using the normal-mode DOLPHOT configuration (Phot~A in \citet{jan23}) and applied the same source-selection criteria as those used by \citet{ana22}.
The resulting CMD is shown in Figure~\ref{fig_N3370b}.

The left panel of Figure~\ref{fig_N3370b} reproduces the CMD most directly comparable to that of \citet{ana22}.
The yellow lines indicate the stricter SNR cuts of 4 in F814W and 2 in F555W, identical to those adopted in \citet{ana22}; stars below these lines satisfy the looser SNR cuts of 3 in F814W and 1 in F555W.
Under these selections, only a weak density enhancement is visible, and the RGB population and TRGB are not clearly or only weakly defined.

The middle panel shows the same CMD after removing the requirement that \texttt{ErrorFlag}~=~0 in F814W.
With this restriction relaxed, a larger number of RGB stars becomes apparent.
The right panel shows the CMD without using any error-flag criteria in either F555W or F814W.
In this case, the stellar density increases substantially, and the majority of the detected sources occupy the expected RGB region, indicating that most of these stars are likely genuine RGB members.

Our comparisons show that different photometric reductions
and point-source selections can yield appreciably different
CMDs from the same imaging data.
While homogeneous photometric processing and selection
criteria provide consistency across a sample, their effects
can vary with the characteristics of the data.
For NGC\,3370 and other Cepheid-oriented fields, the
secondary-band imaging was obtained in F555W rather than
the more sensitive F606W.
In these lower-SNR observations, applying stringent
selection criteria could exclude genuine RGB stars
and weaken the TRGB feature measured in F814W.
These effects may contribute to the differences between
our CMDs and those of \citet{ana22}, alongside other
aspects of the photometric processing.

\begin{figure}
\centering
\includegraphics[scale=0.7]{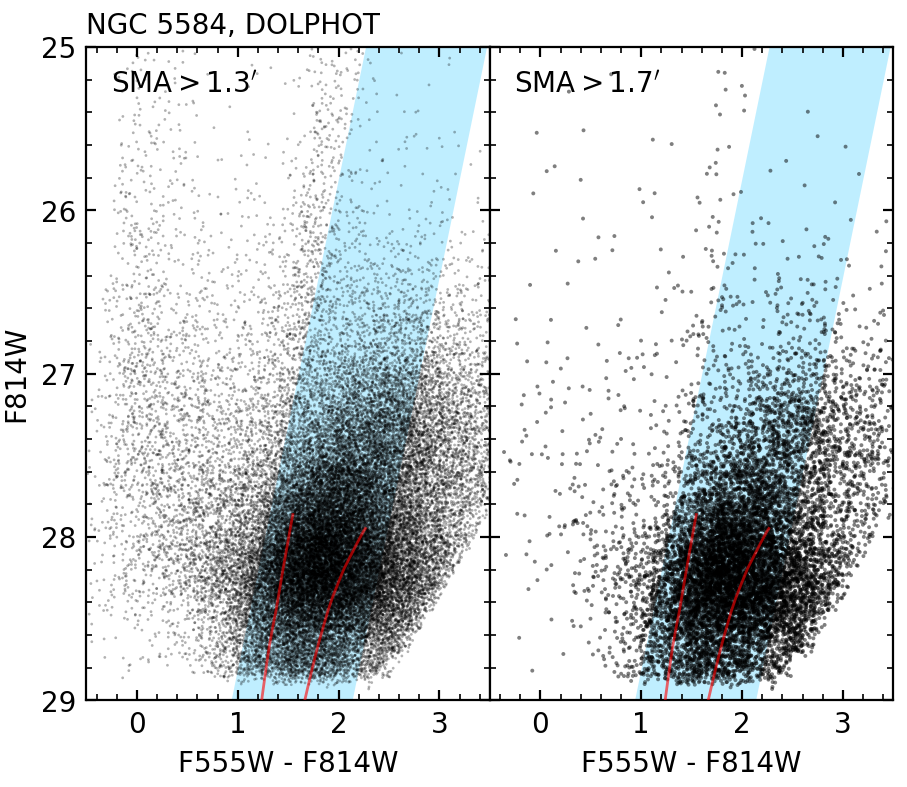}
\caption{CMDs of NGC\,5584 from our DOLPHOT photometry of
\textit{HST}/WFC3/UVIS imaging, selecting stars with
$\mathrm{SMA}>1\farcm3$ (left) and
$\mathrm{SMA}>1\farcm7$ (right).
Cyan bands indicate the approximate RGB domain.
Red curves show 10~Gyr PARSEC isochrones with
$[M/H]=-2.0$ and $-0.7$~dex.}

\label{N5584}
\end{figure}

Lastly, we also examined the CMD of NGC\,5584.
Although its WFC3/UVIS observations fall outside
our ACS/WFC sample, we processed them with DOLPHOT
as an additional test.
Figure~\ref{N5584} shows the resulting CMDs
for two spatial selections.
The selection extending farther inward
($\mathrm{SMA}>1\farcm3$, left) includes part of the stellar disk.
Its CMD shows stellar populations spanning a range of ages as expected:
young main-sequence and red helium-burning stars,
intermediate-age AGB stars, and, notably, old RGB stars.
In the outer region ($\mathrm{SMA}>1\farcm7$, right),
the younger populations are less prominent,
while the RGB population stands out more clearly.
A density enrichment near $F814W\simeq27.8$~mag marks the apparent location of the TRGB.
However, the photometry is relatively shallow,
with detected source counts declining rapidly
beyond $F814W\simeq28.5$~mag, making a
TRGB measurement challenging.
Deeper imaging with \textit{JWST}/NIRCam would help
clarify the TRGB in this galaxy \citep[e.g.,][]{li24}.

%%%%%%%%%%%%%%%%%%%%%%%%
%% Figure 13
%%%%%%%%%%%%%%%%%%%%%%%%

\subsection{Assessing the Effect of Sample Selection}
\label{sample_effect}

It has recently been suggested that the CCHP SN~Ia sample
selection favors a lower value of $H_0$ \citep{li26}.
For the 24 SNe~Ia included in the CCHP sample \citep{fre25} and the
11 additional SNe~Ia, \citet{li26} report a difference
of 0.102~mag in mean standardized absolute magnitude,
with the additional sample being fainter.
The corresponding values of $H_0$ are 70.7 and
$74.1~\mathrm{km\,s^{-1}\,Mpc^{-1}}$, respectively
(their Table~4).
Because the inferred SN~Ia absolute magnitudes depend
directly on the adopted host-galaxy distances,
we examine whether differences in those distances
contribute to the reported offset.

\begin{figure*}
\centering
\includegraphics[scale=1.1]{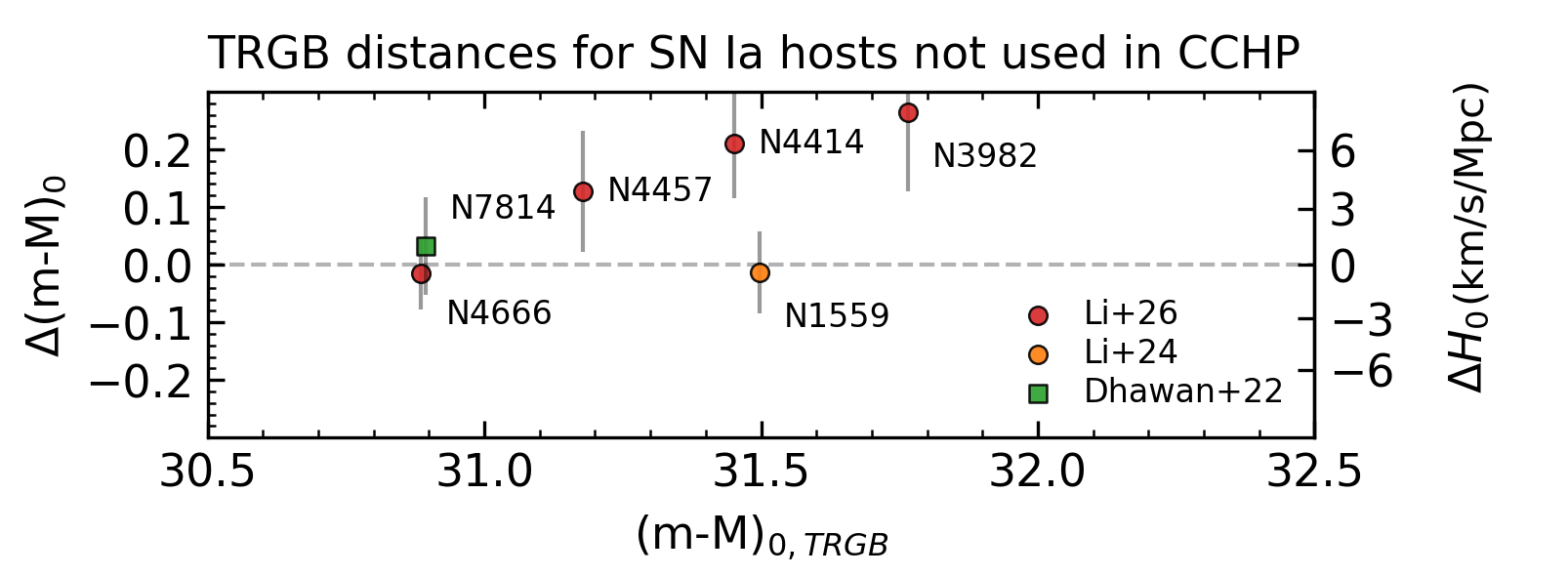}
\caption{
Comparison of TRGB distances from this work with those adopted by \citet{li26} for SN~Ia hosts not included in the CCHP calibration sample.
Here, $\Delta(m-M)_0$ denotes the difference in distance modulus (this work minus the value adopted by \citealt{li26}).
Red, orange, and green circles indicate distances measured by \citet{li26}, \citet{li24}, and \citet{dha22}, respectively.
The right axis shows the corresponding difference in $H_0$
(comparison minus this work).
Positive offsets indicate smaller distances and higher
inferred values of $H_0$ in the comparison studies.
}
\label{fig_comp_cchpunused}
\end{figure*}

Our sample includes the host galaxies of seven of
these 11 additional SNe~Ia.
Six are hosts not previously included in the CCHP
calibration sample; the seventh, NGC\,1448,
was already included through a different SN~Ia.\footnote{
NGC\,1448 was included in the CCHP sample through
SN~2001el, whereas its sibling SN~2021pit belongs
to the additional SN~Ia sample considered by \citet{li26}.
Our distance modulus agrees with their adopted value
to within 0.01~mag, so replacing the distance has
negligible effect on this calibrator.
SN~2021pit yields an individual value of
$H_0\simeq63~\mathrm{km\,s^{-1}\,Mpc^{-1}}$
in their analysis and thus contributes toward a lower,
rather than higher, $H_0$.
}
Figure~\ref{fig_comp_cchpunused} compares our distances
with those adopted by \citet{li26} for the six
previously unused hosts.
Three---NGC\,1559, NGC\,4666, and NGC\,7814---agree
to within 0.03~mag.
For the remaining three---NGC\,3982, NGC\,4414,
and NGC\,4457---our distance moduli are larger
by
0.26, 0.21, and 0.13~mag, respectively. 
The unweighted mean difference for these three hosts
is 0.20~mag.

These differences directly affect the SN~Ia calibration.
Larger host distances imply brighter SN~Ia absolute
magnitudes and consequently lower inferred values of $H_0$.
Table~\ref{tab:sample_distance_effect} illustrates this
effect for the three discrepant hosts.
Holding the standardized SN~Ia apparent magnitudes
and the Hubble-flow relation fixed, substituting our
distances lowers their individual inferred values
of $H_0$ by approximately
$4$--$9~\mathrm{km\,s^{-1}\,Mpc^{-1}}$.
These shifts describe the response of individual
calibrators, rather than a revised value of $H_0$
for the full additional sample.

These relatively large distance uncertainties give the
three hosts little weight in a TRGB-only comparison.
In the SN~Ia calibration, however, each calibrator's
error budget also includes the intrinsic scatter of
standardized SN~Ia luminosities.
Adding a comparable scatter term in quadrature for
each calibrator compresses the range of relative weights,
so these hosts are down-weighted less strongly than
in the distance comparison alone.
Their coherent distance offsets can therefore still
shift the mean calibrated SN~Ia absolute magnitude
appreciably.

%%%%%%%%%%%%%%%%%%%%%%%%
%% Figure 13
%%%%%%%%%%%%%%%%%%%%%%%%

\begin{deluxetable}{llccc}
\tabletypesize{\scriptsize}
\tablecaption{
Effect of Adopted Host Distances on Individual
SN~Ia Calibrators
\label{tab:sample_distance_effect}
}
\tablehead{
\colhead{Host} &
\colhead{SN~Ia} &
\colhead{$\Delta\mu$} &
\colhead{$H_{0,\mathrm{Li26}}$} &
\colhead{$H_{0,\mathrm{revised}}$} \\
\colhead{} &
\colhead{} &
\colhead{(mag)} &
\multicolumn{2}{c}{
($\mathrm{km\,s^{-1}\,Mpc^{-1}}$)
}
}
\startdata
NGC\,3982 & SN~1998aq  & +0.26 & 73.9 & 65.4 \\
NGC\,4414 & SN~2021J   & +0.21 & 77.8 & 70.6 \\
NGC\,4457 & SN~2020nvb & +0.13 & 75.6 & 71.3 \\
\enddata
\tablecomments{
$\Delta\mu$ is our distance modulus minus that adopted
by \citet{li26}.
The updated individual values of $H_0$ are obtained
by changing only the host distance, while holding
the standardized SN~Ia apparent magnitude and
the Hubble-flow relation fixed.
}
\end{deluxetable}

External distance measurements provide mixed support
for the three discrepant hosts.
For NGC\,3982, \citet{rie16} and \citet{rie22} report
Cepheid distance moduli of $31.737\pm0.069$ and
$31.724\pm0.072$~mag, respectively.
Our TRGB distance modulus of $31.764\pm0.067$~mag
agrees with these values to within 0.04~mag,
whereas the value of $31.50\pm0.13$~mag measured
and adopted by \citet{li26} is smaller by
approximately 0.22--0.24~mag.
Although the Cepheid calibrations are not fully
independent of each other, their agreement with
our measurement supports the larger distance
to this host.
For NGC\,4414, however, the Cepheid distance modulus
of $31.24\pm0.05$~mag from \citet{fre01} is close
to the value measured by \citet{li26} and is 0.21~mag
smaller than ours.
For NGC\,4457, the TRGB distance modulus of
$31.12^{+0.01}_{-0.03}$~mag from \citet{new26}
lies between the two results:
it is 0.07~mag larger than the value reported by \citet{li26}
and approximately 0.06~mag smaller than ours.
These comparisons do not yet resolve all three
host-distance discrepancies.

The higher $H_0$ inferred from the additional SN~Ia sample
depends in part on the adopted host-galaxy distances.
Using our distances lowers the values inferred from
three of these calibrators, although a full recalibration
is needed to determine how much this reduces the difference
between the two subsamples.
The reported difference therefore cannot be interpreted
as an effect of SN~Ia sample selection alone without
accounting for the differences in host-galaxy distances.

\section{Summary}

We have presented a blinded, homogeneous TRGB distance
analysis of 26 nearby SN~Ia host galaxies using new and
archival \textit{HST}/ACS observations.
Our main results are as follows:

\begin{enumerate}

\item
All galaxies were processed with a consistent
DOLPHOT-based pipeline, including empirical aperture
corrections and artificial-star tests.
The error budget accounts for uncertainties in photometry,
stellar selection, and TRGB detection 
(Sections~\ref{pipeline} and \ref{sec:distance_errors}).

\item
Three researchers independently measured the TRGB
from photometry blinded with galaxy-specific magnitude
offsets.
Their pairwise mean and median differences are at the
0.01~mag level, with a scatter of about 0.1~mag (Section~\ref{double_blind}).

\item
We quantified possible offsets in Sobel-based TRGB
measurements using extensive ASLF tests.
We found recovery offsets ranging from $-0.042$ to
$+0.042$~mag across our galaxy sample.
Although the mean offset is small, the offsets for
individual galaxies are not always negligible.
We corrected each measurement for its ASLF offset
before deriving the final distance
(Section~\ref{sec:distance_errors}).

\item
We also tested Sobel edge detectors with different weighting
schemes and found a small but measurable mean offset
of 0.028~mag.
Applying the corresponding offsets determined from
ASLF tests reduced the mean difference to approximately
zero, demonstrating the importance of ASLF-based
corrections for accurate TRGB measurements with
Sobel filters (Section~\ref{sec:wei_unwei}).

\item
Our distances agree with previous CCHP TRGB distances
to within 0.03~mag in the weighted mean and with recent
\textit{JWST} TRGB distances to within 0.01~mag.
For 15 galaxies in common with \citet{rie22}, the weighted
mean difference between our TRGB distances and the published
Cepheid distances is $+0.04$~mag, with a scatter of 0.09~mag.
These comparisons include differences in the adopted
calibrations (Section~\ref{sec:comparison}).

\item
Our TRGB distances agree with the CCHP JAGB distances
of \citet{lee25}, with a weighted mean difference of
$+0.008$~mag and a scatter of 0.046~mag.
The comparison with \citet{li25} shows a similarly small
scatter of 0.047~mag but a larger mean difference of
$+0.059$~mag, associated with differences in the adopted
JAGB calibration (Section~\ref{sec:comp_jagb}).

\item
Comparisons with some other HST TRGB studies show larger
offsets or scatter.
In particular, our distance moduli for NGC\,3982,
NGC\,4414, and NGC\,4457 exceed those of \citet{li26}
by 0.26, 0.21, and 0.13~mag, respectively.
These differences affect the inferred SN~Ia luminosities;
their implications for SN~Ia sample comparisons are
discussed in Section~\ref{sample_effect}.

\item
Combining our distances with the independent SN~Ia analysis
of \companioncite{dha26} gives
\[
\begin{aligned}
H_0 ={}& 68.65 \pm 0.98~{\rm (stat)}
                  \pm 1.21~{\rm (sys, SN)} \\
       & \pm 1.2~{\rm (sys, TRGB)}
         ~\mathrm{km\,s^{-1}\,Mpc^{-1}}.
\end{aligned}
\]
The two systematic terms represent uncertainties from
the SN~Ia analysis and the TRGB calibration, respectively.

\end{enumerate}

\acknowledgments

This study uses new and archival observations from the NASA/ESA Hubble Space Telescope. We obtained the data through the Space Telescope Science Institute (STScI). The Association of Universities for Research in Astronomy, Inc., operates STScI under NASA contract NAS5-26555. 
The observations used in this study were taken under HST programs GO-17079.
This research has made use of the NASA/IPAC Extragalactic Database (NED),
which is operated by the Jet Propulsion Laboratory, California Institute of Technology,
under contract with the National Aeronautics and Space Administration. %
S.D. is supported by UK Research and Innovation (UKRI) under the UK government’s Horizon Europe funding Guarantee EP/Z000475/1. 
M.G.L. was supported by the National Research Foundation of Korea(NRF) grant funded by the Korea government(MSIT) (RS-2024-00340832).
AbbVie provided no funding for this research and
had no role in its design, conduct, data analysis,
or manuscript preparation.

\clearpage

\appendix{}

\section{Quantifying the Point Selection Criteria} \label{app_source_selection}

Any photometric catalog can include various types of sources broadly classified into three categories: 
1) extended sources (e.g., background galaxies, blended sources), 
2) point sources (e.g., stars in the Milky Way or target galaxies, as well as unresolved background galaxies), and 
3) artifacts (e.g., cosmic rays and hot pixels).
Isolating point sources is crucial for studying resolved stellar populations, particularly in galaxy outskirts where stellar density is low and contamination from other sources is significant. 
A well-defined point source selection enhances the detection of key features (e.g., TRGB) and maximizes the scientific yield without requiring additional telescope time.

PSF photometry provides diagnostic parameters such as error, sharpness, and crowding to assess the quality of photometry. In the literature, point source selection has utilized these parameters through either magnitude-dependent non-linear functions or magnitude-independent fixed-value cuts. While these methods have proven effective, questions remain about how stringent the cuts should be and why a magnitude-independent approach is appropriate, given the increasing scatter (e.g., in sharpness and crowding) at fainter magnitudes.

\begin{figure*}
\centering
\includegraphics[scale=1]{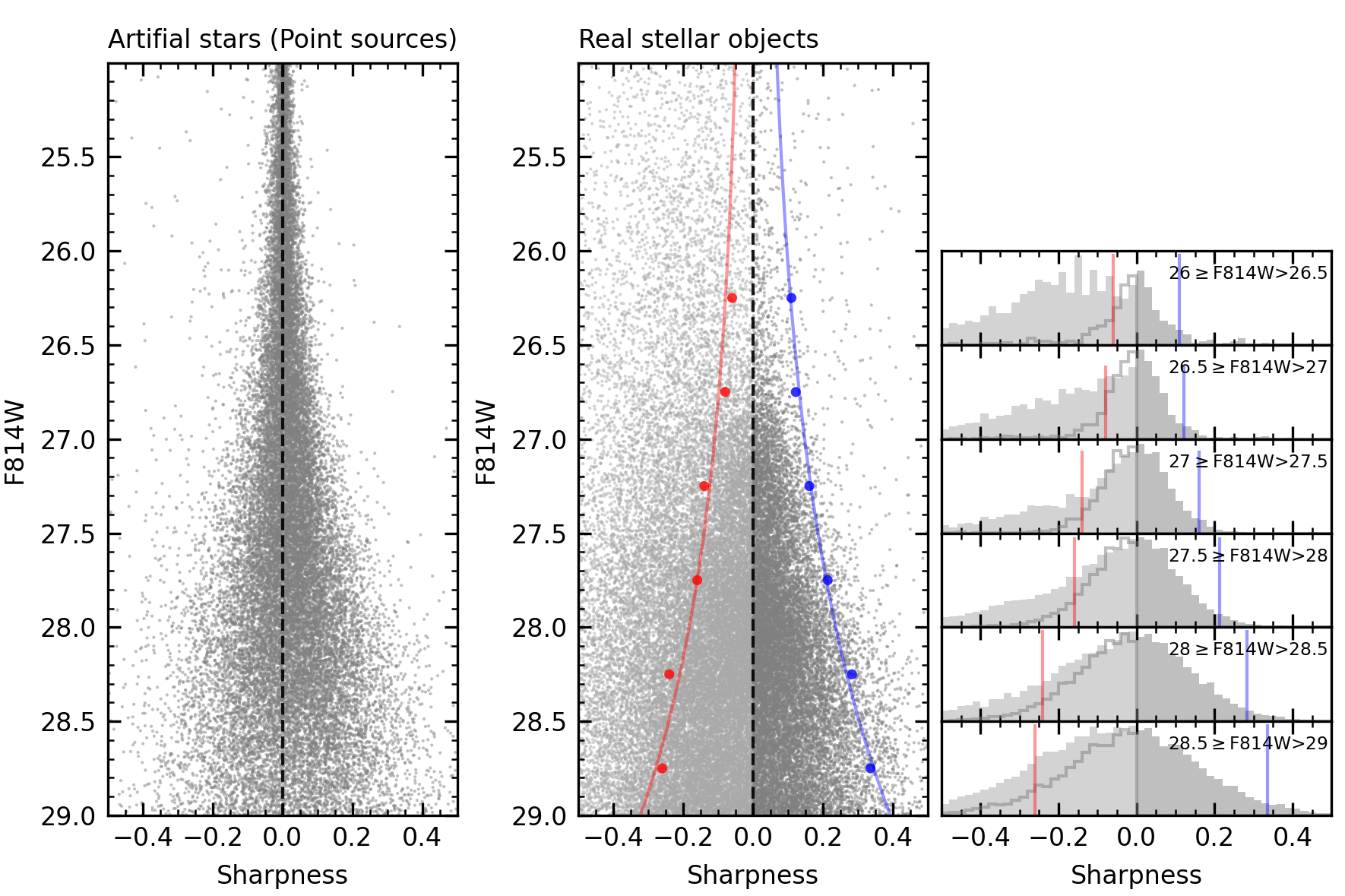}
\caption{
Illustration of quantifying the point source selection criteria. 
(Left) Sharpness distribution of artificial stars (point sources), which is largely symmetric around sharpness = 0. 
(Middle) Sharpness distribution of real stellar objects, showing an asymmetric shape due to the presence of background galaxies and artifacts. 
(Right) Sharpness histograms of real stellar objects in each magnitude bin.
The blue vertical line indicates the 2$\sigma$ threshold, derived to exclude non-stellar objects (e.g., hot pixels and cosmic rays). 
The red vertical line marks the boundary for excluding extended sources (e.g., background galaxies), where the contribution of extended sources exceeds that of point sources. 
In the middle panel, the boundaries are marked by red and blue dots, and fitted with an exponential function (lines). 
Sources between the two lines are classified as point sources.
}
\label{figA1}
\end{figure*}

In the case of \texttt{DOLPHOT}, used for this study's photometry, commonly used parameters include \texttt{Type}, \texttt{sharpness}, \texttt{crowding}, and \texttt{SNR}. 
We referred to previous studies in the point source selection \citep[e.g.,][]{rej05, wil07, dal09, jac09, rad11} and applied modifications optimized for our TRGB analysis, illustrated in Figure~\ref{figA1} for NGC~7250.
The sharpness distribution of point sources is expected to be symmetric around zero, serving as a basis for distinguishing point sources from others (left panel). However, the observed sharpness distribution is asymmetric due to contamination: background galaxies skew toward negative sharpness, while artifacts skew toward positive sharpness (middle panel). To refine the selection, we analyze the sharpness distribution across magnitude bins, considering positive and negative sharpness separately (right panels).

On the positive side of the sharpness values, most genuine point sources cluster around sharpness = 0, while artifacts exhibit extreme sharpness values. We fit the positive sharpness distribution with a Gaussian centered at zero and measure the scatter ($\sigma$) in each magnitude bin. A $2\sigma$ boundary (blue vertical lines) encloses most genuine point sources while isolating outliers, primarily cosmic rays and hot pixels.

On the negative side of the sharpness values, we differentiate point sources from extended sources. Assuming symmetry in the sharpness distribution, we mirror the positive sharpness histogram onto the negative side (thick gray lines). The excess above this mirrored histogram represents the contribution of extended sources. We define a boundary (red vertical line) where extended sources begin to dominate, ensuring a high signal of genuine point sources.

The positive and negative boundaries are marked as dots and fitted with an exponential function: 

\begin{equation}
{\rm Sharpness} = \alpha \pm {\rm exp}(\beta\times(F814W - \gamma)),
\end{equation}

where $\alpha = \pm0.03$ was adopted to represent the sharpness scatter of point sources at the bright end. 
The fit yields $\beta = 0.57$ and $\gamma = 30.7$ for the positive side and $\beta = 0.58$ and $\gamma = 31.0$ for the negative side. Sources between the two boundaries are classified as point sources.
The best-fit parameters for the remaining galaxies in the sample are summarized in Table~\ref{tab:source_selection}.

We primarily used the sharpness parameter for point source selection because the target fields in this study often exhibit a density gradient, and sharpness is largely insensitive to stellar crowding. However, this approach can be combined with other parameters, such as error or crowding-based cuts, to further refine the selection.

\begin{deluxetable}{lcccc}
\tabletypesize{\footnotesize}
\tablecaption{Sharpness-Based Point-Source Selection Criteria\label{tab:source_selection}}
\tablehead{
\colhead{Galaxy} &
\multicolumn{2}{c}{Positive Sharpness Cut} &
\multicolumn{2}{c}{Negative Sharpness Cut} \\
\cline{2-5}
&
\colhead{$\beta$} &
\colhead{$\gamma$} &
\colhead{$\beta$} &
\colhead{$\gamma$}
}
\startdata
M101  & 0.90 & 29.0 & 0.60 & 30.5 \\
M66   & 0.90 & 29.1 & 0.92 & 29.1 \\
M85   & 0.62 & 29.9 & 1.09 & 29.2 \\
M96   & 1.02 & 29.0 & 0.99 & 29.3 \\
N1309 & 0.54 & 31.6 & 0.58 & 31.9 \\
N1316 & 0.71 & 30.6 & 0.79 & 30.5 \\
N1365 & 0.75 & 30.6 & 0.65 & 31.6 \\
N1404 & 0.59 & 30.4 & 0.74 & 29.8 \\
N1448 & 0.71 & 30.5 & 0.70 & 31.1 \\
N1559 & 0.58 & 30.7 & 0.68 & 30.8 \\
N3021 & 0.66 & 31.0 & 0.63 & 32.4 \\
N3370 & 0.41 & 32.6 & 0.33 & 34.7 \\
N3972 & 0.57 & 30.4 & 0.93 & 29.8 \\
N3982 & 0.50 & 30.6 & 0.62 & 30.9 \\
N4038 & 0.89 & 29.7 & 1.17 & 29.2 \\
N4414 & 0.58 & 30.2 & 0.71 & 29.8 \\
N4424 & 0.77 & 29.7 & 0.88 & 29.9 \\
N4457 & 0.73 & 29.9 & 1.02 & 29.5 \\
N4526 & 0.90 & 29.6 & 1.05 & 29.4 \\
N4527 & 0.73 & 29.3 & 0.86 & 29.2 \\
N4536 & 0.71 & 29.9 & 0.77 & 29.9 \\
N4639 & 0.44 & 31.5 & 0.80 & 30.7 \\
N4666 & 0.86 & 29.0 & 1.38 & 28.5 \\
N5643 & 0.81 & 29.5 & 0.74 & 30.5 \\
N7250 & 0.57 & 30.7 & 0.58 & 31.0 \\
N7814 & 0.87 & 29.9 & 0.80 & 29.9 \\
\enddata
\end{deluxetable}

\clearpage

\section{CMDs and TRGB Diagnostics for All Other Galaxies} \label{CMDs_all targets}
\begin{figure*}[ht]
\centering
\includegraphics[scale=0.70]{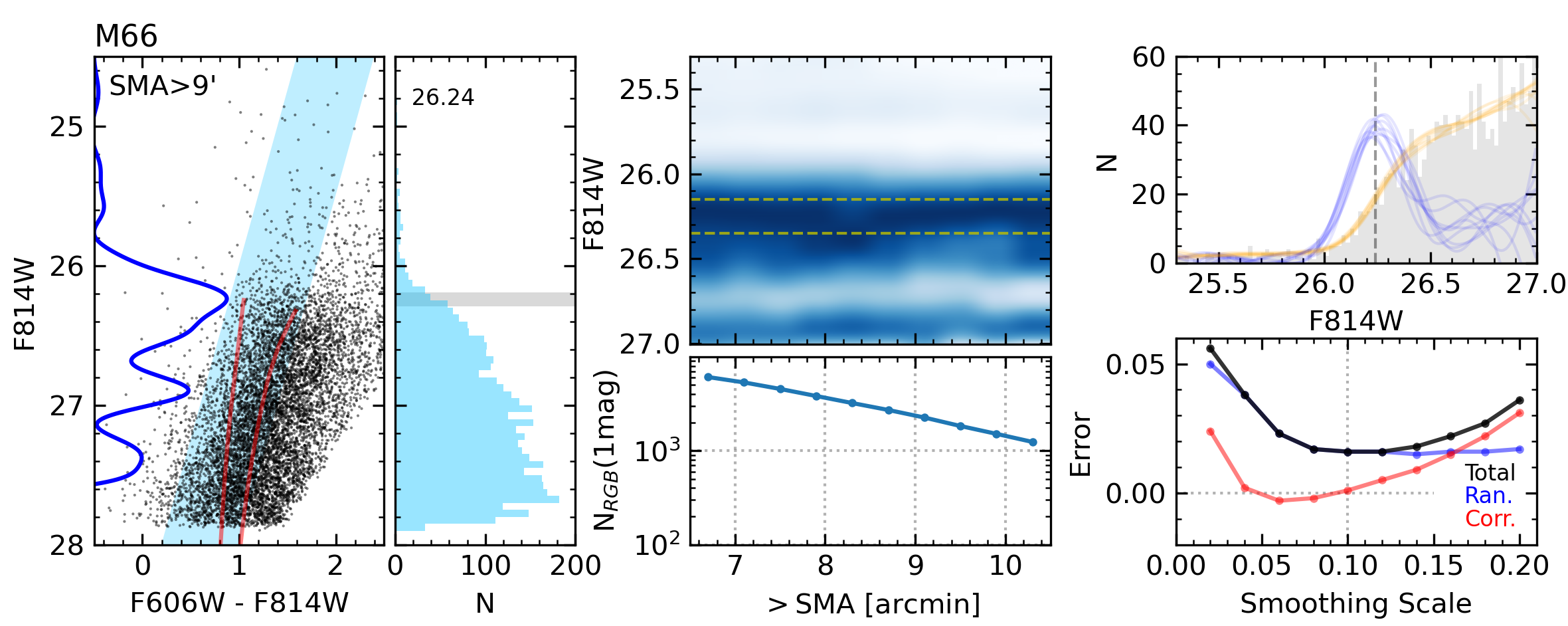}
 \includegraphics[scale=0.70]{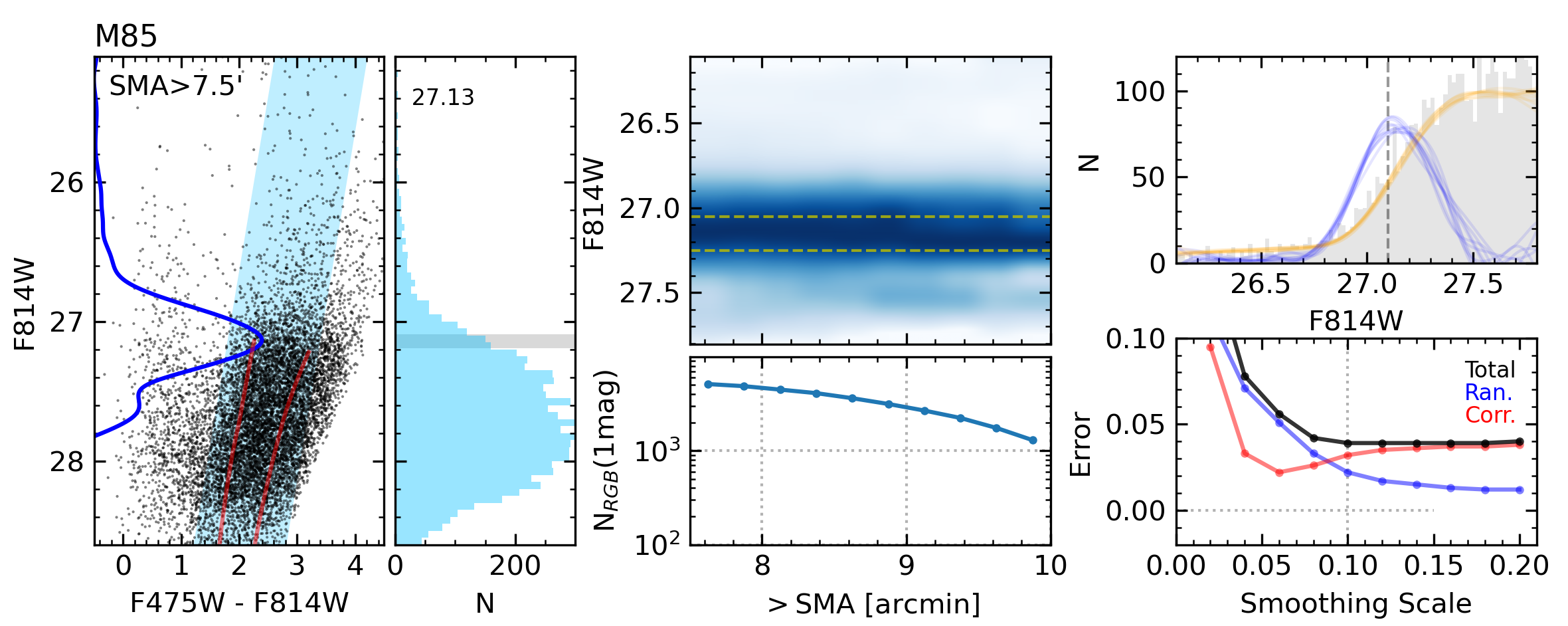}
 \includegraphics[scale=0.70]{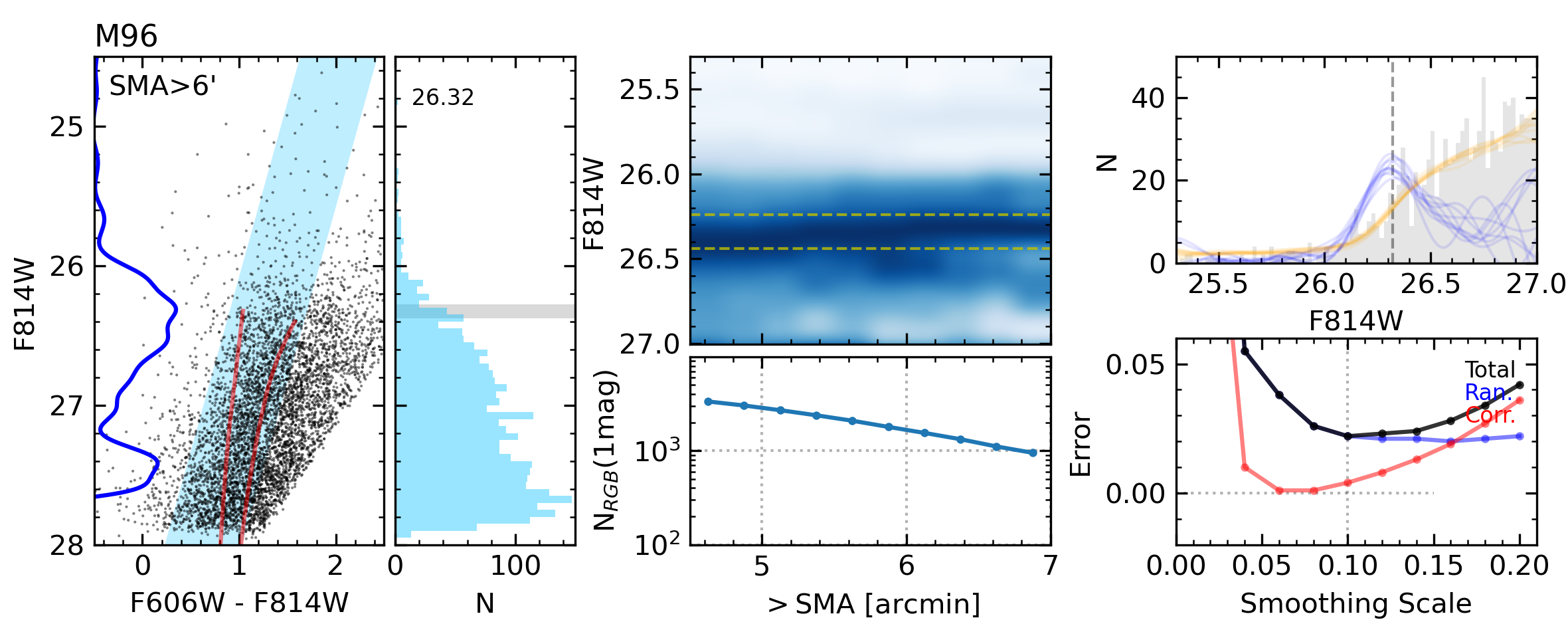}
\caption{CMDs and TRGB diagnostics for M66, M85, and M96, shown in the same format as Figure~\ref{fig_cmd}.}
\label{fig_cmd_appendix_1}
\end{figure*}

\begin{figure*}[ht]
\centering
\includegraphics[scale=0.70]{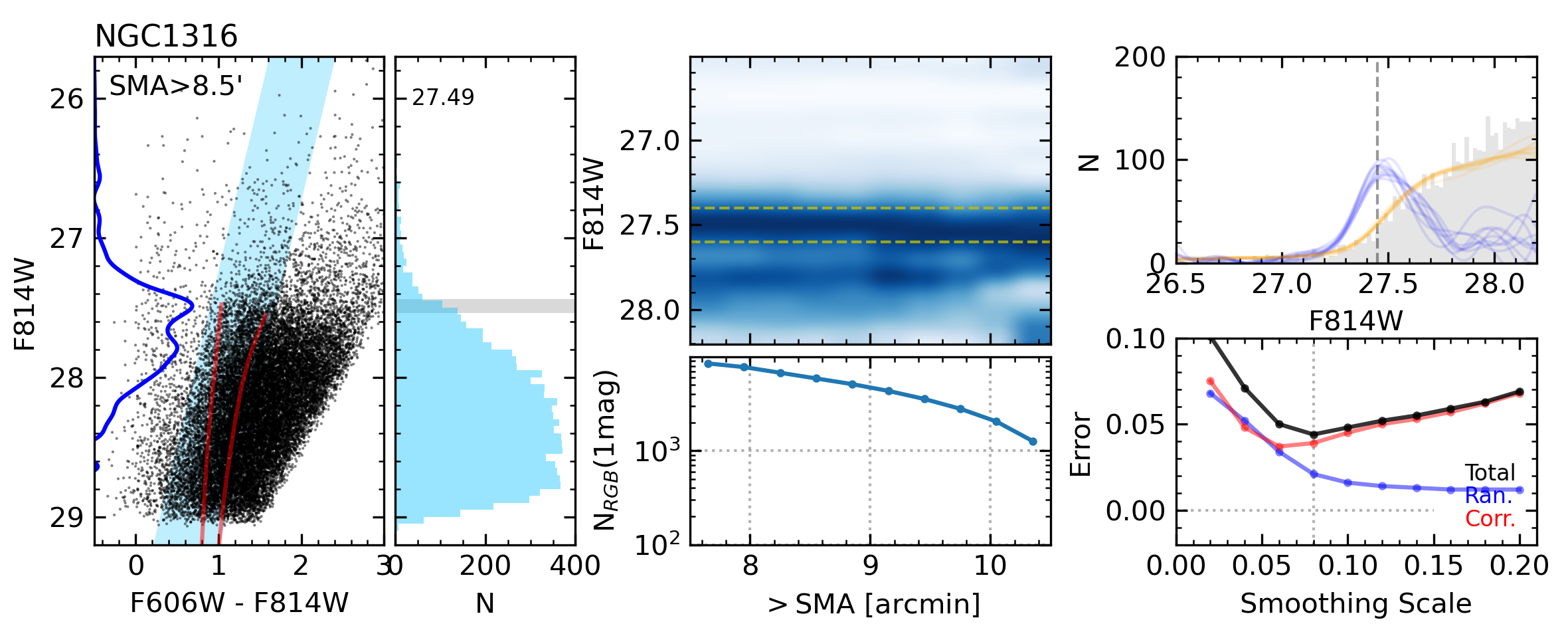}\\[3pt]
\includegraphics[scale=0.70]{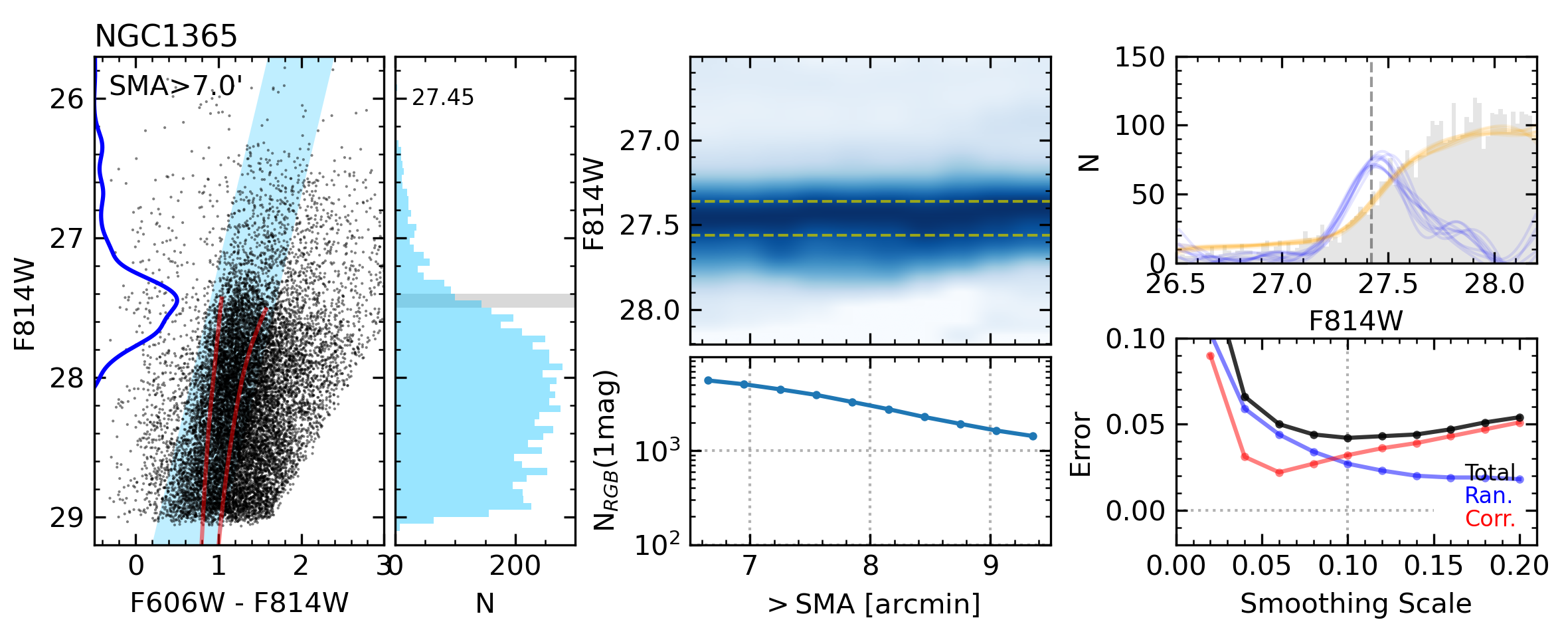}\\[3pt]
\includegraphics[scale=0.70]{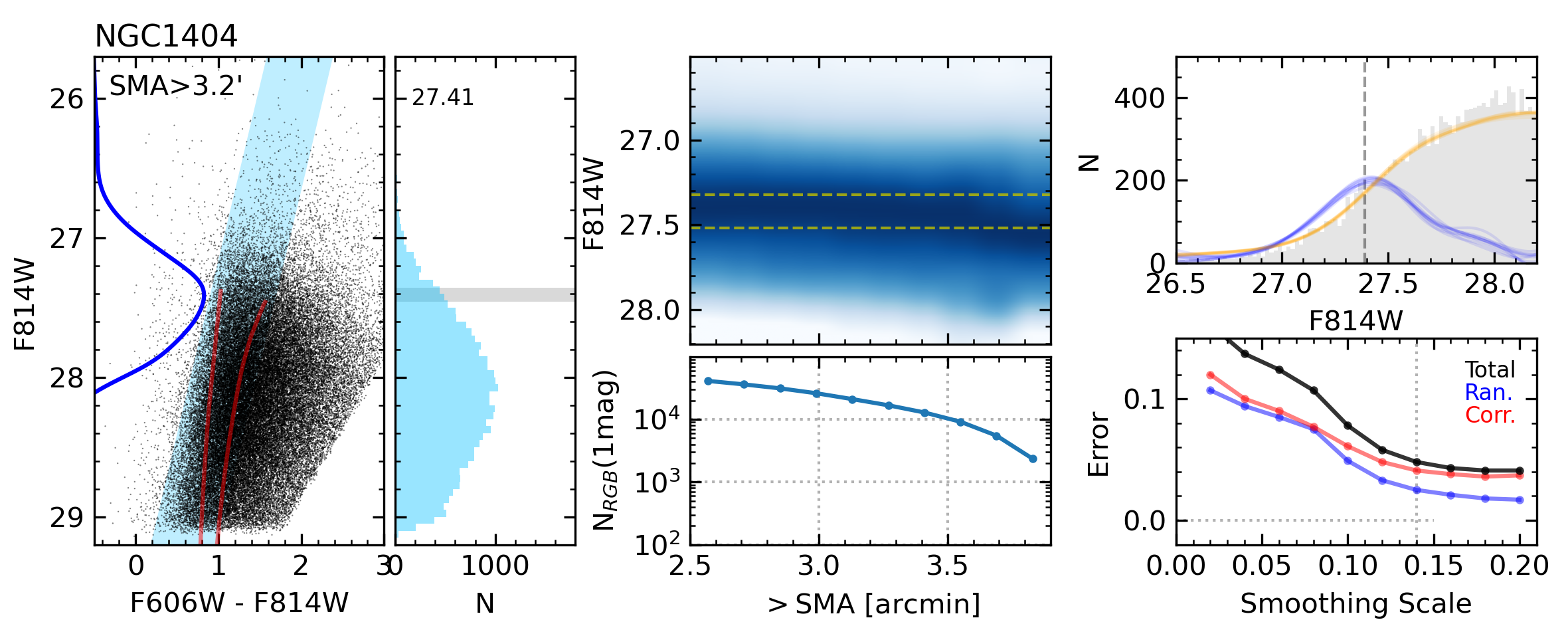}\\[3pt]
\includegraphics[scale=0.70]{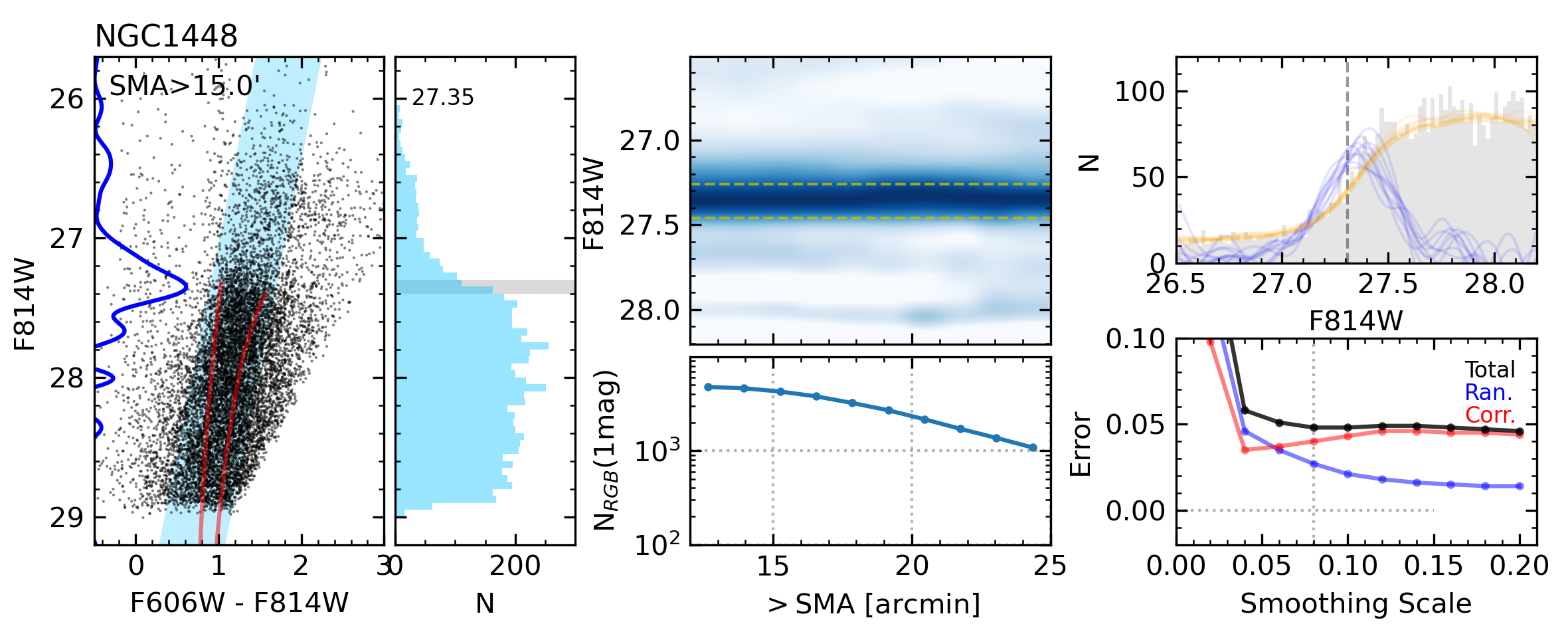}\\[3pt]
\caption{CMDs and TRGB diagnostics for NGC\,1316, NGC\,1365, NGC\,1404, and NGC\,1448 shown in the same format as Figure~\ref{fig_cmd}.}
\label{fig_cmd_appendix_2}
\end{figure*}

\begin{figure*}[ht]
\centering
\includegraphics[scale=0.70]{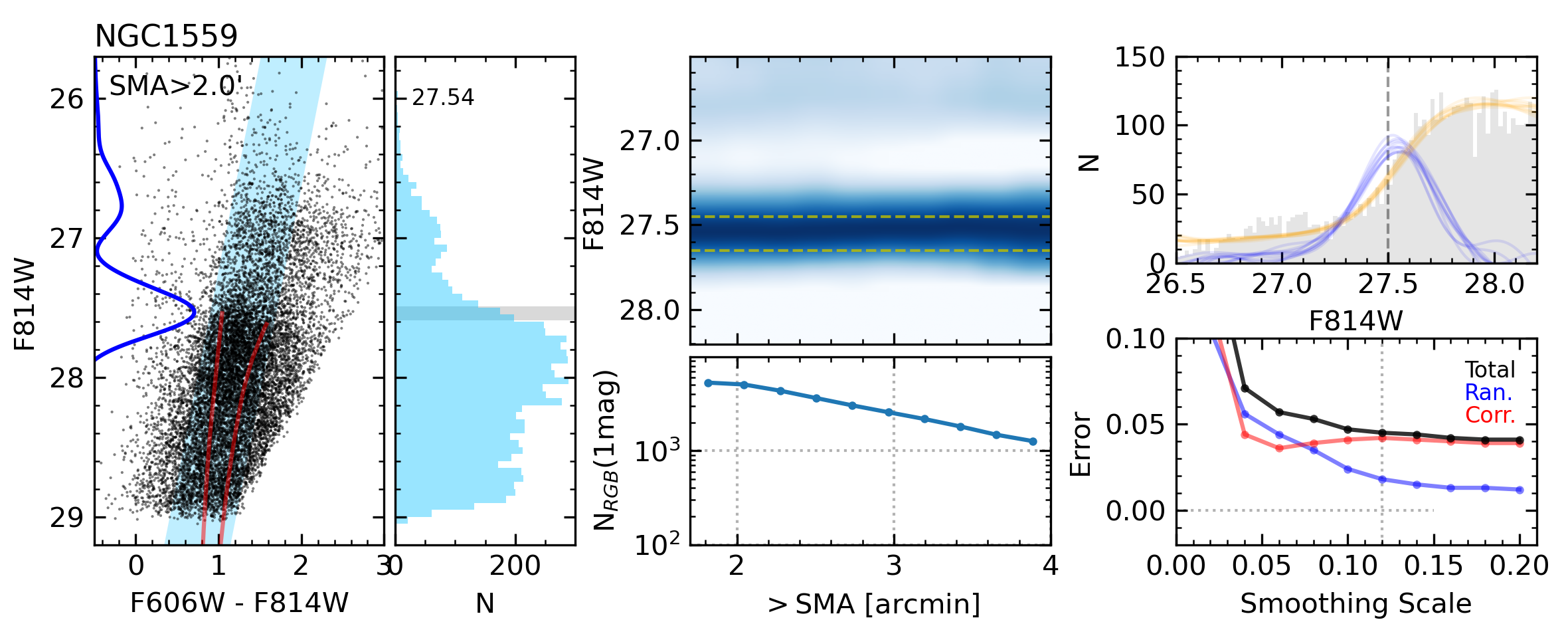}\\[3pt]
\includegraphics[scale=0.70]{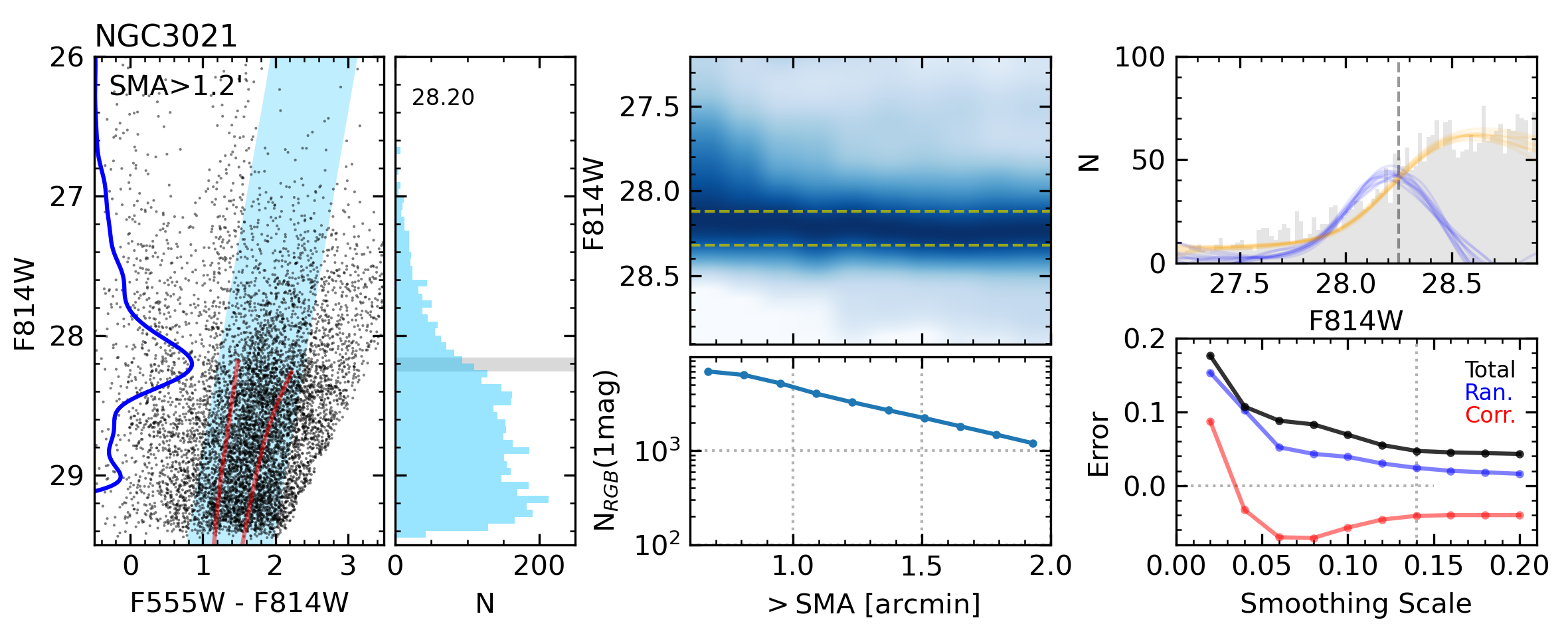}\\[3pt]
\includegraphics[scale=0.70]{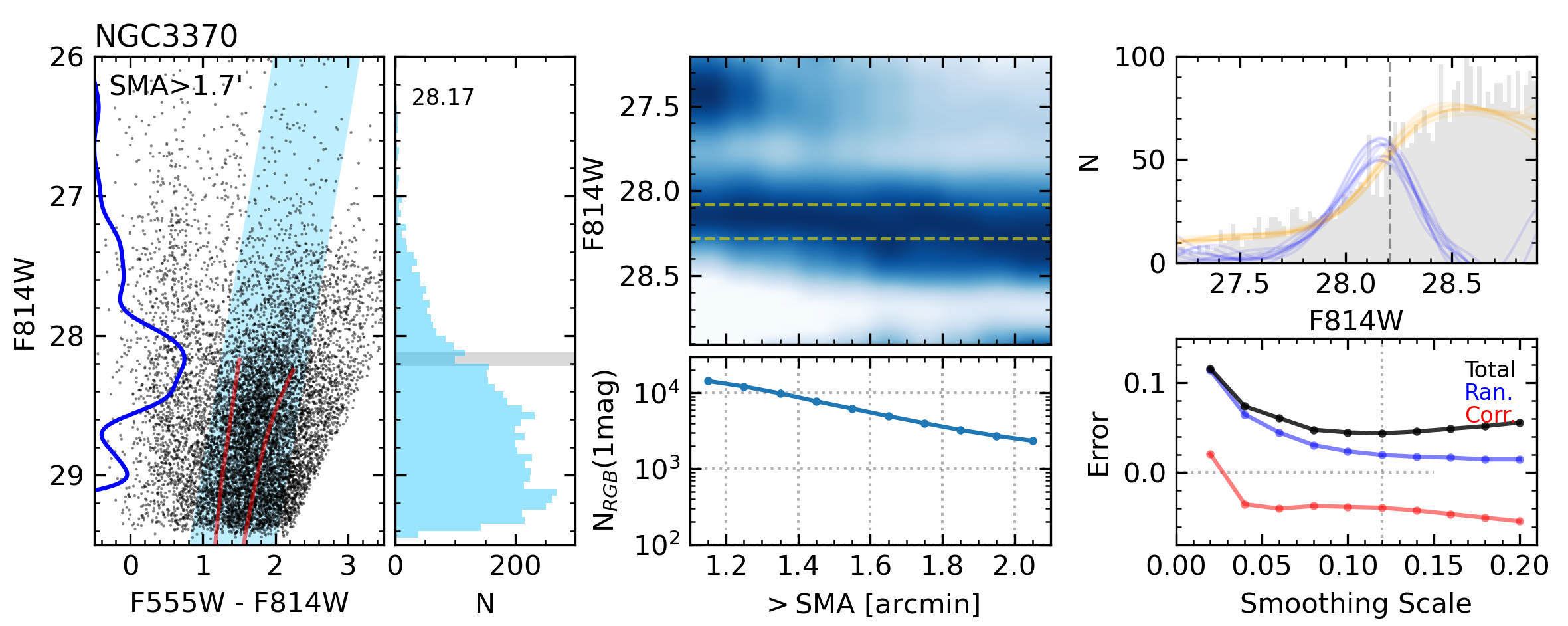}\\[3pt]
\includegraphics[scale=0.70]{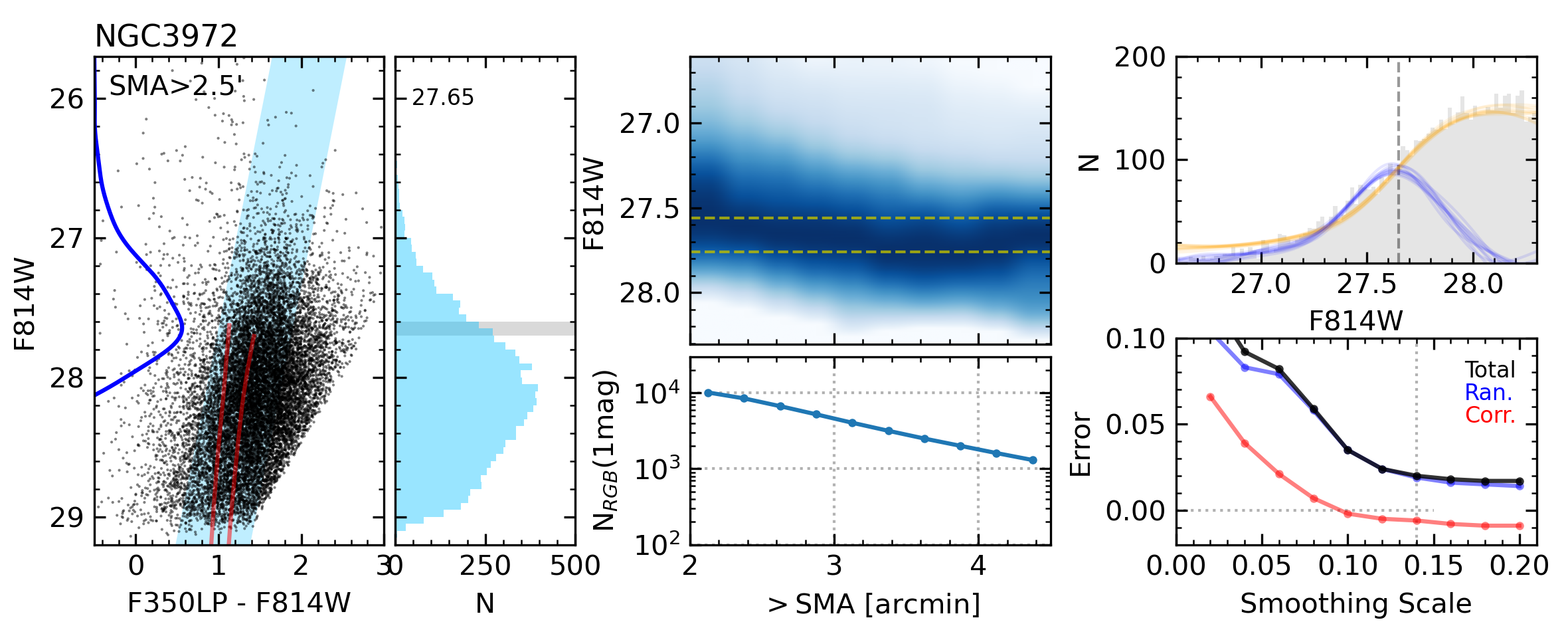}\\[3pt]
\caption{CMDs and TRGB diagnostics for NGC\,1559, NGC\,3021, NGC\,3370, and NGC\,3972 shown in the same format as Figure~\ref{fig_cmd}.}
\label{fig_cmd_appendix_3}
\end{figure*}

\begin{figure*}[ht]
\centering
\includegraphics[scale=0.70]{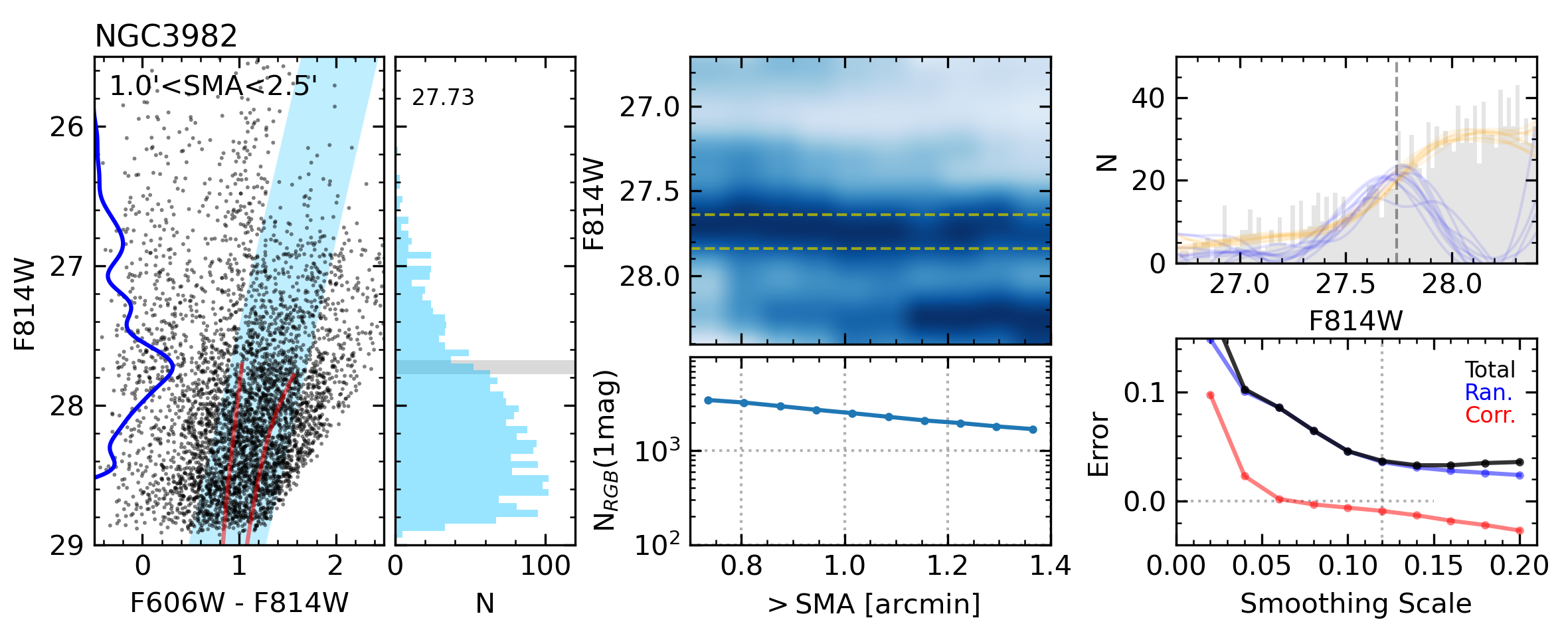}\\[3pt]
\includegraphics[scale=0.70]{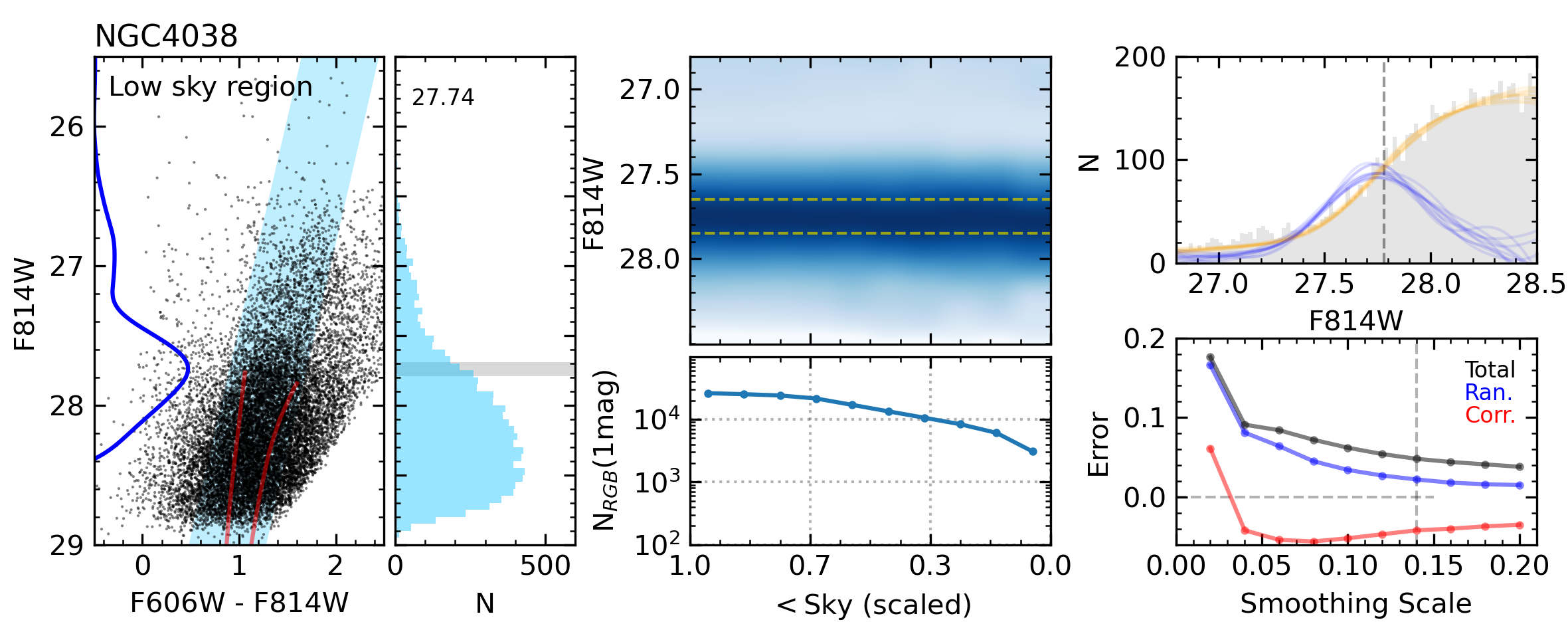}\\[3pt]
\includegraphics[scale=0.70]{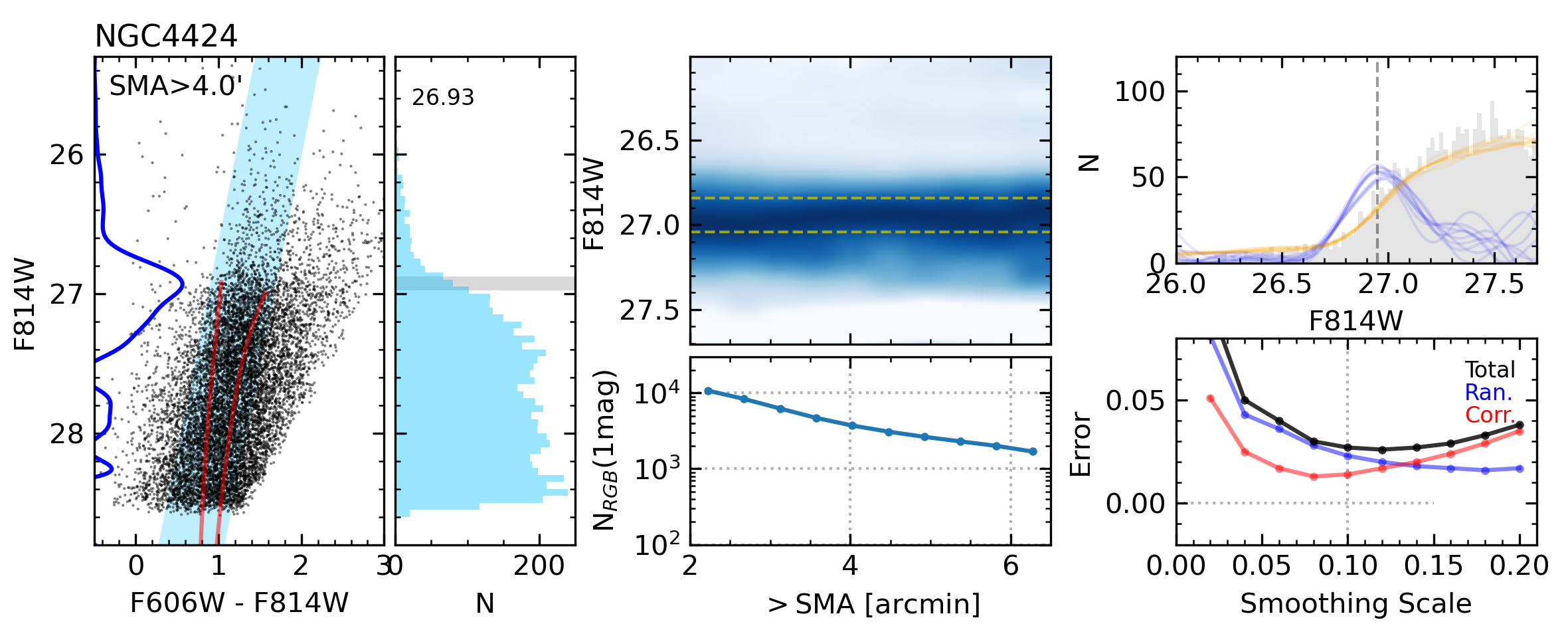}\\[3pt]
\includegraphics[scale=0.70]{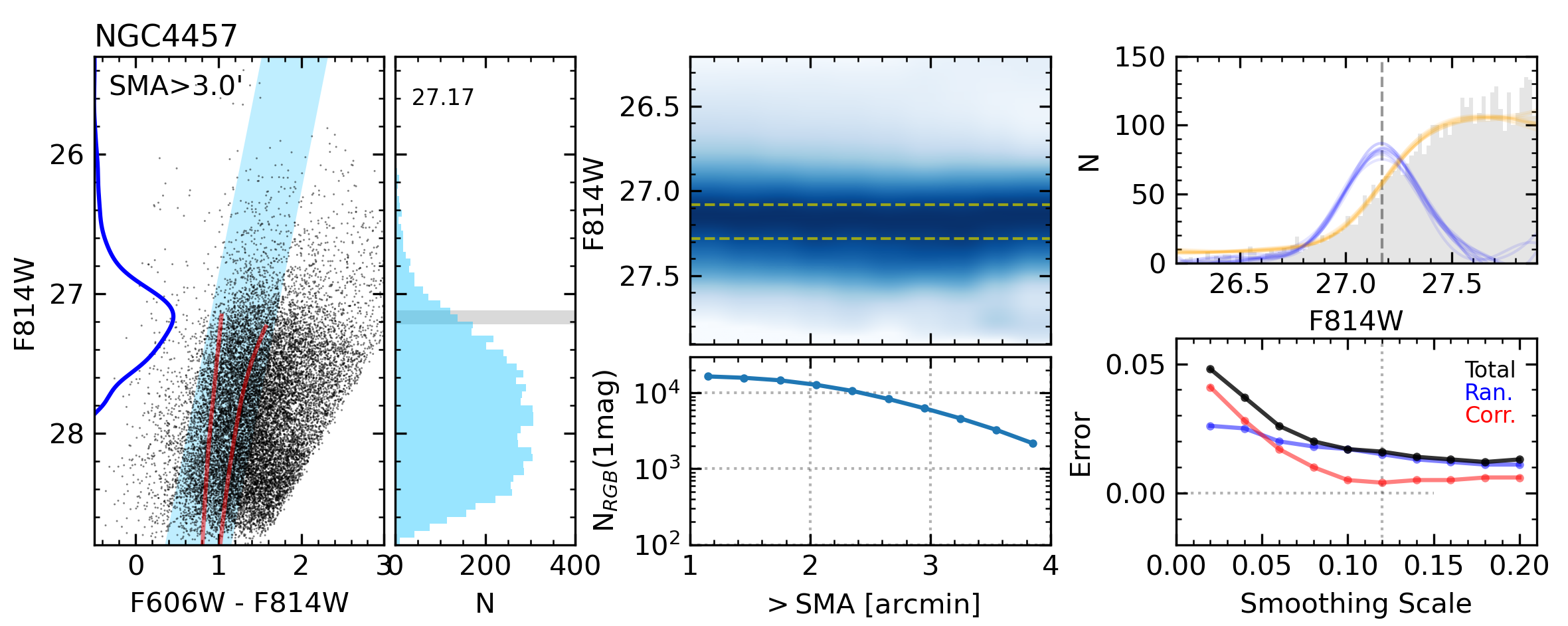}\\[3pt]
\caption{CMDs and TRGB diagnostics for NGC\,3982, NGC\,4038/39, NGC\,4424, and NGC\,4457 shown in the same format as Figure~\ref{fig_cmd}.}
\label{fig_cmd_appendix_4}
\end{figure*}

\begin{figure*}[ht]
\centering
\includegraphics[scale=0.70]{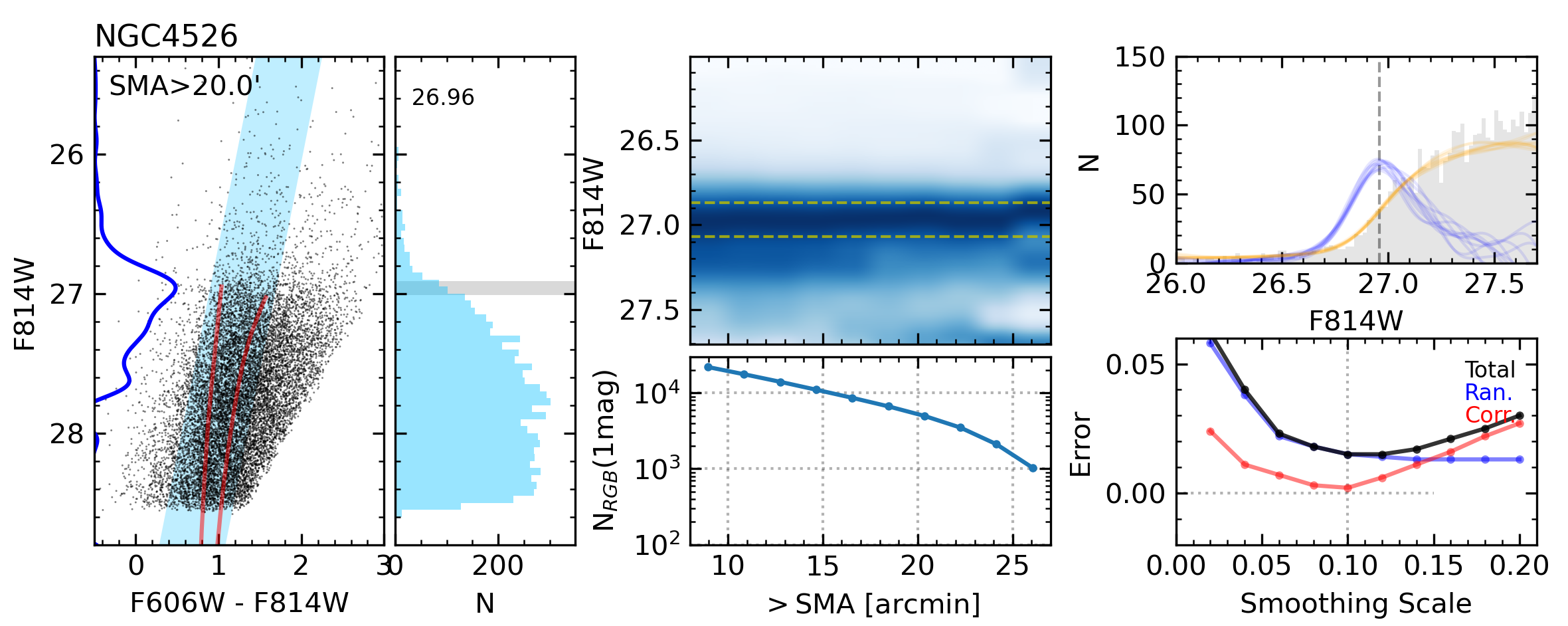}\\[3pt]
\includegraphics[scale=0.70]{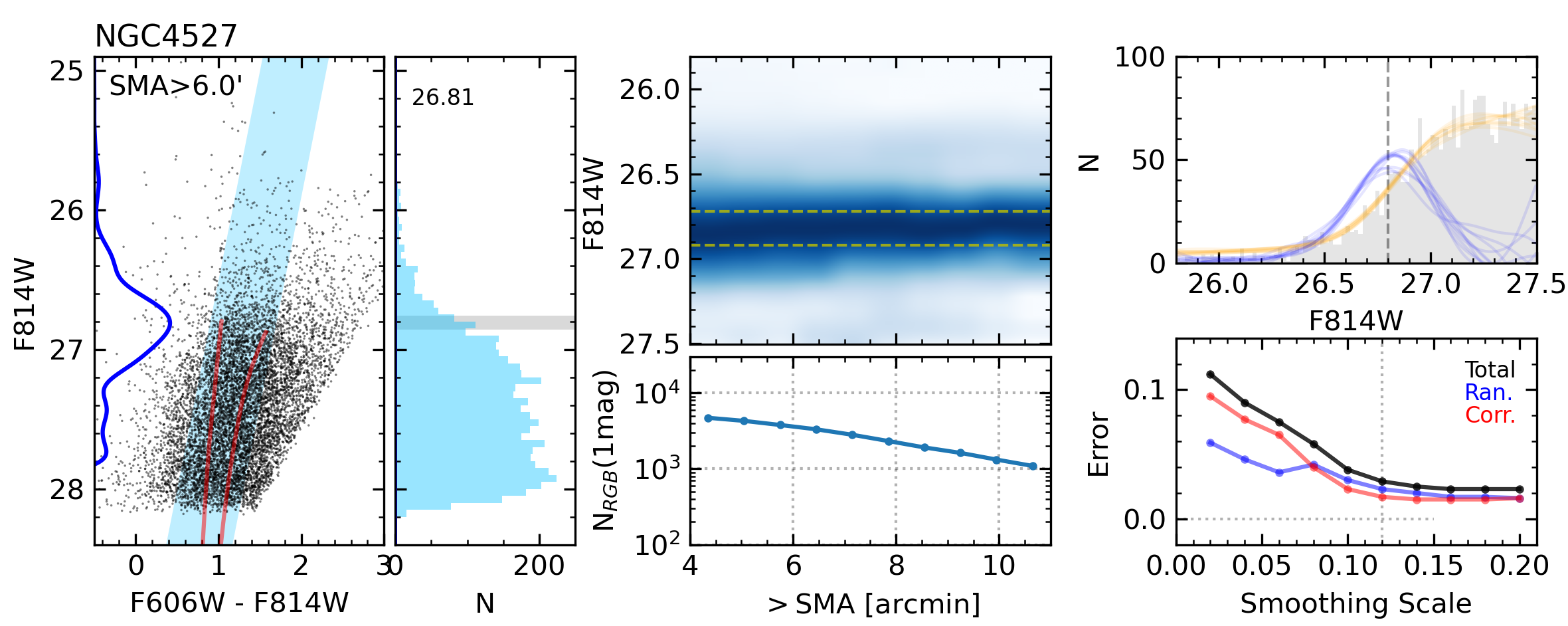}\\[3pt]
\includegraphics[scale=0.70]{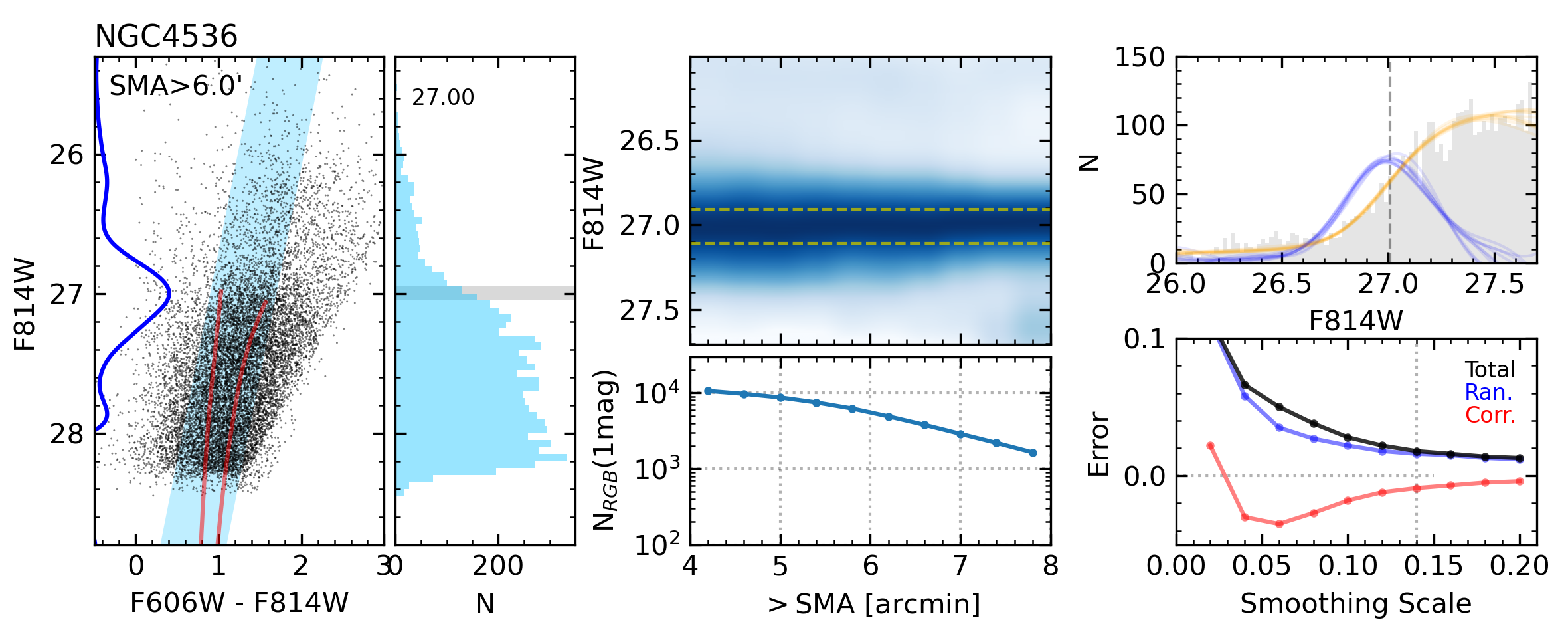}\\[3pt]
\includegraphics[scale=0.70]{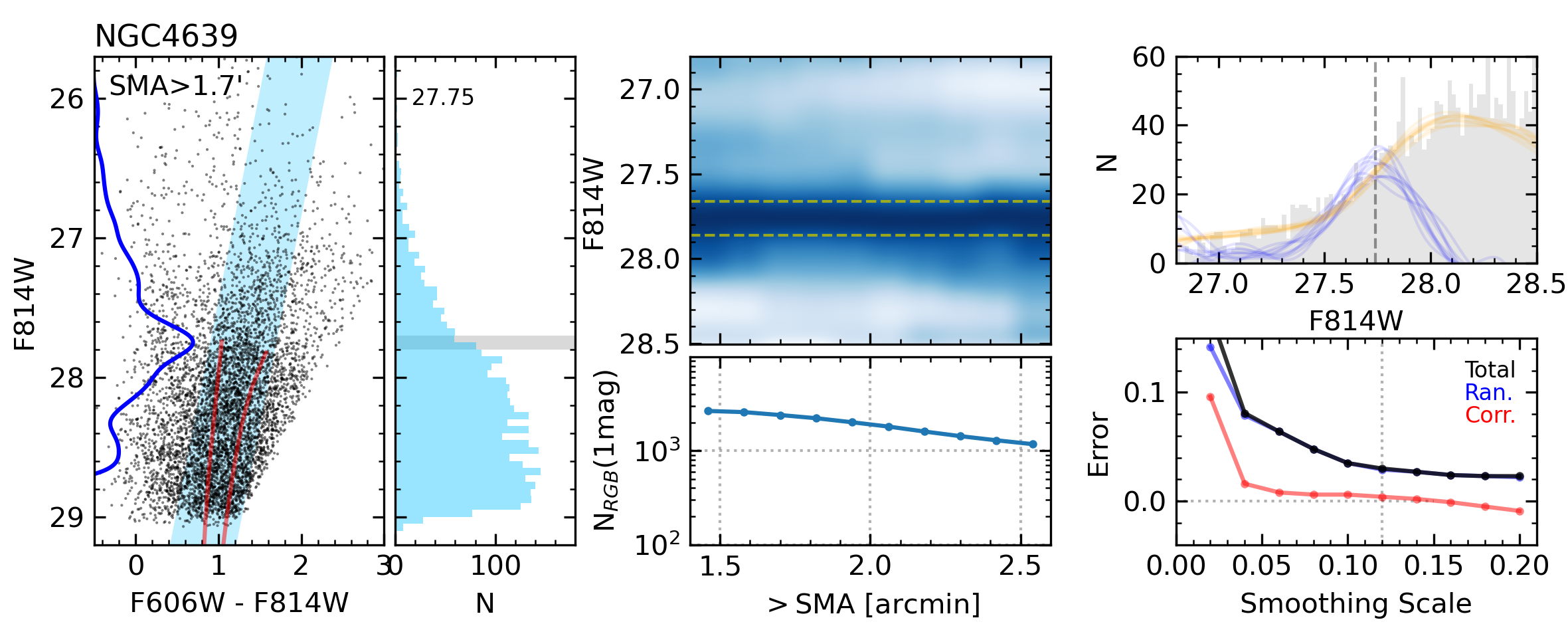}\\[3pt]
\caption{CMDs and TRGB diagnostics for NGC\,4526, NGC\,4527, NGC\,4536, and NGC\,4639 shown in the same format as Figure~\ref{fig_cmd}.}
\label{fig_cmd_appendix_5}
\end{figure*}

\begin{figure*}[ht]
\centering
\includegraphics[scale=0.70]{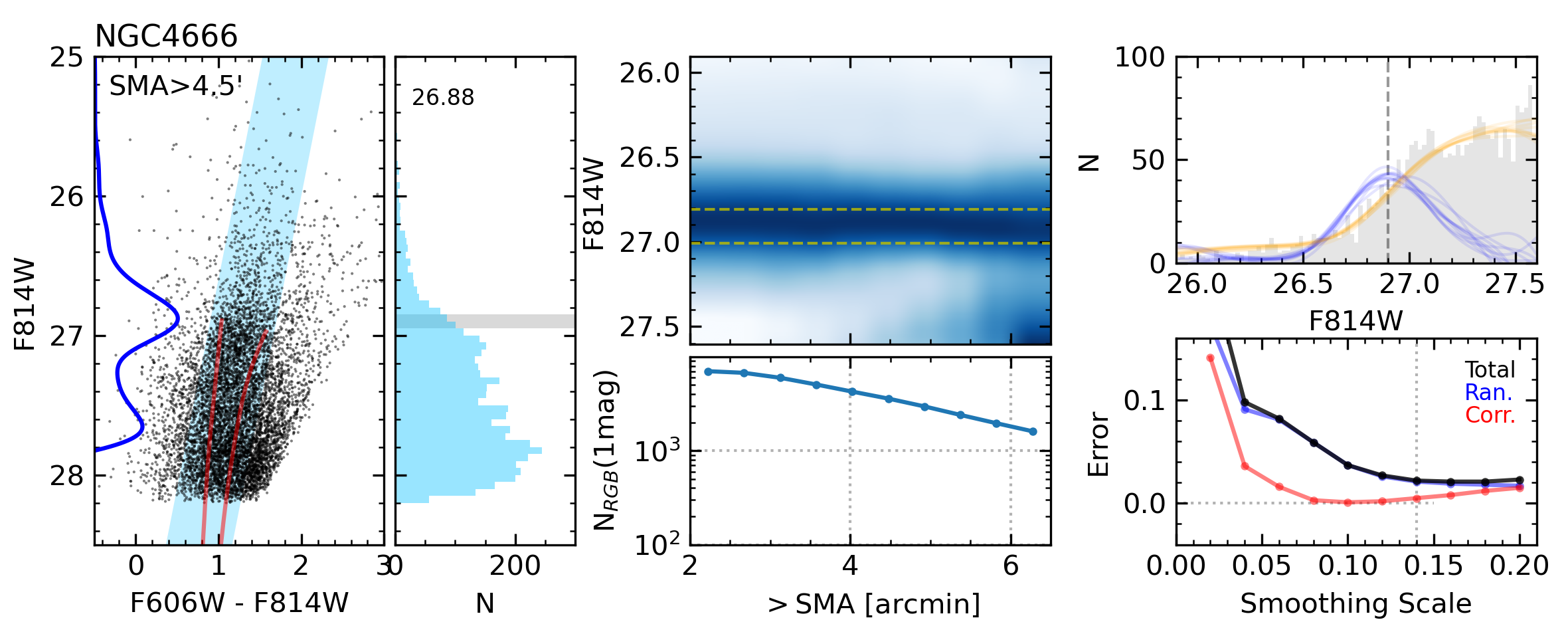}\\[3pt]
\includegraphics[scale=0.70]{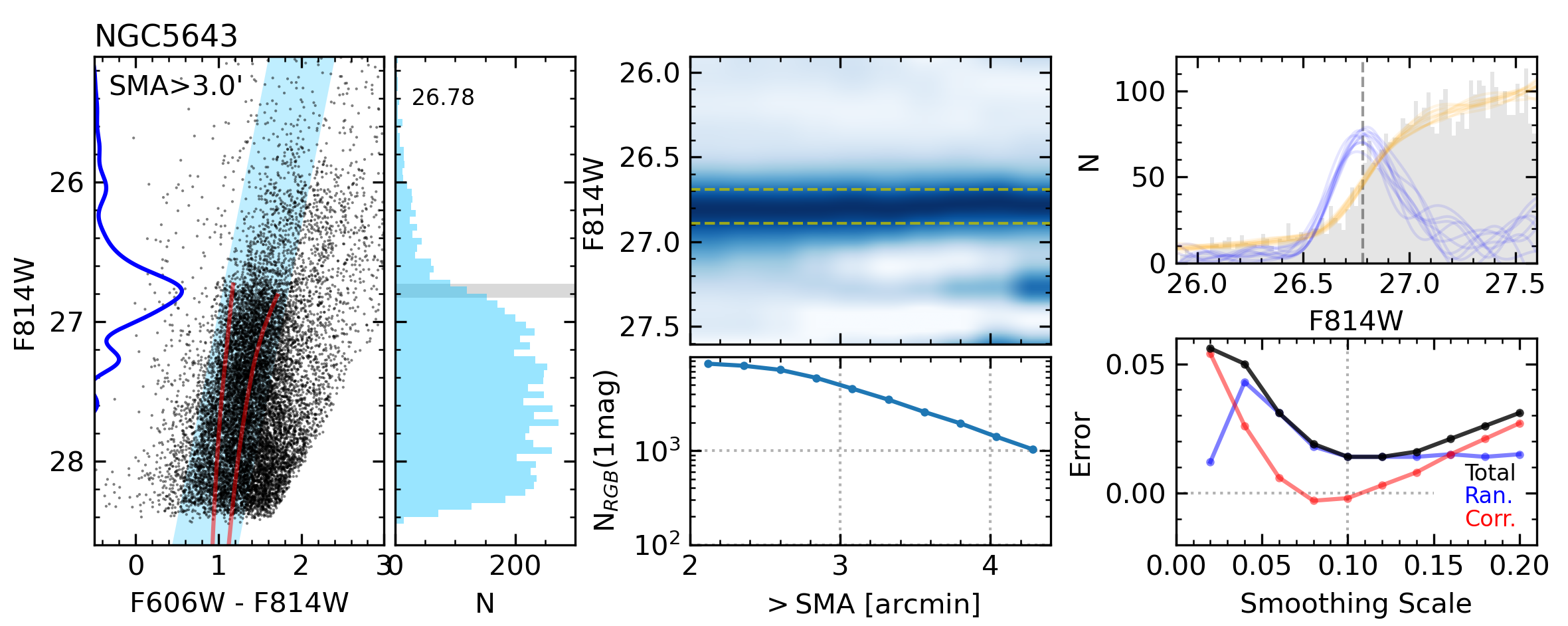}\\[3pt]
\includegraphics[scale=0.70]{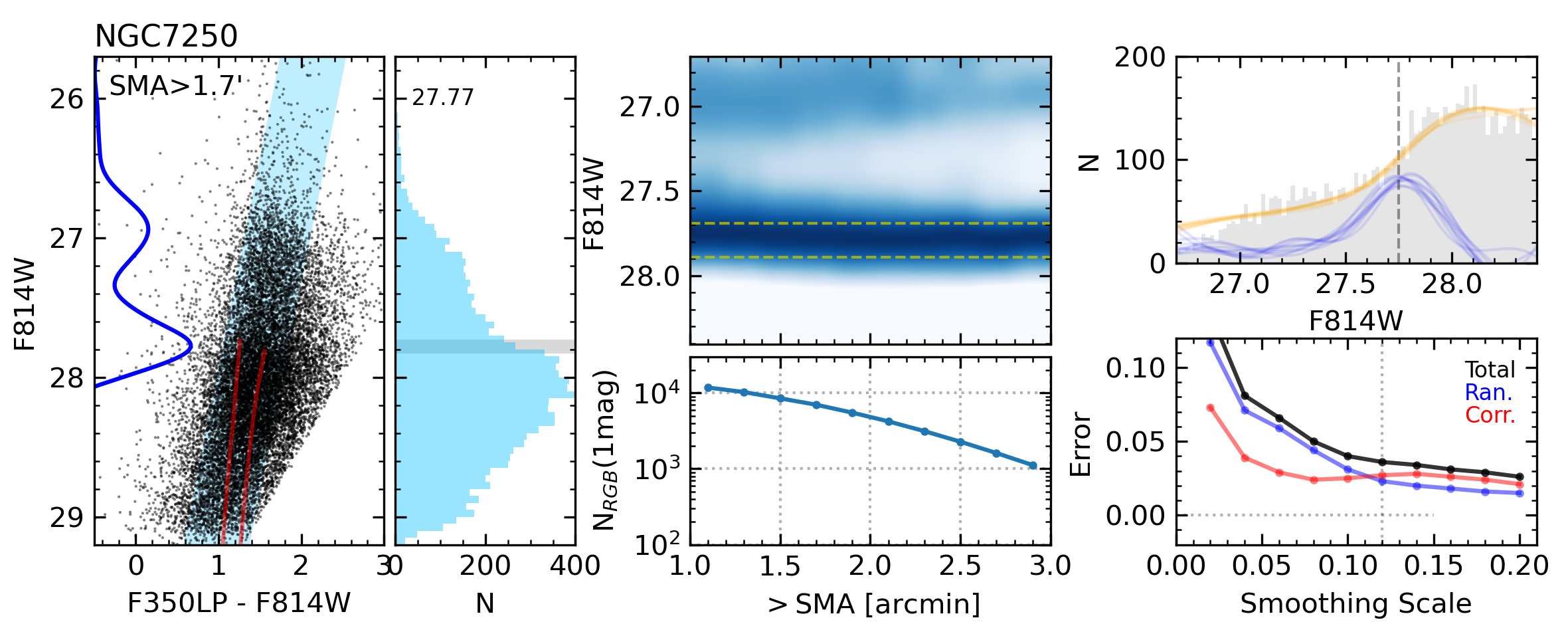}\\[3pt]
\includegraphics[scale=0.70]{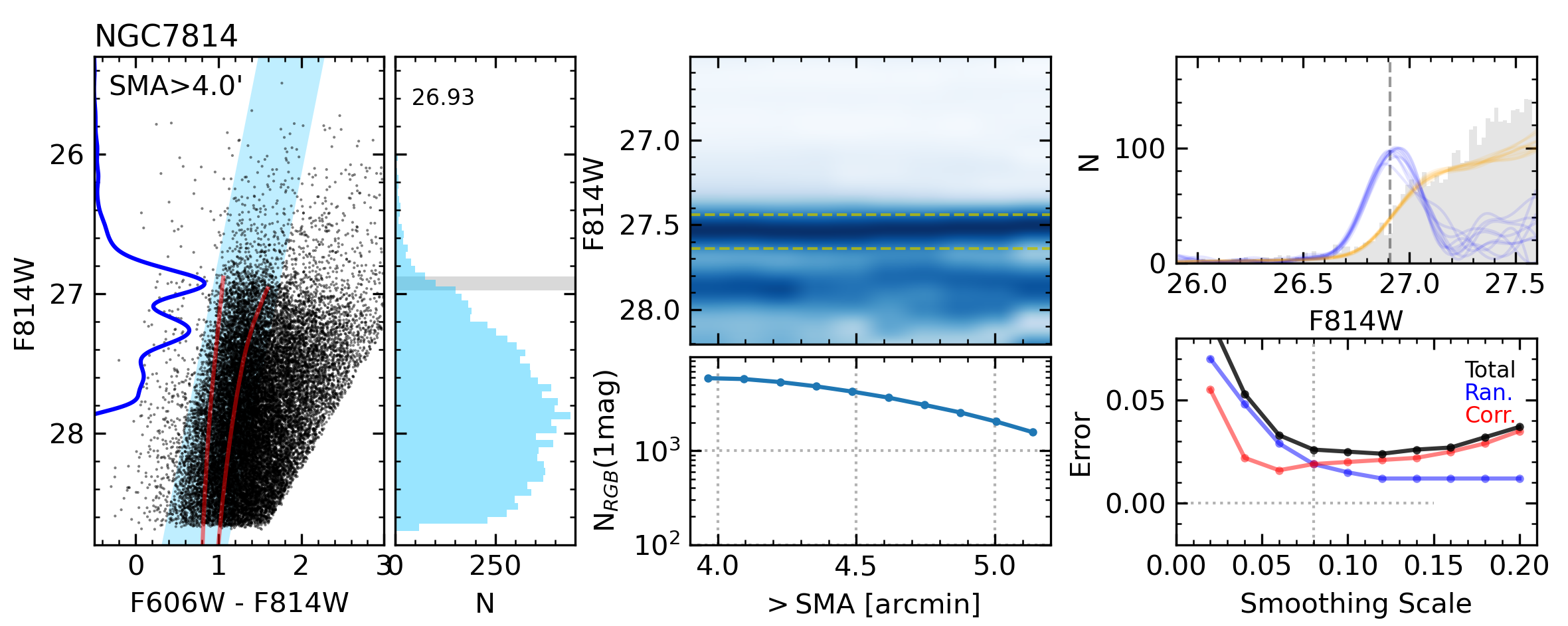}\\[3pt]
\caption{CMDs and TRGB diagnostics for NGC\,4666, NGC\,5643, NGC\,7250 and NGC\,7814 shown in the same format as Figure~\ref{fig_cmd}.}
\label{fig_cmd_appendix_6}
\end{figure*}

For completeness, we provide the CMDs and TRGB diagnostics for the remaining galaxies in Figures~\ref{fig_cmd_appendix_1}--\ref{fig_cmd_appendix_6}.
Each figure follows the same format as Figure~\ref{fig_cmd}, showing the CMD and adopted RGB color window, the radial TRGB behavior, and the artificial-star–based error analysis.

%%%%%%%%%%%%%%%%%%%%%%%
% Appendix Figure A1 (placeholder)
%%%%%%%%%%%%%%%%%%%%%%%

%%%%%%%%%%%%%%%%%%%%%%%
% Appendix Figure A2
%%%%%%%%%%%%%%%%%%%%%%%

%%%%%%%%%%%%%%%%%%%%%%%%
%% Appendix Figure A3
%%%%%%%%%%%%%%%%%%%%%%%%

%%%%%%%%%%%%%%%%%%%%%%%
% Appendix Figure A4
%%%%%%%%%%%%%%%%%%%%%%%

%%%%%%%%%%%%%%%%%%%%%%%
% Appendix Figure A5
%%%%%%%%%%%%%%%%%%%%%%%

%%%%%%%%%%%%%%%%%%%%%%%
% Appendix Figure A6
%%%%%%%%%%%%%%%%%%%%%%%

\clearpage

%%%%%%%%%%%%%%%%%%%%%%%
% Appendix Figure cmd
%%%%%%%%%%%%%%%%%%%%%%%
\begin{figure*}[ht]
\centering
%\fbox{\rule{0pt}{3in} \rule{6in}{0pt}} 
\includegraphics[scale=0.80]{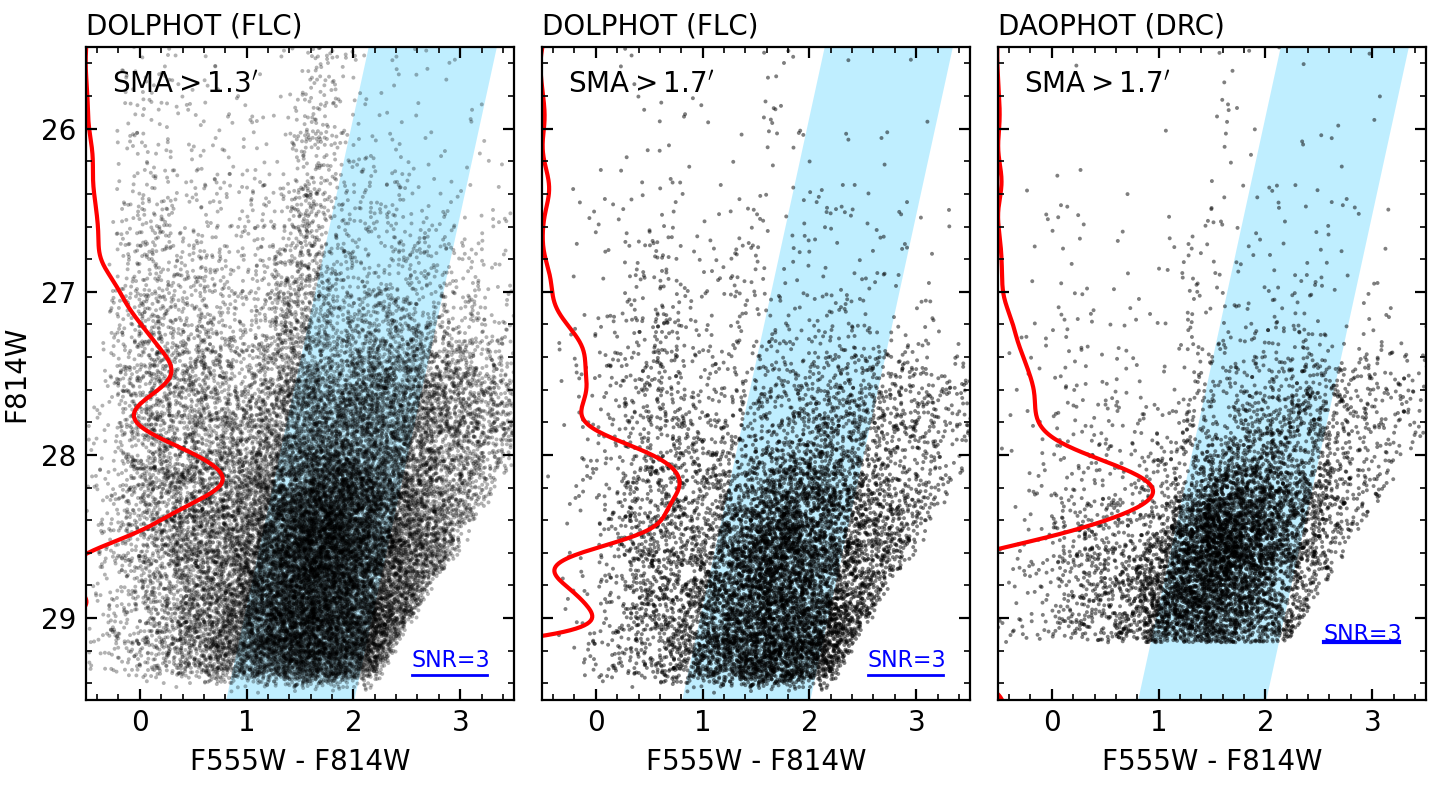}
\\[3pt]
\caption{Color–magnitude diagrams (CMDs) of the NGC 3370 based on HST/ACS photometry. 
The left and middle panels show DOLPHOT reductions from this study with different spatial selections (SMA $> 1\farcm3$ and $1\farcm7$, respectively), while the right panel shows the DAOPHOT reduction from \citet{jan23} for SMA $> 1\farcm7$. The shaded regions indicate the color–magnitude selection used to isolate the old red giant branch (RGB) population, and the red curves show the corresponding edge-detection responses. Signal-to-noise ratio (SNR) cuts of 3 and 1 are applied in F814W and F555W, respectively. The approximate SNR = 3 limits in F814W are marked in blue, reaching about one magnitude below the tip of the red giant branch (TRGB).}
\label{fig_N3370_App}
\end{figure*}

\section{Constraining the NGC\,3370 TRGB}\label{N3370_TRGB}

As described in Section~\ref{double_blind}, three researchers independently measured the TRGB magnitudes of 26 galaxies using blinded photometry. Although the measurements showed excellent overall agreement, NGC\,3370 was the only galaxy for which a substantial discrepancy was identified among the initial independent measurements. Here, we investigate the factors contributing to the ambiguity in the TRGB detection and present the analysis supporting our final TRGB measurement.

Figure~\ref{fig_N3370_App} compares three CMDs constructed from the same ACS observations. The middle panel shows our DOLPHOT photometry for an outer-halo selection of SMA $>1\farcm7$. The corresponding edge-detection response exhibits a peak near F814W $\simeq 28.2$~mag, but the response is relatively broad and asymmetric, making the TRGB identification less secure. Two factors likely contribute to this ambiguity: the limited number of RGB stars within the outer-halo region covered by the ACS field and the relatively large photometric uncertainties ($\sim$0.2~mag) near the expected TRGB. We further examined this candidate TRGB in two ways. First, we relaxed the outer-halo cut to examine the edge response in a larger DOLPHOT sample. Second, we checked whether the same peak was recovered in an independent DAOPHOT reduction.

First, we relaxed the spatial cut from SMA $>1\farcm7$ to SMA $>1\farcm3$ (left panel of Figure~\ref{fig_N3370_App}), approximately tripling the number of selected stars. The strongest edge-detection peak remains at F814W $\simeq 28.2$~mag and becomes more prominent and nearly symmetric. The expanded selection also includes outer-disk populations such as blue main-sequence stars, red helium-burning stars, and AGB stars. The edge-detection response exhibits a secondary peak near F814W $\simeq 27.5$~mag, approximately 0.7~mag brighter than the candidate TRGB. 
This brighter peak likely arises from the bright end of the AGB population, which can produce a discontinuity in the luminosity function resembling that of the TRGB.

Second, we tested whether the peak was recovered in an independent DAOPHOT reduction of the same ACS observations. For the NGC\,3370 ACS field, \citet{jan23} found that DAOPHOT photometry of drizzled images yielded smaller photometric uncertainties and higher stellar recovery rates in low-density halo regions than DOLPHOT photometry of individual exposures. The right panel of Figure~\ref{fig_N3370_App} shows their DAOPHOT photometry\footnote{\url{https://github.com/hanlbomi/NGC3370_Photometry}, Phot C.} for the same outer-halo selection (SMA $>1\farcm7$) used in the middle panel. The RGB is more clearly defined in the DAOPHOT CMD, and the corresponding edge-detection response shows a narrower, more prominent peak near F814W $\simeq 28.2$~mag. The recovery of this peak in an independent reduction with the same outer-halo cut further supports its identification as the TRGB.

In summary, all three CMDs exhibit their strongest edge-detection peaks near F814W $\simeq 28.2$~mag, supporting the identification of this feature as the TRGB of NGC\,3370.

%%%%%%%%%%%%%%%%%%%%%%%
% Appendix Figure cmd
%%%%%%%%%%%%%%%%%%%%%%%
\begin{figure*}[ht]
\centering
\includegraphics[scale=0.70]{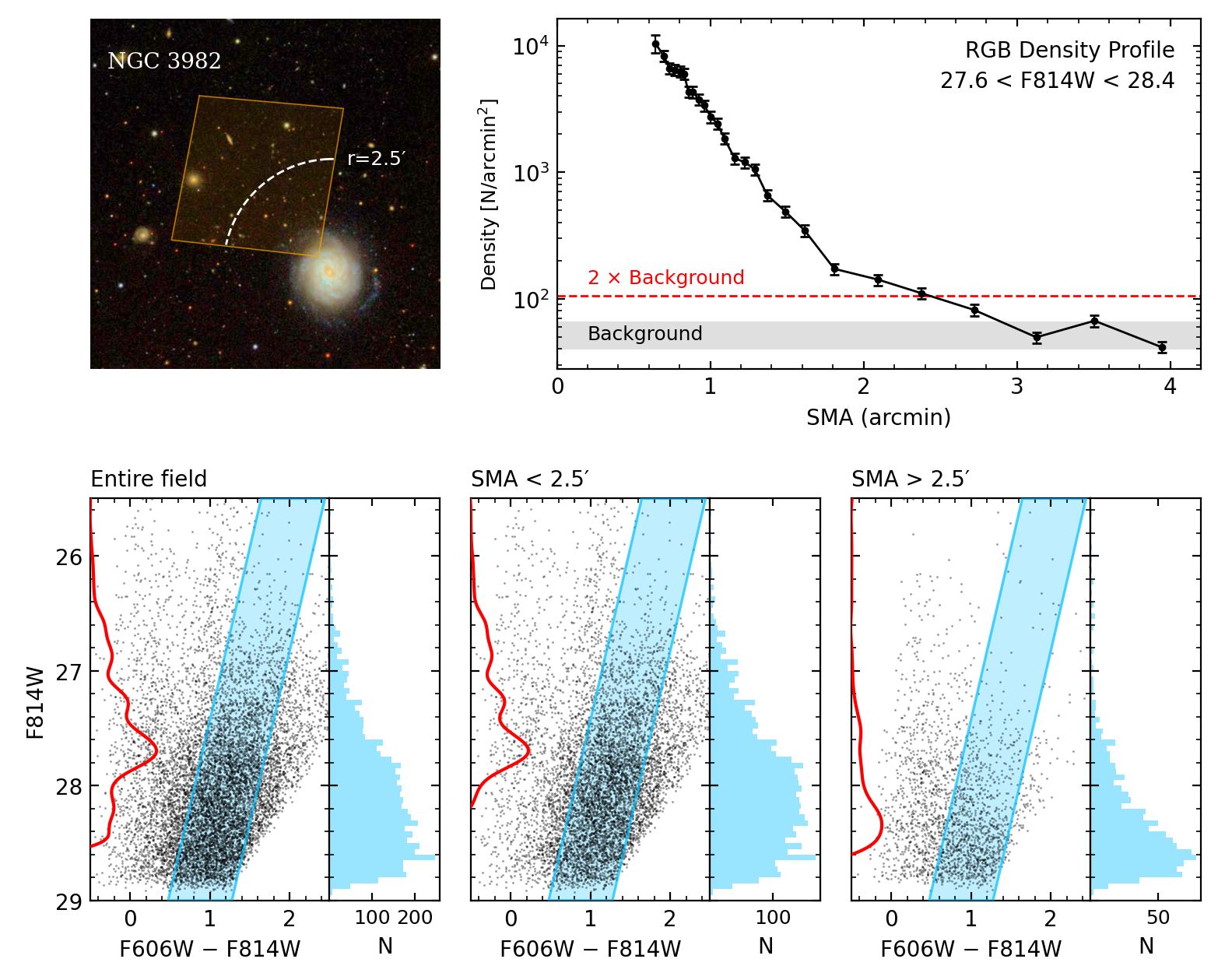}
\\[3pt]
\caption{Selection of the outer boundary for the NGC\,3982 TRGB analysis.
Upper left: Finder image showing the ACS footprint and the adopted
boundary at $r=2\farcm5$ (white dashed arc).
Upper right: Surface number density of RGB candidates within the
blue CMD selection region and $27.6<F814W<28.4$, with Poisson
error bars. The gray band indicates the mean density plus or minus
the standard deviation of the three outermost bins, adopted as the
background; the red dashed line marks twice this level.
Bottom: CMDs for the entire field, $\mathrm{SMA}<2\farcm5$, and
$\mathrm{SMA}>2\farcm5$, with corresponding luminosity functions
and edge-detection responses overlaid in red. The outer sample
shows a sparse RGB without a clearly identifiable tip.}
\label{fig_N3982_App}
\end{figure*}

\section{Selection of the Outer Boundary for NGC 3982}\label{N3982_TRGB}

Reliable TRGB measurements are favored by fields dominated by old,
relatively metal-poor RGB stars, with minimal crowding, internal
extinction, and contamination from younger populations. These
conditions are often best satisfied in stellar halos, where spatial
and color selections can help isolate suitable RGB populations
\citep[e.g.,][]{jan21}. Selecting progressively larger galactocentric
radii, however, does not always improve the measurement. Although
crowding and disk contamination generally decrease outward, so does
the surface density of galaxy RGB stars. At sufficiently large
radii, contaminants can dominate the selected sample and obscure
the TRGB discontinuity. 
Given the diversity of stellar halos \citep[e.g.,][]{mon16,har17,jan20},
an outer spatial boundary may be warranted when galaxy RGB stars
become sparse relative to contaminants.

NGC\,3982 illustrates this trade-off. Its nearly face-on orientation
complicates the separation of halo stars from projected disk
populations. Although our ACS pointing was placed to sample the
galaxy outskirts, the outer portion of the field contains few
stars tracing a well-defined RGB. We therefore examined the
radial distribution of RGB candidates to establish an outer
boundary for the TRGB analysis. Figure~\ref{fig_N3982_App} shows
the finder image, the RGB candidate surface-density profile,
and CMDs for the entire field and the regions inside and outside
$\mathrm{SMA}=2\farcm5$. We assume an inclination
of $0^\circ$, so that $\mathrm{SMA}=r$, the projected galactocentric
radius.

For the density profile, we selected sources within the blue
color--magnitude region shown in Figure~\ref{fig_N3982_App} and
restricted their magnitudes to $27.6<F814W<28.4$. We constructed
radial bins containing 100 sources each and calculated their
surface densities by dividing the source counts by the effective
area of each bin. The error bars indicate Poisson counting
uncertainties. The profile declines steeply before flattening
in the outer field. We adopted the mean surface density of the
three outermost bins as the empirical background level,
$\Sigma_{\mathrm{bg}}$. The gray band spans this mean plus or
minus their standard deviation.

The observed density approaches $2\Sigma_{\mathrm{bg}}$ near
$\mathrm{SMA}=2\farcm5$ (approximately $16.4$~kpc at the
distance of $22.5$~Mpc), as indicated by the red dashed line.
Assuming an approximately uniform background,
$\Sigma_{\mathrm{obs}}=\Sigma_{\mathrm{gal}}+\Sigma_{\mathrm{bg}}$,
this level corresponds to comparable contributions from
galaxy-associated RGB candidates and contaminants. Beyond this
radius, the inferred galaxy contribution falls below the
background level. The CMDs provide supporting evidence: the
outer sample is sparse, its RGB is poorly defined, and neither
the luminosity function nor the edge-detection response yields
a convincing TRGB identification.

We therefore adopted $\mathrm{SMA}<2\farcm5$ as the outer spatial
selection for the NGC\,3982 TRGB measurement. 
This empirical boundary limits the contribution from the
background-dominated outer field and does not imply a physical
truncation of the stellar halo.
The dependence of the TRGB measurement on the inner boundary
is examined separately in the main text.


\begin{thebibliography}


\bibitem[Abraham \& van Dokkum(2014)]{abr14} Abraham, R.~G. \& van Dokkum, P.~G.\ 2014, \pasp, 126, 55. doi:10.1086/674875





\bibitem[Anand et al.(2022)]{ana22} Anand, G.~S., Tully, R.~B., Rizzi, L., et al.\ 2022, \apj, 932, 15. doi:10.3847/1538-4357/ac68df % CCHP comparison

\bibitem[Anand et al.(2024)]{ana24} Anand, G.~S., Riess, A.~G., Yuan, W., et al.\ 2024, \apj, 966, 1, 89. doi:10.3847/1538-4357/ad2e0a

\bibitem[Annibali et al.(2008)]{ann08} Annibali, F., Aloisi, A., Mack, J., et al.\ 2008, \aj, 135, 5, 1900. doi:10.1088/0004-6256/135/5/1900


\bibitem[Baade(1944)]{baa44} Baade, W.\ 1944, \apj, 100, 137. doi:10.1086/144650



\bibitem[Beaton et al.(2016)]{bea16} Beaton, R.~L., Freedman, W.~L., Madore, B.~F., et al.\ 2016, \apj, 832, 210. doi:10.3847/0004-637X/832/2/210


\bibitem[Bellazzini(2008)]{bel08} Bellazzini, M.\ 2008, \memsai, 79, 440. doi:10.48550/arXiv.0711.2016



\bibitem[Bellazzini et al.(2004)]{bel04} Bellazzini, M., Ferraro, F.~R., Sollima, A., et al.\ 2004, \aap, 424, 199. doi:10.1051/0004-6361:20035910

\bibitem[Bellazzini \& Pascale(2024)]{bel24} Bellazzini, M. \& Pascale, R.\ 2024, \aap, 691, A42. doi:10.1051/0004-6361/202449575



\bibitem[Bennett et al.(2013)]{ben13} Bennett, C.~L., Larson, D., Weiland, J.~L., et al.\ 2013, \apjs, 208, 2, 20. doi:10.1088/0067-0049/208/2/20 % WMAP9

\bibitem[Bressan et al.(2012)]{bre12} Bressan, A., Marigo, P., Girardi, L., et al.\ 2012, \mnras, 427, 1, 127. doi:10.1111/j.1365-2966.2012.21948.x


\bibitem[Cerny et al.(2020)]{cer20} Cerny, W., Freedman, W.~L., Madore, B.~F., et al.\ 2020, arXiv:2012.09701. doi:10.48550/arXiv.2012.09701


\bibitem[Cioni et al.(2000)]{cio00} Cioni, M.-R.~L., van der Marel, R.~P., Loup, C., et al.\ 2000, \aap, 359, 601. doi:10.48550/arXiv.astro-ph/0003223

\bibitem[Chung et al.(2026)]{chu26} Chung, C., Lee, Y.-W., Yoon, S.-J., et al.\ 2026, \apj, 1002, 2, 189. doi:10.3847/1538-4357/ae5d3e


\bibitem[Da Costa \& Armandroff(1990)]{dac90} Da Costa, G.~S. \& Armandroff, T.~E.\ 1990, \aj, 100, 162. doi:10.1086/115500


\bibitem[Dalcanton et al.(2009)]{dal09} Dalcanton, J.~J., Williams, B.~F., Seth, A.~C., et al.\ 2009, \apjs, 183, 67. doi:10.1088/0067-0049/183/1/67



\bibitem[de Blok et al.(2014)]{deb14} de Blok, W.~J.~G., J{\'o}zsa, G.~I.~G., Patterson, M., et al.\ 2014, \aap, 566, A80. doi:10.1051/0004-6361/201322517

\bibitem[Dey et al.(2019)]{dey19} Dey, A., Schlegel, D.~J., Lang, D., et al.\ 2019, \aj, 157, 168. doi:10.3847/1538-3881/ab089d

\bibitem[Dhawan et al.(2022)]{dha22} Dhawan, S., Goobar, A., Johansson, J., et al.\ 2022, \apj, 934, 2, 185. doi:10.3847/1538-4357/ac7ceb

\bibitem[Dhawan et al.(2026)]{dha26} Dhawan, S., et al.\ 2026, submitted

\bibitem[Dixon et al.(2023)]{dix23} Dixon, M., Mould, J., Flynn, C., et al.\ 2023, \mnras, 523, 2, 2283. doi:10.1093/mnras/stad1500


\bibitem[Dolphin(2000)]{dol00} Dolphin, A.~E.\ 2000, \pasp, 112, 1383. doi:10.1086/316630


\bibitem[Dolphin(2016)]{dol16} Dolphin, A.\ 2016, Astrophysics Source Code Library. ascl:1608.013

\bibitem[Durbin et al.(2020)]{dur20} Durbin, M.~J., Beaton, R.~L., Dalcanton, J.~J., et al.\ 2020, \apj, 898, 57. doi:10.3847/1538-4357/ab9cbb

\bibitem[Durrell et al.(2002)]{dur02} Durrell, P.~R., Ciardullo, R., Feldmeier, J.~J., et al.\ 2002, \apj, 570, 119. doi:10.1086/339735



\bibitem[Fitzpatrick(1999)]{fit99} Fitzpatrick, E.~L.\ 1999, \pasp, 111, 755, 63. doi:10.1086/316293



\bibitem[Freedman(1988a)]{fre88a} Freedman, W.~L.\ 1988, \apj, 326, 691. doi:10.1086/166128
\bibitem[Freedman(1988b)]{fre88b} Freedman, W.~L.\ 1988, \aj, 96, 1248. doi:10.1086/114878

\bibitem[Freedman et al.(1991)]{fre91} Freedman, W.~L., Wilson, C.~D., \& Madore, B.~F.\ 1991, \apj, 372, 455. doi:10.1086/169991



\bibitem[Freedman et al.(2001)]{fre01} Freedman, W.~L., Madore, B.~F., Gibson, B.~K., et al.\ 2001, \apj, 553, 47. doi:10.1086/320638

\bibitem[Freedman et al.(2012)]{fre12} Freedman, W.~L., Madore, B.~F., Scowcroft, V., et al.\ 2012, \apj, 758, 1, 24. doi:10.1088/0004-637X/758/1/24

\bibitem[Freedman(2014)]{fre14} Freedman, W.\ 2014, HST Proposal, 13691.  % HST program



\bibitem[Freedman et al.(2019)]{fre19} Freedman, W.~L., Madore, B.~F., Hatt, D., et al.\ 2019, \apj, 882, 34. doi:10.3847/1538-4357/ab2f73

\bibitem[Freedman et al.(2020)]{fre20a} Freedman, W.~L., Madore, B.~F., Hoyt, T., et al.\ 2020, \apj, 891, 57. doi:10.3847/1538-4357/ab7339 % TRGB calibration

\bibitem[Freedman \& Madore(2020)]{fre20b} Freedman, W.~L. \& Madore, B.~F.\ 2020, \apj, 899, 1, 67. doi:10.3847/1538-4357/aba9d8 % JAGB


\bibitem[Freedman(2021)]{fre21} Freedman, W.~L.\ 2021, \apj, 919, 16. doi:10.3847/1538-4357/ac0e95 



\bibitem[Freedman \& Madore(2023)]{fre23} Freedman, W.~L. \& Madore, B.~F.\ 2023, \jcap, 2023, 11, 050. doi:10.1088/1475-7516/2023/11/050 % Progress in direct measurements of the Hubble constant



\bibitem[Freedman et al.(2025)]{fre25} Freedman, W.~L., Madore, B.~F., Hoyt, T.~J., et al.\ 2025, \apj, 985, 2, 203. doi:10.3847/1538-4357/adce78






\bibitem[G{\'o}rski et al.(2016)]{gor16} G{\'o}rski, M., Pietrzy{\'n}ski, G., Gieren, W., et al.\ 2016, \aj, 151, 6, 167. doi:10.3847/0004-6256/151/6/167

\bibitem[G{\'o}rski et al.(2018)]{gor18} G{\'o}rski, M., Pietrzy{\'n}ski, G., Gieren, W., et al.\ 2018, \aj, 156, 6, 278. doi:10.3847/1538-3881/aaeacb



\bibitem[Green et al.(1987)]{gre87} Green, E.~M., Demarque, P., \& King, C.~R.\ 1987, The revised Yale isochrones and luminosity functions, New Haven: Yale Observatory, 1987



\bibitem[Groenewegen et al.(2019)]{gro19} Groenewegen, M.~A.~T., Cioni, M.-R.~L., Girardi, L., et al.\ 2019, \aap, 622, A63. doi:10.1051/0004-6361/201833904 % VMC survey


\bibitem[Gonzaga et al.(2012)]{gon12} Gonzaga, S., Hack, W., Fruchter, A., et al.\ 2012, The DrizzlePac Handbook, HST Data Handbook



\bibitem[Harmsen et al.(2017)]{har17} Harmsen, B., Monachesi, A., Bell, E.~F., et al.\ 2017, \mnras, 466, 1491. doi:10.1093/mnras/stw2992



\bibitem[Hatt et al.(2018)]{hat18} Hatt, D., Freedman, W.~L., Madore, B.~F., et al.\ 2018, \apj, 866, 145. doi:10.3847/1538-4357/aadfe8


\bibitem[Hoyt et al.(2018)]{hoy18} Hoyt, T.~J., Freedman, W.~L., Madore, B.~F., et al.\ 2018, \apj, 858, 12. doi:10.3847/1538-4357/aab7ed


\bibitem[Hatt et al.(2017)]{hat17} Hatt, D., Beaton, R.~L., Freedman, W.~L., et al.\ 2017, \apj, 845, 146. doi:10.3847/1538-4357/aa7f73

\bibitem[Hoyt et al.(2021)]{hoy21} Hoyt, T.~J., Beaton, R.~L., Freedman, W.~L., et al.\ 2021, \apj, 915, 34. doi:10.3847/1538-4357/abfe5a % N1404, 5643

\bibitem[Hoyt(2023)]{hoy23} Hoyt, T.~J.\ 2023, Nature Astronomy, 7, 590. doi:10.1038/s41550-023-01913-1

\bibitem[Hoyt et al.(2024)]{hoy24} Hoyt, T.~J., Jang, I.~S., Freedman, W.~L., et al.\ 2024, \apj, 975, 1, 111. doi:10.3847/1538-4357/ad7952


\bibitem[Hoyt et al.(2026)]{hoy26} Hoyt, T.~J., Jang, I.~S., Freedman, W.~L., et al.\ 2026, \apj, 1002, 1, 11. doi:10.3847/1538-4357/ae29eb


\bibitem[Jacobs et al.(2009)]{jac09} Jacobs, B.~A., Rizzi, L., Tully, R.~B., et al.\ 2009, \aj, 138, 332. doi:10.1088/0004-6256/138/2/332


\bibitem[Jang \& Lee(2015)]{jan15} Jang, I.~S. \& Lee, M.~G.\ 2015, \apj, 807, 133. doi:10.1088/0004-637X/807/2/133

\bibitem[Jang \& Lee(2017a)]{jan17a} Jang, I.~S. \& Lee, M.~G.\ 2017a, \apj, 835, 28. doi:10.3847/1538-4357/835/1/28 % calibration


\bibitem[Jang \& Lee(2017b)]{jan17b} Jang, I.~S. \& Lee, M.~G.\ 2017b, \apj, 836, 74. doi:10.3847/1538-4357/836/1/74 % distance



\bibitem[Jang et al.(2018)]{jan18} Jang, I.~S., Hatt, D., Beaton, R.~L., et al.\ 2018, \apj, 852, 60. doi:10.3847/1538-4357/aa9d92

\bibitem[Jang et al.(2020)]{jan20} Jang, I.~S., de Jong, R.~S., Holwerda, B.~W., et al.\ 2020, \aap, 637, A8. doi:10.1051/0004-6361/201936994


\bibitem[Jang et al.(2021)]{jan21} Jang, I.~S., Hoyt, T.~J., Beaton, R.~L., et al.\ 2021, \apj, 906, 125. doi:10.3847/1538-4357/abc8e9

\bibitem[Jang et al.(2022)]{jan22} Jang, I.~S., Dhawan, S., Freedman, W.~L., et al.\ 2022, HST Proposal, 17079. 

\bibitem[Jang(2023)]{jan23} Jang, I.~S.\ 2023, \mnras, 521, 1532. doi:10.1093/mnras/stad619




\bibitem[Lang et al.(2016)]{lan16} Lang, D., Hogg, D.~W., \& Schlegel, D.~J.\ 2016, \aj, 151, 36. doi:10.3847/0004-6256/151/2/36


\bibitem[Leavitt(1907)]{lea07} Leavitt, H.~S.\ 1907, Annals of Harvard College Observatory, 60, 87

\bibitem[Leavitt \& Pickering(1912)]{lea12} Leavitt, H.~S. \& Pickering, E.~C.\ 1912, Harvard College Observatory Circular, 173

\bibitem[Lee et al.(1993)]{lee93} Lee, M.~G., Freedman, W.~L., \& Madore, B.~F.\ 1993, \apj, 417, 553. doi:10.1086/173334




\bibitem[Lee et al.(2025)]{lee25} Lee, A.~J., Freedman, W.~L., Madore, B.~F., et al.\ 2025, \apj, 985, 2, 182. doi:10.3847/1538-4357/adc8a1




\bibitem[Li et al.(2023)]{li23} Li, S., Riess, A.~G., Scolnic, D., et al.\ 2023, \apj, 956, 1, 32. doi:10.3847/1538-4357/acf4fb % N4258 TRGB



\bibitem[Li et al.(2024)]{li24} Li, S., Anand, G.~S., Riess, A.~G., et al.\ 2024, \apj, 976, 2, 177. doi:10.3847/1538-4357/ad84f3 % JWST TRGBs


\bibitem[Li et al.(2025)]{li25} Li, S., Riess, A.~G., Scolnic, D., et al.\ 2025, \apj, 988, 1, 97. doi:10.3847/1538-4357/addd0c % JWST JAGBs

\bibitem[Li et al.(2026)]{li26} Li, S., Riess, A.~G., Anand, G.~S., et al.\ 2026, \apj, 997, 1, 115. doi:10.3847/1538-4357/ae1f17 % HST TRGBs




\bibitem[Madore \& Freedman(1995)]{mad95} Madore, B.~F. \& Freedman, W.~L.\ 1995, \aj, 109, 1645. doi:10.1086/117391

\bibitem[Madore et al.(2009)]{mad09} Madore, B.~F., Mager, V., \& Freedman, W.~L.\ 2009, \apj, 690, 389. doi:10.1088/0004-637X/690/1/389

\bibitem[Madore et al.(2023)]{mad23} Madore, B.~F., Freedman, W.~L., Owens, K.~A., et al.\ 2023, \aj, 166, 1, 2. doi:10.3847/1538-3881/acd3f3




\bibitem[Mager et al.(2008)]{mag08} Mager, V.~A., Madore, B.~F., \& Freedman, W.~L.\ 2008, \apj, 689, 721. doi:10.1086/592563


\bibitem[Makarov et al.(2006)]{mak06} Makarov, D., Makarova, L., Rizzi, L., et al.\ 2006, \aj, 132, 2729. doi:10.1086/508925



\bibitem[McQuinn et al.(2017)]{mac17} McQuinn, K.~B.~W., Skillman, E.~D., Dolphin, A.~E., et al.\ 2017, \aj, 154, 2, 51. doi:10.3847/1538-3881/aa7aad


\bibitem[McQuinn et al.(2019)]{mcq19} McQuinn, K.~B.~W., Boyer, M., Skillman, E.~D., et al.\ 2019, \apj, 880, 63. doi:10.3847/1538-4357/ab2627

\bibitem[McQuinn et al.(2024)]{mcq24} McQuinn, K.~B.~W., Newman, M.~J.~B., Skillman, E.~D., et al.\ 2024, \apj, 976, 60. doi:10.3847/1538-4357/ad8158 % 


\bibitem[M{\'e}ndez et al.(2002)]{men02} M{\'e}ndez, B., Davis, M., Moustakas, J., et al.\ 2002, \aj, 124, 213. doi:10.1086/341168

\bibitem[Mihos et al.(2013)]{mih13} Mihos, J.~C., Harding, P., Spengler, C.~E., et al.\ 2013, \apj, 762, 82. doi:10.1088/0004-637X/762/2/82


\bibitem[Mihos et al.(2022)]{mih22} Mihos, J.~C., Durrell, P.~R., Toloba, E., et al.\ 2022, \apj, 924, 87. doi:10.3847/1538-4357/ac35d9 % VCC615


\bibitem[Monachesi et al.(2016)]{mon16} Monachesi, A., Bell, E.~F., Radburn-Smith, D.~J., et al.\ 2016, \mnras, 457, 1419. doi:10.1093/mnras/stv2987




\bibitem[Morales et al.(2018)]{mor18} Morales, G., Mart{\'\i}nez-Delgado, D., Grebel, E.~K., et al.\ 2018, \aap, 614, A143. doi:10.1051/0004-6361/201732271


\bibitem[Mould et al.(1983)]{mou83} Mould, J.~R., Kristian, J., \& Da Costa, G.~S.\ 1983, \apj, 270, 471. doi:10.1086/161141

\bibitem[Mould et al.(1984)]{mou84} Mould, J., Kristian, J., \& Da Costa, G.~S.\ 1984, \apj, 278, 575. doi:10.1086/161824

\bibitem[Mould \& Kristian(1986)]{mou86} Mould, J. \& Kristian, J.\ 1986, \apj, 305, 591. doi:10.1086/164273



\bibitem[Mould \& Sakai(2008)]{mou08} Mould, J. \& Sakai, S.\ 2008, \apjl, 686, L75. doi:10.1086/592964


\bibitem[Mould \& Sakai(2009a)]{mou09a} Mould, J. \& Sakai, S.\ 2009, \apj, 694, 1331. doi:10.1088/0004-637X/694/2/1331


\bibitem[Mould \& Sakai(2009b)]{mou09b} Mould, J. \& Sakai, S.\ 2009, \apj, 697, 996. doi:10.1088/0004-637X/697/2/996



\bibitem[Nikolaev \& Weinberg(2000)]{nik00} Nikolaev, S. \& Weinberg, M.~D.\ 2000, \apj, 542, 2, 804. doi:10.1086/317048



\bibitem[Newman et al.(2024)]{new24} Newman, M.~J.~B., McQuinn, K.~B.~W., Skillman, E.~D., et al.\ 2024, \apj, 975, 195. doi:10.3847/1538-4357/ad79f8 % JWST

\bibitem[Newman et al.(2026)]{new26} Newman, M.~J.~B., Larison, C., Jha, S.~W., et al.\ 2026, \apj, 1006, 2, 178. doi:10.3847/1538-4357/ae8090




\bibitem[Planck Collaboration et al.(2014)]{pla14} Planck Collaboration, Ade, P.~A.~R., Aghanim, N., et al.\ 2014, \aap, 571, A16. doi:10.1051/0004-6361/201321591

\bibitem[Planck Collaboration et al.(2020)]{pla20} Planck Collaboration, Aghanim, N., Akrami, Y., et al.\ 2020, \aap, 641, A6. doi:10.1051/0004-6361/201833910


\bibitem[Radburn-Smith et al.(2011)]{rad11} Radburn-Smith, D.~J., de Jong, R.~S., Seth, A.~C., et al.\ 2011, \apjs, 195, 18. doi:10.1088/0067-0049/195/2/18

\bibitem[Reid et al.(2019)]{rei19} Reid, M.~J., Pesce, D.~W., \& Riess, A.~G.\ 2019, \apjl, 886, L27. doi:10.3847/2041-8213/ab552d

\bibitem[Rejkuba et al.(2005)]{rej05} Rejkuba, M., Greggio, L., Harris, W.~E., et al.\ 2005, \apj, 631, 262. doi:10.1086/432462



\bibitem[Riess et al.(2009)]{rie09} Riess, A.~G., Macri, L., Li, W., et al.\ 2009, \apjs, 183, 109. doi:10.1088/0067-0049/183/1/109


\bibitem[Riess et al.(2011)]{rie11} Riess, A.~G., Macri, L., Casertano, S., et al.\ 2011, \apj, 730, 119. doi:10.1088/0004-637X/730/2/119




\bibitem[Riess et al.(2016)]{rie16} Riess, A.~G., Macri, L.~M., Hoffmann, S.~L., et al.\ 2016, \apj, 826, 56. doi:10.3847/0004-637X/826/1/56



\bibitem[Riess et al.(2022)]{rie22} Riess, A.~G., Yuan, W., Macri, L.~M., et al.\ 2022, \apjl, 934, L7. doi:10.3847/2041-8213/ac5c5b

\bibitem[Riess et al.(2023)]{rie23} Riess, A.~G., Anand, G.~S., Yuan, W., et al.\ 2023, \apjl, 956, L18. doi:10.3847/2041-8213/acf769 % warmstart


\bibitem[Ripoche et al.(2020)]{rip20} Ripoche, P., Heyl, J., Parada, J., et al.\ 2020, \mnras, 495, 3, 2858. doi:10.1093/mnras/staa1346




\bibitem[Salaris \& Cassisi(1997)]{sal97} Salaris, M. \& Cassisi, S.\ 1997, \mnras, 289, 406. doi:10.1093/mnras/289.2.406



\bibitem[Sandage(1970)]{san70} Sandage, A.\ 1970, \apj, 162, 841. doi:10.1086/150715

\bibitem[Sandage(1971)]{san71} Sandage, A.~R.\ 1971, Study Week on Nuclei of Galaxies, 601

\bibitem[Sandage \& Carlson(1983)]{san83} Sandage, A. \& Carlson, G.\ 1983, \apjl, 267, L25. doi:10.1086/183996




\bibitem[Sakai et al.(1996)]{sak96} Sakai, S., Madore, B.~F., \& Freedman, W.~L.\ 1996, \apj, 461, 713. doi:10.1086/177096


\bibitem[Saviane et al.(2008)]{sav08} Saviane, I., Momany, Y., Da Costa, G.~S., et al.\ 2008, \apj, 678, 179. doi:10.1086/533408



\bibitem[Schlafly \& Finkbeiner(2011)]{sch11} Schlafly, E.~F. \& Finkbeiner, D.~P.\ 2011, \apj, 737, 103. doi:10.1088/0004-637X/737/2/103

\bibitem[Schwarzschild(1958)]{sch58} Schwarzschild, M.\ 1958, Structure and Evolution of Stars. Martin Schwarzschild. ISBN: 9780691080444. Princeton University Press, 1958.

\bibitem[Schweizer et al.(2008)]{sch08} Schweizer, F., Burns, C.~R., Madore, B.~F., et al.\ 2008, \aj, 136, 1482. doi:10.1088/0004-6256/136/4/1482


\bibitem[Scolnic et al.(2023)]{sco23} Scolnic, D., Riess, A.~G., Wu, J., et al.\ 2023, \apjl, 954, L31. doi:10.3847/2041-8213/ace978

\bibitem[Serenelli et al.(2017)]{ser17} Serenelli, A., Weiss, A., Cassisi, S., et al.\ 2017, \aap, 606, A33. doi:10.1051/0004-6361/201731004



\bibitem[Stetson \& Harris(1988)]{ste88} Stetson, P.~B. \& Harris, W.~E.\ 1988, \aj, 96, 909. doi:10.1086/114856





\bibitem[Tikhonov(2021)]{tik21} Tikhonov, N.~A.\ 2021, Astronomy Letters, 47, 721. doi:10.1134/S1063773721110062 % Single I-band TRGBs


\bibitem[Tammann \& Reindl(2013)]{tam13} Tammann, G.~A. \& Reindl, B.\ 2013, \aap, 549, A136. doi:10.1051/0004-6361/201219671


\bibitem[Trujillo \& Fliri(2016)]{tru16} Trujillo, I. \& Fliri, J.\ 2016, \apj, 823, 123. doi:10.3847/0004-637X/823/2/123


\bibitem[Udalski et al.(2025)]{uda25} Udalski, A., Skowron, D.~M., Skowron, J., et al.\ 2025, \actaa, 75, 1, 1. doi:10.32023/0001-5237/75.1.1


\bibitem[Valenti et al.(2004)]{val04} Valenti, E., Ferraro, F.~R., \& Origlia, L.\ 2004, \mnras, 354, 815. doi:10.1111/j.1365-2966.2004.08249.x

\bibitem[van Dokkum et al.(2014)]{van14} van Dokkum, P.~G., Abraham, R., \& Merritt, A.\ 2014, \apjl, 782, L24. doi:10.1088/2041-8205/782/2/L24

\bibitem[Verde et al.(2024)]{ver24} Verde, L., Sch{\"o}neberg, N., \& Gil-Mar{\'\i}n, H.\ 2024, \araa, 62, 1, 287. doi:10.1146/annurev-astro-052622-033813



\bibitem[Watkins et al.(2016)]{wat16} Watkins, A.~E., Mihos, J.~C., \& Harding, P.\ 2016, \apj, 826, 59. doi:10.3847/0004-637X/826/1/59


\bibitem[Weisz et al.(2024)]{wei24} Weisz, D.~R., Dolphin, A.~E., Savino, A., et al.\ 2024, \apjs, 271, 2, 47. doi:10.3847/1538-4365/ad2600




\bibitem[Williams et al.(2007)]{wil07} Williams, B.~F., Ciardullo, R., Durrell, P.~R., et al.\ 2007, \apj, 656, 756. doi:10.1086/510149

\bibitem[Wu et al.(2014)]{wu14} Wu, P.-F., Tully, R.~B., Rizzi, L., et al.\ 2014, \aj, 148, 7. doi:10.1088/0004-6256/148/1/7


\bibitem[Zgirski et al.(2021)]{zgi21} Zgirski, B., Pietrzy{\'n}ski, G., Gieren, W., et al.\ 2021, \apj, 916, 1, 19. doi:10.3847/1538-4357/ac04b2


\end{thebibliography}
\end{document}